\documentclass[journal,a4paper]{IEEEtran}
\usepackage[cmex10]{amsmath}
\usepackage[mathscr]{euscript}
\usepackage[T1]{fontenc}
\usepackage[utf8]{inputenc} 
\usepackage{algorithmic}
\usepackage{amsfonts,amssymb,amsthm,amstext}
\usepackage{balance} 	% Force a column break in bibliography
\usepackage{booktabs} 	% fixes poor spacing in tables and provides \toprule, \midrule, \bottomrule
\usepackage{cancel,cite,color,dsfont,enumerate}
\usepackage{empheq}
\usepackage{graphicx}   % provides \includegraphics{...} to include graphics (pdf format)
\usepackage[geometry]{ifsym}
\usepackage{ifthen}
\usepackage{makeidx,multicol}
\usepackage{mleftright}       % fix to wrong spacing of \left-,
\mleftright                   % \middle- \right-commands 
\usepackage{orcidlink}
\usepackage{pgfplots}
\usepackage{pict2e}
\usepackage{relsize}
\usepackage{shadethm,soul}
\usepackage{textcomp}
\usepackage[normalem]{ulem}
\usepackage{url,verbatim,xcolor,xfrac,xr}
\usepackage{hyperref}
\hypersetup{hyperindex}
\hypersetup{breaklinks}
\hypersetup{hidelinks=true}
\hypersetup{
pdftitle	={Approximations For The Simple Hypothesis Testing Via Kolmogorov Distance to Normality},
pdfauthor	={Barış Nakiboğlu},
pdfsubject	={-},
pdfkeywords	={-}, 
}
\newif\ifcolor
\colorfalse
\newif\ifextra
\extratrue 
\newif\iffreshbib
\freshbibfalse
\newif\ifnullhyperlink
\nullhyperlinkfalse

\theoremstyle{plain}

\newtheorem{lemma}{Lemma} 
\newtheorem{theorem}{Theorem} 
\newtheorem{corollary}{Corollary}

\newtheorem*{conjecture*}{Conjecture}
\theoremstyle{definition}
\newtheorem{definition}{Definition} 
\newtheorem{assumption}{Assumption}

\newtheorem{remark}{Remark}
\newtheorem*{remark*}{Remark}
\theoremstyle{plain}
\newcommand{\ones}[0]			{\mathbf{1}}

\newcommand{\DEF}[0]			{{:=}}

\newcommand{\AC}[0]            {{\prec}}

\newcommand{\sss}[1]	       {\mathit{2}^{#1}}
\NewDocumentCommand\numbers{m !o}{\IfNoValueTF{#2}{\mathbb{#1}}{\mathbb{#1}_{^{#2}}}}
\newcommand{\set} [1]		{{\mathscr{#1}}}
\newcommand{\alg}[1]		{{\mathcal{#1}}}

\newcommand{\msr}[1]       {{\it    {#1}}}
\newcommand{\cnst}[1]      {{\mathit{#1}}}

\newcommand{\bigo} [1]     {{\cnst{O}\left({#1}\right)}}
\newcommand{\smallo}[1]    {{\cnst{o}\left({#1}\right)}}

\NewDocumentCommand\lmea{o m}{\IfNoValueTF{#1}{\alg{L}(#2)}{\alg{L}^{\!^{#1}}\!\!(#2)}}
\NewDocumentCommand\smea{o m}{\IfNoValueTF{#1}{\alg{M}(#2)}{\alg{M}^{\!^{#1}}\!\!(#2)}}

\newcommand{\tmea}[1]        {\alg{T}({#1})}
\newcommand{\tmead}[1]       {\alg{T}^{d}({#1})}

\NewDocumentCommand\ldis{o m}{\IfNoValueTF{#1}{\set{L}(#2)}{\set{L}^{\!^{#1}}\!\!(#2)}}
\NewDocumentCommand\sdis{o m}{\IfNoValueTF{#1}{\set{M}(#2)}{\set{M}^{\!^{#1}}\!\!(#2)}}

\DeclareMathOperator{\Tr}{Tr}
\NewDocumentCommand\trace{o}{\IfNoValueTF{#1}{\Tr}{\Tr\left[{#1}\right]}} %Trace

\newcommand{\supp}[1]      {\mathfrak{S}_{#1}}

\NewDocumentCommand\dual{m !o}{\IfNoValueTF{#2}{{#1}^{\star}}{{#1}_{#2}^{\star}}}
\NewDocumentCommand\polar{m !o}{\IfNoValueTF{#2}{{#1}^{\circ}}{{#1}_{#2}^{\circ}}}
\NewDocumentCommand\AEcoefficient{o m !o}{\IfNoValueTF{#3}{\kappa_{#2}}{\kappa_{#2,#3}}\IfNoValueTF{#1}{}{\left(#1\right)}}
\NewDocumentCommand\TEcoefficient{o m !o}{\IfNoValueTF{#3}{\gamma_{#2}}{\gamma_{#2,#3}}\IfNoValueTF{#1}{}{\left(#1\right)}}

\NewDocumentCommand\normal{o m}{\alg{N}_{#2} \IfNoValueTF{#1}{} {\left({#1}\right)}}

\NewDocumentCommand\tangent{o m}{\alg{T}_{#2} \IfNoValueTF{#1}{} {\left({#1}\right)}}

\NewDocumentCommand\pushover{o m m}{\alg{T}_{#2,#3} \IfNoValueTF{#1}{} {\left({#1}\right)}}
\NewDocumentCommand\projected{m m !o}{\IfNoValueTF{#3}{\mathtt{P}_{#2}^{-1}\left({#1}\right)}{\mathtt{P}_{#2,#3}^{-1}\left({#1}\right)}}

\newcommand{\dif}[1]        {\mathrm{d}{#1}}

\newcommand{\der}[2]        {\tfrac{\dif{#1}}{\dif{#2}}}  
\newcommand{\pder}[2]       {\tfrac{\partial{#1}}{\partial{#2}}}  

\newcommand{\abs}[1]           {{\left\lvert{#1}\right\lvert}}
\newcommand{\abp}[1]           {{\left\lvert{#1}\right\lvert^{+}}}

\newcommand{\norm}[2][]        {\left\lVert{#2}\right\lVert_{#1}}

\NewDocumentCommand\potential{!o}{\mathrm{\Phi}\IfNoValueTF{#1}{}{\!\left({#1}\right)}}
\NewDocumentCommand\pdpotential{m !o}{\mathrm{\Phi}_{#1}'\IfNoValueTF{#2}{}{\!\left({#2}\right)}}
\newcommand{\IND}[1]           {{\mathds{1}_{\{#1\}}}}    

\newcommand{\jnd}[0]           {\jmath}

\newcommand{\tin}[0]           {\cnst{t}}
\newcommand{\mlx}[0]           {\cnst{m}}
\newcommand{\blx}[0]           {\cnst{n}}
\newcommand{\tlx}[0]           {\cnst{T}}

\newcommand{\pxs}[0]		{\bf P}
\newcommand{\exs}[0]		{\bf E}
\newcommand{\vxs}[0]		{\bf V}
\newcommand{\covxs}[0]		{\bf cov}
\newcommand{\txs}[0]		{\bf T}

\NewDocumentCommand\PX{o m !o}{
	\IfNoValueTF{#1}{{\pxs}_{\!}\left(\IfNoValueTF{#3}{#2}{#2\middle\vert#3}\right)}
	{{\pxs}_{\!#1}\left(\IfNoValueTF{#3}{#2}{#2\middle\vert#3}\right)}}			%Probability
\NewDocumentCommand\EX{o m !o}{
	\IfNoValueTF{#1}{{\exs}_{\!}\left[\IfNoValueTF{#3}{#2}{#2\middle\vert#3}\right]}
	{{\exs}_{#1\!}\left[\IfNoValueTF{#3}{#2}{#2\middle\vert#3}\right]}}			%Expectation
\NewDocumentCommand\VX{o m !o}{
	\IfNoValueTF{#1}{{\vxs}\!\left[\IfNoValueTF{#3}{#2}{#2\middle\vert#3}\right]}
	{{\vxs}_{#1\!}\left[\IfNoValueTF{#3}{#2}{#2\middle\vert#3}\right]}}			%Variance
\NewDocumentCommand\COVX{o m m !o}{
	\IfNoValueTF{#1}{{\covxs}\!\left[\IfNoValueTF{#4}{#2,#3}{#2,#3\middle\vert#4}\right]}
	{{\covxs}_{#1\!}\left[\IfNoValueTF{#4}{#2,#3}{#2,#3\middle\vert#4}\right]}}	 %CoVariance
\NewDocumentCommand\TX{o m !o}{
	\IfNoValueTF{#1}{{\txs}\!\left[\IfNoValueTF{#3}{#2}{#2\middle\vert#3}\right]}
	{{\txs}_{#1\!}\left[\IfNoValueTF{#3}{#2}{#2\middle\vert#3}\right]}}			 %CenteredThirdMoment

\newcommand{\agf}[0]    {\cnst{A}}
\NewDocumentCommand\AGF{o m m !o}{\agf_{#2}\!\left(
	\IfNoValueTF{#1}{\IfNoValueTF{#4}{\!#3\!}{\!#3;\!#4\!}}
	{\IfNoValueTF{#4}{\!#3,\!#1\!}{\!#3,\!#1;\!#4\!}}\right)}		%
\NewDocumentCommand\pmf{o m !o}{p_{#2}\IfNoValueTF{#1}{}{^{#1}}\!\IfNoValueTF{#3}{~}{\left(#3\right)}}
\NewDocumentCommand\pdf{o m !o}{f_{#2}\IfNoValueTF{#1}{}{^{#1}}\!\IfNoValueTF{#3}{~}{\left(#3\right)}}
\NewDocumentCommand\ccdf{o m !o !o}{\overline{F}_{#2}\IfNoValueTF{#1}{}{^{#1}}\!\IfNoValueTF{#3}{}{\IfNoValueTF{#4}{\left(#3\right)}{\left(#3\middle\vert#4\right)}}}
\NewDocumentCommand\cdf{o m !o !o}{F_{#2}\IfNoValueTF{#1}{}{^{#1}}\!\IfNoValueTF{#3}{}{\IfNoValueTF{#4}{\left(#3\right)}{\left(#3\middle\vert#4\right)}}}
\NewDocumentCommand\chf{o m !o !o}{\varphi_{#2}\IfNoValueTF{#1}{}{^{#1}}\!\IfNoValueTF{#3}{}{\IfNoValueTF{#4}{\left(#3\right)}{\left(#3\middle\vert#4\right)}}}
\NewDocumentCommand\mgf{o m !o !o}{M_{#2}\IfNoValueTF{#1}{}{^{#1}}\!\IfNoValueTF{#3}{}{\IfNoValueTF{#4}{\left(#3\right)}{\left(#3\middle\vert#4\right)}}}
\NewDocumentCommand\cgf{o m !o !o}{K_{#2}\IfNoValueTF{#1}{}{^{#1}}\!\IfNoValueTF{#3}{}{\IfNoValueTF{#4}{\left(#3\right)}{\left(#3\middle\vert#4\right)}}}
\NewDocumentCommand\crf{o m !o !o}{K_{#2}^{*}\IfNoValueTF{#1}{}{^{#1}}\!\IfNoValueTF{#3}{}{\IfNoValueTF{#4}{\left(#3\right)}{\left(#3\middle\vert#4\right)}}}
\NewDocumentCommand\prp{o m !o !o}{\tau_{#2}\IfNoValueTF{#1}{}{^{#1}}\!\IfNoValueTF{#3}{}{\IfNoValueTF{#4}{\left(#3\right)}{\left(#3\middle\vert#4\right)}}}
\NewDocumentCommand\prf{o m !o !o}{L_{#2}\IfNoValueTF{#1}{}{^{#1}}\!\IfNoValueTF{#3}{}{\IfNoValueTF{#4}{\left(#3\right)}{\left(#3\middle\vert#4\right)}}}

\NewDocumentCommand\cumulant{m !o !o}{\kappa_{#1}\IfNoValueTF{#2}{}{\IfNoValueTF{#3}{^{#2}}{^{#2}\left(#3\right)}}}
\NewDocumentCommand\cramer{m !o !o}{\mA_{#1}\IfNoValueTF{#2}{}{\IfNoValueTF{#3}{^{#2}}{^{#2}\left(#3\right)}}}
\NewDocumentCommand\petrov{m !o !o}{\mB_{#1}\IfNoValueTF{#2}{}{\IfNoValueTF{#3}{^{#2}}{^{#2}\left(#3\right)}}}

\NewDocumentCommand\scf{o m !o}{H_{#2}\IfNoValueTF{#1}{}{^{#1\!}}\!\IfNoValueTF{#3}{}{\left(#3\right)}}
\NewDocumentCommand\acumulant{o m !o}{\varGamma_{#2}\IfNoValueTF{#1}{}{^{#1\!}}\!\IfNoValueTF{#3}{}{\left(#3\right)}}

\NewDocumentCommand\dmgf{m m !o}{M\IfNoValueTF{#3}{_{#1}^{#2'\!}}{_{#1\!}^{#2'\!}\left(#3\right)}}
\NewDocumentCommand\dcgf{m m !o}{K\IfNoValueTF{#3}{_{#1}^{#2'\!}}{_{#1\!}^{#2'\!}\left(#3\right)}}
\NewDocumentCommand\expf{m o m}{\mathbf{#1}\!\IfNoValueTF{#2}{\left({#3}\right)}{\left({#2}\middle\vert{#3}\right)}}

\newcommand{\llr}[0]    {{\rv{L}}}

\newcommand{\ylr}[0]	{\ell}

\NewDocumentCommand\jacobian{o m}{\cnst{J}\IfNoValueTF{#1}{_{#2}}{_{#2}^{#1}}}
\NewDocumentCommand\shm{o m}{\cnst{H}\IfNoValueTF{#1}{_{#2}}{_{#2}^{#1}}}

\NewDocumentCommand\chiD{o m m}{
	\IfNoValueTF{#1}{\cnst{\chi}^{2}\!\left({#2}\middle\Vert{#3}\right)}
	{{\chi}^{#1}       \!\left({#2}\middle\Vert{#3}\right)}}
\NewDocumentCommand\CchiD{o m m m}{
	\IfNoValueTF{#1}{\cnst{\chi}^{2}\!\left({#2}\middle\Vert{#3}\middle\vert{#4}\right)}
	{{\chi}^{#1}       \!\left({#2}\middle\Vert{#3}\middle\vert{#4}\right)}}

\newcommand{\KLD}[2]	{\cnst{D}				\!\left({#1}\middle\Vert{#2}\right)} 
\newcommand{\CKLD}[3]	{\cnst{D}				\!\left({#1}\middle\Vert{#2}\middle\vert{#3}\right)} 

\NewDocumentCommand\entropy{o m !o}{
	\IfNoValueTF{#1}{\cnst{h}_{\!}\left(\IfNoValueTF{#3}{#2}{#2\middle\vert#3}\right)}
	{\cnst{h}_{#1\!}\left(\IfNoValueTF{#3}{#2}{#2\middle\vert#3}\right)}}

\NewDocumentCommand\MI{o m m !o}{
	\IfNoValueTF{#1}{\cnst{I}\!\left(\IfNoValueTF{#4}{#2;#3}{#2;#3\middle\vert{#4}}\right)}
	{\cnst{I}_{#1\!\!}\left(\IfNoValueTF{#4}{#2;#3}{#2;#3\middle\vert{#4}}\right)}}

\NewDocumentCommand\LMI{m o m m !o}{
	\IfNoValueTF{#2}{\cnst{I}^{#1}\!\left(\IfNoValueTF{#5}{#3;#4}{#3;#4\middle\vert{#5}}\right)}
	{\cnst{I}_{#2}^{#1}\!\left(\IfNoValueTF{#5}{#3;#4}{#3;#4\middle\vert{#5}}\right)}}
\NewDocumentCommand\Loptimalset{m !o}{
	\IfNoValueTF{#2}{\Pi^{#1}}
	{\Pi^{#1,#2}}}

\newcommand{\rfm}[0]			{\msr{\nu}}

\newcommand{\cset}[0]			{\set{A}}

\newcommand{\GMRdummy}[0]		{\cnst{\varPsi}}
\NewDocumentCommand\GMR{o m !o}{
\IfNoValueTF{#1}{\IfNoValueTF{#3}{\GMRdummy\!\left({#2}\right)}{\GMRdummy{#3}\!\left({#2}\right)}}{\IfNoValueTF{#3}{\GMRdummy_{#1}\!\left({#2}\right)}{\GMRdummy_{#1}\!\!{#3}\!\left({#2}\right)}}}

\newcommand{\GQF}[1]			{\cnst{Q}\left({#1}\right)}
\newcommand{\IGQF}[1]			{\cnst{Q}^{-1}\left({#1}\right)}

\newcommand{\GCD}[1]			{\cnst{\Phi}\left({#1}\right)}
\newcommand{\IGCD}[1]			{\cnst{\Phi}^{-1}\left({#1}\right)}
\newcommand{\GD}[1]				{\cnst{\varphi}\left({#1}\right)}

\newcommand{\rno}[0]          {{\cnst{\alpha}}}

\newcommand{\oev}[0]           {{\set{E}}}

\newcommand{\dinp}[0]          {{\cnst{x}}}
\newcommand{\inp}[0]           {{\rv{X}}}
\newcommand{\inpS}[0]          {{\set{X}}}
\newcommand{\inpA}[0]          {{\alg{X}}}

\newcommand{\dout}[0]          {{\cnst{y}}}
\newcommand{\out}[0]           {{\rv{Y}}}
\newcommand{\outS}[0]          {{\set{Y}}}
\newcommand{\outA}[0]          {{\alg{Y}}}

\newcommand{\dsta}[0]          {{\cnst{z}}}
\newcommand{\sta}[0]           {{\rv{Z}}}

\newcommand{\mA}[0]				{\msr{a}}    

\newcommand{\ama}[2]			{{\mA_{#1}^{#2}}}

\newcommand{\mB}[0]				{\msr{b}}    
\newcommand{\bmn}[1]			{{\mB_{#1}}}
\newcommand{\bma}[2]			{{\mB_{#1}^{#2}}}

\newcommand{\mQ}[0]				{\msr{q}}

\newcommand{\mW}[0]				{\msr{w}}

\makeatletter
\DeclareRobustCommand{\bigplus}{%
	\mathop{\vphantom{\sum}\mathpalette\@bigplus\relax}\slimits@
}
\newcommand{\@bigplus}[2]{\vcenter{\hbox{\make@bigplus{#1}}}}
\newcommand{\make@bigplus}[1]{%
	\sbox\z@{$\m@th#1\sum$}%
	\setlength{\unitlength}{\wd\z@}%
	\begin{picture}(1.4,1.4)
	\linethickness{.17ex}
	\Line(.7,.14)(.7,1.26)
	\Line(.14,.7)(1.26,.7)
	\end{picture}%
}
\DeclareRobustCommand{\bigtimes}{%
	\mathop{\vphantom{\sum}\mathpalette\@bigtimes\relax}\slimits@
}
\newcommand{\@bigtimes}[2]{\vcenter{\hbox{\make@bigtimes{#1}}}}
\newcommand{\make@bigtimes}[1]{%
	\sbox\z@{$\m@th#1\sum$}%
	\setlength{\unitlength}{\wd\z@}%
	\begin{picture}(1,1)
	\linethickness{.17ex}
	\Line(.1,.1)(.9,.9)
	\Line(.1,.9)(.9,.1)
	\end{picture}%
}
\makeatother

\NewDocumentCommand\rvaux{m m m}{{\color{cyan}\mathsf#1}\IfNoValueTF{#2}{}{_{#2}}\IfNoValueTF{#3}{}{^{#3}}}
\NewDocumentCommand\maux{m m m}{{\color{violet}\mathit#1}\IfNoValueTF{#2}{}{_{#2}}\IfNoValueTF{#3}{}{^{#3}}}
\NewDocumentCommand\tmargument{m m}{\left(#1{\color{violet};}#2\right)}
\NewDocumentCommand\faux{m m m}{{\color{blue}\mathit#1}\IfNoValueTF{#2}{}{_{#2}}\IfNoValueTF{#3}{}{^{#3}}}
\NewDocumentCommand\cdualaux{m m m}{{\color{blue}\widetilde{\mathit#1}}\IfNoValueTF{#2}{}{_{#2}}\IfNoValueTF{#3}{}{^{#3}}}
\NewDocumentCommand\rv{>{\SplitArgument{2}{;}}m !o}{\rvaux #1\IfNoValueTF{#2}{}{\left(#2\right)}}
\NewDocumentCommand\m{>{\SplitArgument{2}{;}}m !o}{\maux #1\IfNoValueTF{#2}{}{\left(#2\right)}}
\NewDocumentCommand\tm{>{\SplitArgument{2}{;}}m >{\SplitArgument{1}{;}} o}{\maux #1\IfNoValueTF{#2}{}{\tmargument#2}}
\NewDocumentCommand\f{>{\SplitArgument{2}{;}}m !o}{\faux #1\IfNoValueTF{#2}{}{\left(#2\right)}}
\NewDocumentCommand\cdual{>{\SplitArgument{2}{;}}m !o}{\cdualaux#1\IfNoValueTF{#2}{}{\left(#2\right)}}
\NewDocumentCommand\impf{o !o}{\IfNoValueTF{#1}{\mathrm{F}\IfNoValueTF{#2}{}{\left(#2\right)}}{\mathrm{#1}\IfNoValueTF{#2}{}{\left(#2\right)}}}
\NewDocumentCommand\pdimpf{o m  !o}{\IfNoValueTF{#1}{\mathrm{F}_{#2}'\IfNoValueTF{#3}{}{\!\left({#3}\right)}}{\mathrm{#1}_{#2}'\IfNoValueTF{#3}{}{\!\left({#3}\right)}}}

\NewDocumentCommand\metricaux{m m}{\left(#1,#2\right)}
\NewDocumentCommand\metric{m >{\SplitArgument{1}{;}} !o}{{\it#1}\IfNoValueTF{#2}{}{\metricaux#2}}

\newcommand{\opnorm}[2][]{\left\vert\kern-0.21em\left\vert\kern-0.21em\left\vert#2\right\vert\kern-0.21em\right\vert\kern-0.21em\right\vert_{#1}}

\NewDocumentCommand\fav{m m}{\varkappa\left({#1},{#2}\right)}
\NewDocumentCommand\mdv{m m}{\overline{\varkappa}\left({#1},{#2}\right)}

\NewDocumentCommand\LCextension{m o}{\IfNoValueTF{#2}{\underline{\!~#1}}{\underline{\!~#1}\!\left({#2}\right)}}		
\NewDocumentCommand\UCextension{m o}{\IfNoValueTF{#2}{\overline{\!~#1}}{\overline{\!~#1}\!\left({#2}\right)}}		

\NewDocumentCommand\lsccl{m o}{\IfNoValueTF{#2}{\underline{\mathtt{cl}#1}}{\underline{\mathtt{cl}#1}\!\left({#2}\right)}}		
\NewDocumentCommand\usccl{m o}{\IfNoValueTF{#2}{\overline{\mathtt{cl}#1}}{\overline{\mathtt{cl}#1}\!\left({#2}\right)}}		

\NewDocumentCommand\sci{m o}{\IfNoValueTF{#2}{#1^{\star}}{{#1}^{\star}\!\left({#2}\right)}}		
\NewDocumentCommand\lsci{m o}{\IfNoValueTF{#2}{#1^{\wedge}}{{#1}^{\wedge}\!\left({#2}\right)}}		
\NewDocumentCommand\usci{m o}{\IfNoValueTF{#2}{#1^{\vee}}{{#1}^{\vee}\!\left({#2}\right)}}		

\NewDocumentCommand\gcdf{m o m m m}{F\IfNoValueTF{#2}{_{#1}}{_{#1}^{#2}}\!\left({#3}\middle\vert_{#5}^{#4}\!\right)}	
\NewDocumentCommand\scq{o m m m}{   F\IfNoValueTF{#1}{_{\ylr}}{_{\ylr\!}^{#1\!}}\left({#2}\middle\vert_{#4}^{#3}\!\right)}		
\newcommand{\lscq}[3]{\scq[\wedge]{#1}{#2}{#3}}		
\newcommand{\uscq}[3]{\scq[\vee]{#1}{#2}{#3}}		

\NewDocumentCommand\scqs{o m m m}{\cset\IfNoValueTF{#1}{_{\ylr}}{_{\ylr\!}^{#1}}\!\left({#2}\middle\vert_{#4}^{#3}\right)}

\NewDocumentCommand\kbm{o m !o}{\mu_{#2}\IfNoValueTF{#1}{}{^{#1}}\!\IfNoValueTF{#3}{}{\left(#3\right)}}
\newcommand{\SGBdomain}[2] {\set{I}_{#2}^{#1}} 
 
\NewDocumentCommand\SGB{o m m m}{\mu\IfNoValueTF{#1}{}{^{#1\!}}\left({#2}\middle\vert_{#4}^{#3}\!\right)}
\NewDocumentCommand\NPDd{o m m m}{\beta\IfNoValueTF{#1}{}{^{#1\!}}\left({#2}\middle\Vert_{#4}^{#3}\!\right)}
\NewDocumentCommand\NPD{o m m m}{\beta\IfNoValueTF{#1}{}{^{#1\!}}\left({#2}\middle\vert_{#4}^{#3}\!\right)}

\NewDocumentCommand\ent{o m m m}{\cnst{\hslash}\IfNoValueTF{#1}{}{^{#1\!}}\left({#2}\middle\vert_{#4}^{#3}\!\right)}

\NewDocumentCommand\XTE{o m m m}{E_{e}\IfNoValueTF{#1}{}{^{#1\!}}\left({#2}\middle\vert_{#4}^{#3}\!\right)}
\NewDocumentCommand\XTC{o m m m}{E_{c}\IfNoValueTF{#1}{}{^{#1\!}}\left({#2}\middle\vert_{#4}^{#3}\!\right)}
\NewDocumentCommand\XT{o m m m}{E\IfNoValueTF{#1}{}{^{#1\!}}\left({#2}\middle\vert_{#4}^{#3}\!\right)}

\NewDocumentCommand\SD{o m m m}{
	\IfNoValueTF{#1}{{\zeta_{#2}\!\left(\!{#3}\middle\Vert{#4}\right)}}
	{\zeta_{#2}^{#1}			\!\left(\!{#3}\middle\Vert{#4}\right)}}		
\NewDocumentCommand\SDS{o m m m}{
	\IfNoValueTF{#1}{{\cset_{#2}	\!\left(\!{#3}\middle\Vert{#4}\right)}}
	{\cset_{#2}^{#1}			\!\left(\!{#3}\middle\Vert{#4}\right)}}

\begin{document}
\ifnullhyperlink \begin{NoHyper}\fi
\title{Approximations For The Simple Hypothesis Testing\\
	Via Kolmogorov Distance to Normality
} 	
\author{Bar\i\c{s} Nakibo\u{g}lu,~\IEEEmembership{Member,~IEEE,} 
\thanks{B. Nakibo\u{g}lu is with 
		the Department of Electrical and Electronics Engineering
Middle East Technical University 06800 Ankara, T\"{u}rkiye
(\orcidlink{0000-0001-7737-5423}
\href{https://orcid.org/0000-0001-7737-5423}{0000-0001-7737-5423}).}% <-this % stops a space
\thanks{This paper was presented in part at 
	the 14th Iran Workshop on Communication and Information Theory, 
	April 2026,	and at 
	the IEEE International Symposium on Information Theory, 
	(ISIT) Guangzhou, China, July 2026.}% <-this % stops a space
}
\IEEEaftertitletext{ 
\flushright
\vspace{-2\baselineskip}
{\it 
Can{\i}m anneannem Fatma Canbaz'{\i}n an{\i}s{\i}na adanm{\i}{\c{s}}t{\i}r. \hspace{1.7cm}~
\\
Dedicated to the memory of my dear grandmother Fatma Canbaz.}\quad~\\
~\\
}
\maketitle
\begin{abstract}
One-shot approximations for the trade-off between Type I and Type II 
error volumes in simple hypothesis testing problem are derived
under two different assumptions concerning the Kolmogorov distance 
to normality of the log-likelihood ratio distribution.
In both the Central Limit Theorem and the large deviations regimes,
the resulting non-asymptotic expressions recover and extend 
state-of-the-art characterizations of the optimal performance 
in the memoryless case, and qualitatively improve and generalize 
them in the Markov case.
The distinction between the implications of 
the Central Limit Theorem and the Berry--Esseen Theorem 
for the asymptotic simple hypothesis testing problem is 
clarified.
\end{abstract}		
{\hypersetup{hidelinks=true}\tableofcontents} 
\section{Introduction}\label{sec:Introduction}
The framework of the simple hypothesis testing problem 
extends naturally to the tests between arbitrary 
(\(\sigma\)-additive) measures. 
Let \(\m{w}\) and \(\m{q}\) be measures on
the measurable space \((\outS,\outA)\) 
corresponding 
to the null and alternative hypothesis and 
\(\rv{T}\) be a \(\outA\)-measurable function from 
\(\outS\) to the interval \([0,1]\), i.e., 
a \(\outA\)-measurable randomized test on \(\outS\).
Then  
Type I error volume (i.e., false alarm volume, significance level) 
and
Type II error volume (i.e., missed detection volume, power) 
of \(\rv{T}\) are 
\(\int \rv{T} \dif{\m{w}}\) and \(\int(1\!-\!\rv{T}) \dif{\m{q}}\).
A test \(\rv{T}\) is deterministic if its range
is the set \(\{0,1\}\), rather than the interval \([0,1]\). 
The\begin{subequations}\label{eq:def:NPD}~Neyman--Pearson functions 
\(\NPD{\cdot}{\m{q}}{\m{w}}\!:\!\numbers{R}\!\mapsto\![0,\infty]\) 
and 
\(\NPDd{\cdot}{\m{q}}{\m{w}}\!:\!\numbers{R}\!\mapsto\![0,\infty]\)
characterize the optimal trade-off between Type I and Type II error 
volumes for randomized and deterministic tests:
\begin{align}
\label{eq:def:NPDr}
\NPD{\varepsilon}{\m{q}}{\m{w}}
&\DEF \inf\limits_{\rv{T}\in\tmea{\outA}:\int \rv{T} \dif{\m{w}}\leq \varepsilon} \int (1-\rv{T}) \dif{\m{q}}
&
&\forall\varepsilon\!\in\!\numbers{R},	
\\
\label{eq:def:NPDd}
\NPDd{\varepsilon}{\m{q}}{\m{w}}
&\DEF \inf\limits_{\rv{T}\in\tmead{\outA}:\int \rv{T} \dif{\m{w}}\leq \varepsilon} \int (1-\rv{T}) \dif{\m{q}}
&
&\forall\varepsilon\!\in\!\numbers{R},
\end{align}
where \(\tmea{\outA}\)  and \(\tmead{\outA}\) are  the set of all 
\(\outA\)-measurable randomized and	deterministic tests on \(\outS\).	
\end{subequations}	
Since any deterministic test is also a randomized test, 
i.e., \(\tmead{\outA}\!\subset\!\tmea{\outA}\), we have
\begin{align}
\label{eq:NPDleqNPDd}
\NPD{\cdot}{\m{q}}{\m{w}}	
&\leq
\NPDd{\cdot}{\m{q}}{\m{w}}
&
&\forall \m{w},\m{q}.	
\end{align}

For \(\sigma\)-finite measures \(\m{w}\) and \(\m{q}\),
the Neyman--Pearson lemma determines \(\NPD{\cdot}{\m{q}}{\m{w}}\)
completely; we have recently shown that \(\NPD{\cdot}{\m{q}}{\m{w}}\) 
has the following integral representation in 
\cite[(8), \S III]{nakiboglu26D}. 
If \(\m{w}\) and \(\m{q}\) are \(\sigma\)-finite 
\begin{subequations}\label{eq:Beta}measures, then
\begin{align}
\label{eq:Beta:CI}
\NPD{\varepsilon}{\m{q}}{\m{w}}
&\!=\!\int_{0}^{\infty}\!
\abp{\m{w}[\der{\m{q;\sim}}{\m{w}}\!>\!\tau]\!-\!\varepsilon}
\!\dif{\tau}
&
&\forall\varepsilon\!\geq\!0,
\\
\label{eq:Beta:CI:DF} 
&\!=\!\int_{0}^{\infty}\!
\abp{\m{w}[\der{\m{w;\sim}}{\m{q;\sim}}\!\leq\!\tfrac{1}{\tau}]\!-\!\varepsilon}
\!\dif{\tau}
&
&\forall\varepsilon\!\geq\!0,
\end{align}		
where \(\m{q;\sim}\) is 
the \(\m{w}\)-absolutely continuous component of \(\m{q}\) 
and \(\m{w;\sim}\) is 
the \(\m{q}\)-absolutely continuous component of \(\m{w}\),
\cite[\S31]{halmos}.  
\end{subequations}		
The integral representations in \eqref{eq:Beta} follow from 
the convex conjugation (the Legendre transform)
and level set integration.

The extension of definitions of \(\NPD{\cdot}{\m{q}}{\m{w}}\) and 
\(\NPDd{\cdot}{\m{q}}{\m{w}}\) from the customary setting
in which \(\m{w}\) and \(\m{q}\) are probability measures,
to the case when they are \(\sigma\)-finite measures results 
in a subtlety: for some \(\sigma\)-finite 
measures \(\m{w}\) and \(\m{q}\), 
both \(\NPD{\varepsilon}{\m{q}}{\m{w}}\) 
and \(\NPDd{\varepsilon}{\m{q}}{\m{w}}\) 
are infinite for all finite \(\varepsilon\) values. 
Those cases are called the void cases, see \cite{nakiboglu26D}. 
A necessary and sufficient condition for the non-void cases is 
\begin{align}
\label{eq:assumption:nonvoid}
\m{w}[\der{\m{q;\sim}}{\m{w}}\!\geq\!1]
+
\m{q}[\der{\m{w;\sim}}{\m{q}}\!>\!1]
&<\infty.					
\end{align}
It is worth mentioning that the integral representations in 
\eqref{eq:Beta} hold both for the void and non-void cases.

Our primary aim is to approximate optimal trade-off between
Type I and Type II error volumes
under hypotheses that are implied by customary structural
assumptions, such as product or Markov forms on \(\m{w}\) 
and \(\m{q}\). 
The remainder of this section is organized as follows. 
We first briefly review prior work on approximations 
in \S\ref{sec:PriorWorkOnApproximations}. 
Then we highlight our main contributions in \S\ref{sec:MainContributions}.
We conclude the introduction with outlining the remainder 
of the paper in \S\ref{sec:outline}.

To give a more complete account of the prior work on approximations, 
we need  to point out the evident
connection between lossless source coding and hypothesis testing first. 
As pointed out in \cite{strassen62}, and employed in \cite{csiszarL71}, 
lossless source coding provides an operational justification 
for considering the cases when the measure \(\m{q}\) associated with 
the alternative hypothesis is a \(\sigma\)-finite measure rather 
than a probability measure. 
Specifically, the minimum cardinality of a subset of a countably 
infinite set that has all but \(\varepsilon\) of the probability 
\(\m{w}\) is \(\NPDd{\varepsilon}{\m{\sharp}}{\m{w}}\),
where \(\m{\sharp}\) is the counting measure. In the 
case when \(\m{q}\!=\!\m{\sharp}\),  Neyman--Pearson functions, 
i.e., \(\NPDd{\cdot}{\m{\sharp}}{\m{w}}\) and
\(\NPD{\cdot}{\m{\sharp}}{\m{w}}\), determine one another uniquely 
and the inequality in \eqref{eq:NPDleqNPDd} can be improved as follows
\begin{align}
\label{eq:LosslessSourceCoding:Equivalence}
\NPDd{\varepsilon}{\m{\sharp}}{\m{w}}
&\!=\!\lceil\NPD{\varepsilon}{\m{\sharp}}{\m{w}}\rceil	
&
&\forall\varepsilon\geq0.		
\end{align}
The the quantity \(\f{R;;*}[\blx,\epsilon]\) is proposed in \cite{kontoyiannisV14}
to characterize  the optimal performance of one-to-one but not necessarily prefix 
free variable length binary codes.
It is determined by \(\NPDd{\varepsilon}{\m{\sharp}}{\m{w}}\), and 
hence \(\NPD{\varepsilon}{\m{\sharp}}{\m{w}}\), as follows
\begin{align}
\label{eq:KontoyiannisVerdu}
\blx \f{R;;*}[\blx,\varepsilon]
&=\lceil\log_{2}\left(1+\NPDd{\varepsilon}{\m{\sharp}}{\m{w}}\right)\rceil-1.	
\end{align}

\subsection{Prior Work On  Approximations}\label{sec:PriorWorkOnApproximations}
In many applications one is interested in the behavior 
of \(\NPD{\cdot}{\m{q}}{\m{w}}\) on a sub-interval of 
the positive real line under various structural 
assumptions on \(\m{w}\) and \(\m{q}\). 
In this subsection, we consider the prior work on the problem only
for the memoryless and discrete Markov cases. 
In the memoryless case \(\m{w}\) and \(\m{q}\) are both 
product measures of the form 
\(\m{w}\!=\!\otimes_{\tin=1}^{\blx}\m{w;\tin}\)
and
\(\m{q}\!=\!\otimes_{\tin=1}^{\blx}\m{q;\tin}\),
where \(\m{w;\tin}\) and \(\m{q;\tin}\) are measures on 
the same measurable space \((\outS_{\tin},\outA_{\tin})\). 
The memoryless case is stationary 
if \((\m{w;\tin},\m{q;\tin})\!=\!(\m{w;1},\m{q;1})\) 
for all \(\tin\). 
All of the results about the memoryless case mentioned 
in this subsection 
assume all \(\m{w;\tin}\)'s to be probability measures.
In the time-homogeneous discrete Markov case 
\(\m{w}\) and \(\m{q}\) are both given in terms of 
an initial \(\sigma\)-finite measure on a countable set \(\set{S}\)
and a discrete \(\sigma\)-finite transition measure from \(\set{S}\)
to \(\set{S}\); that is \(\m{w}\) and \(\m{q}\) are of the form 
\(\m{w}\!=\!\m{w;0}\otimes \tm{W;;\otimes\blx}\)
and
\(\m{q}\!=\!\m{q;0}\otimes \tm{Q;;\otimes\blx}\).
All of the results about the discrete Markov case mentioned 
in this subsection assume \(\m{w;0}\) to be a probability measure,
\(\tm{W}\) to be a transition probability, and 
\(\set{S}\) to be a finite set.

For the stationary memoryless 
case\footnote{Although \cite[Theorem 1.1]{strassen62} is 
	stated for the case when \(\outS_{1}\) is a finite set, proof 
	does not rely on that assumption and the extension for arbitrary 
	measurable space is explicitly mentioned in \cite[\S5]{strassen62}.} 
Strassen determined
\(\ln\NPDd{\varepsilon}{\m{q}}{\m{w}}\) 
---and \(\ln\NPD{\varepsilon}{\m{q}}{\m{w}}\) within the proof--- 
up to an \(\smallo{1}\) approximation error term
for every \(\varepsilon\!\in\!(0,1)\), \cite[Theorem 1.1]{strassen62}. 
The result for \(\ln\NPD{\varepsilon}{\m{q}}{\m{w}}\) is extended 
to the possibly non-stationary memoryless case under appropriate 
hypotheses with the additional assumption of \(\m{q}\) being
a probability measure, see \cite[Theorem 18]{moulin17}.
For the time-homogeneous discrete Markov case with a finite state
space \(\set{S}\), assuming \(\tm{W}\) is the transition probability
of an irreducible 
aperiodic Markov chain and log-likelihood ratios are non-lattice, 
the same result is proved in \cite{nagaevA02} for the case
when \(\m{q}\) is Markov probability measure.

For the possibly non-stationary memoryless case,
\cite[Theorem 3.1]{strassen62} approximates 
\(\ln\NPD{\cdot}{\m{q}}{\m{w}}\) on \((\delta,1\!-\!\delta)\) 
with an error less than \(\sfrac{140}{\delta^{8}}\) 
provided that \(\sqrt{\blx}\!\geq\!\sfrac{140}{\delta^{8}}\),
where \(\delta\) is constrained by certain average moment conditions
due to the error term in Berry--Esseen Theorem. 
In most cases of interest for any positive \(\delta\),
non-asymptotic  approximation for \(\ln\NPD{\cdot}{\m{q}}{\m{w}}\) on \((\delta,1\!-\!\delta)\)
by \cite[Theorem 3.1]{strassen62} has a uniform \(\bigo{1}\) approximation error. 
An equally tight approximation was established later in 
\cite[Lemma 14]{polyanskiythesis}, \cite[\S III.B]{elkayamF16}.
For the lossless source coding problem, i.e.,
when \(\m{q}\!=\!\m{\sharp}\), a qualitatively equivalent approximation 
is obtained for the memoryless case 
in\footnote{Note that for the lossless source coding problem
	\(\blx\f{R;;*}[\blx,\varepsilon]\) is essentially, 
	\(\ln\NPD{\varepsilon}{\m{\sharp}}{\m{w}}\)
	as a result of \eqref{eq:LosslessSourceCoding:Equivalence} 
	and 	\eqref{eq:KontoyiannisVerdu}}
both stationary \cite[(44)]{kontoyiannisV14}
and non-stationary \cite[Theorems 5 and 6]{GavalakisK21}
cases. 
For the time-homogeneous discrete Markov case with 
a finite state-space assuming that \(\tm{W}\) corresponds 
to an irreducible aperiodic Markov chain, 
the lower bound of the approximation 
is established in \cite[Theorem 20]{kontoyiannisV14}
and the upper bound of the approximation is conjectured 
in \cite{kontoyiannisV14}.
More recently, for the memoryless case an asymptotic approximation 
for \(\ln\NPD{\varepsilon_{\blx}}{\m{q}}{\m{w}}\) 
was established under the hypothesis 
\(\abs{\IGQF{\varepsilon_{\blx}}}=\smallo{\sqrt{\blx}}\)
with an approximation  error term of the form 
\(\bigo{\tfrac{(\IGQF{\varepsilon_{\blx}})^{4}}{\blx}}+\bigo{1}\), 
see \cite[Theorem 4]{yavasKE24}.

Both for the memoryless and Markov cases, 
the leading term in approximations for 
\(-\ln\NPD{\varepsilon}{\m{q}}{\m{w}}\) 
is the Kullback--Leibler divergence between \(\m{w}\)
and \(\m{q}\). 
Recall that for any probability 
measure \(\m{w}\) and \(\sigma\)-finite measure \(\m{q}\)
satisfying \(\m{w}\AC\m{q}\), 
the Kullaback--Leibler divergence between \(\m{w}\) and
\(\m{q}\) is defined as
\begin{align}
	\label{eq:def:KLD}
	\KLD{\m{w}}{\m{q}}
	&\DEF\EX[\m{w}]{\ln \der{\m{w}}{\m{q}}},			
\end{align}	
where \(\EX[\m{w}]{\cdot}\) is the expected value
for random variables on the probability space 		
\((\outS,\outA,\m{w})\), whenever the expectation 
on the right hand side exists.

Csiszar and 
Longo\footnote{There is a typo in \cite{csiszarL71}, 
	see \cite[Remark 3.7]{nakiboglu20F}.} 
used \cite[Theorem 1.1]{strassen62} to determine 
the behavior of \(\NPDd{e^{-\blx E }}{\m{w}}{\m{q}}\), 
for any fixed \(E\) value 
for the stationary memoryless case in \cite{csiszarL71}. 
In particular, they determined 
\(\ln\NPDd{e^{-\blx E }}{\m{w}}{\m{q}}\) for  \(E\!<\!\KLD{\m{w;1}}{\m{q;1}}\)  case
and
\(\ln(1-\NPDd{e^{-\blx E }}{\m{w}}{\m{q}})\) for  \(E\!>\!\KLD{\m{w;1}}{\m{q;1}}\)  case,
up to an \(\smallo{1}\) approximation error term
for a finite measure \(\m{q}\). The Kullback--Leibler divergence
\(\KLD{\m{w;1}}{\m{q;1}}\) acts as a threshold for 
the qualitative change in behavior of \(\NPDd{e^{-\blx E }}{\m{w}}{\m{q}}\)
with increasing \(\blx\): 
if  \(E\!<\!\KLD{\m{w;1}}{\m{q;1}}\), then  
\(\NPDd{e^{-\blx E }}{\m{w}}{\m{q}}\) converges to zero; 
on the other hand,
if  \(E\!>\!\KLD{\m{w;1}}{\m{q;1}}\), then
\(\NPDd{e^{-\blx E }}{\m{w}}{\m{q}}\)
converges to  one.
An equally tight bound is obtained via saddle point approximation 
in \cite[Theorem 2]{vazquezFKL18},
for the case when \(\m{w}\!\sim\!\m{q}\)  and \(\m{q}\) 
is probability measure.

The total variation norm of a signed measure \(\m{v}\)
on the measurable space \((\outS,\outA)\) is defined as
\begin{align}
	\label{eq:def:TotalVariationNorm}
	\norm{\m{v}}
	&\DEF \sup\nolimits_{\oev\in\outA} 
	\m{v}[\oev]\!+\!\abs{\m{v}[\outS\!\setminus\!\oev]}.
\end{align}
In \cite{csiszarL71},  Csiszar and Longo employ
a measure change argument via tilting and set
the value of \(E\) to \(\KLD{\m{v}}{\m{q}}\) 
for \(\m{v}=\sfrac{\m{v;\rno}}{\norm{\m{v;\rno}}}\) 
where \(\m{v;\rno}\) is the tilted measure, 
see \eqref{eq:def:TiltedMeasure} in the following for 
a formal definition.
For all \(\rno\in(0,1)\), a non-asymptotic approximation for 
\(\ln\NPDd{e^{-\KLD{\m{v}}{\m{q}}+\cramer{\blx}}}{\m{w}}{\m{q}}\) 
with \(\bigo{\sqrt{\blx}}\) approximation error term
is established in \cite[Theorem 5]{shannonGB67A} 
assuming \(\abs{\cramer{\blx}}\!=\!\bigo{\sqrt{\blx}}\) 
for the possibly non-stationary memoryless case,
prior to \cite{csiszarL71}, 
by invoking Chebyshev's inequality instead 
of \cite[Theorem 1.1]{strassen62}. 
More recently non-asymptotic approximations for 
\(\ln\NPDd{e^{-\KLD{\m{v}}{\m{q}}+\cramer{\blx}}}{\m{w}}{\m{q}}\) 
with \(\bigo{1}\) approximation error terms have been be obtained
under \(\abs{\cramer{\blx}}\!=\!\bigo{\sqrt{\blx}}\) hypothesis
by employing Berry--Esseen Theorem instead of Chebyshev's inequality
for the memoryless case 
see  \cite{nakiboglu19-ISIT,nakiboglu20F,lunguK24,theocharousK25,theocharousGK26}.
For \(\rno\!\in\!(0,1)\) case, an asymptotic approximation of similar nature 
were derived earlier in \cite{altugW14A} relying on  strong large deviation 
results of \cite{chagantyS93,bahadurR60}, rather than Berry--Esseen Theorem.
For \(\rno\!>\!1\) case, a \(\bigo{1}\) approximation for
\(\ln(1\!-\!\NPDd{e^{-\KLD{\m{v}}{\m{q}}+\cramer{\blx}}}{\m{w}}{\m{q}})\) 
was established in \cite{chengN20A} relying on Berry--Esseen Theorem.
Corresponding refined approximation for the Marov case has not been
reported before.

\subsection{Main Contributions}\label{sec:MainContributions}
The integral representations in \eqref{eq:Beta} rely
on the distribution of the likelihood ratios, which 
usually have a multiplicative form, e.g., consider 
the memoryless or Markov cases. 
The classical limit theorems and non-asymptotic approximations
in probability theory, however, usually have additive forms, 
i.e., they are stated for sums of random variables. 
Hence, it is more convenient to express
the integral representations in \eqref{eq:Beta} in terms of the
distributions of log-likelihoods rather than likelihoods. 
With\begin{subequations}\label{eq:Beta:L}~the changes 
of variable \(\tau\!=\!e^{\tin}\) and \(\tau\!=\!e^{-\tin}\),
\eqref{eq:Beta:CI} and \eqref{eq:Beta:CI:DF} become
\begin{align}
\label{eq:Beta:CI:L}
\NPD{\varepsilon}{\m{q}}{\m{w}}
&\!=\!\int_{-\infty}^{\infty}e^{\tin}
\abp{\m{w}[\ln\der{\m{q;\sim}}{\m{w}}\!>\!\tin]\!-\!\varepsilon}
\!\dif{\tin}
&
&\forall\varepsilon\!\geq\!0,
\\
\label{eq:Beta:CI:DF:L} 
&\!=\!\int_{-\infty}^{\infty}e^{-\tin}
\abp{\m{w}[\ln\der{\m{w;\sim}}{\m{q;\sim}}\!\leq\!\tin]\!-\!\varepsilon}
\!\dif{\tin}
&
&\forall\varepsilon\!\geq\!0.	
\end{align}
If\end{subequations}~the Kolmogorov distance of 	
the log-likelihood ratio distribution
\(\m{w}[\ln\der{\m{w;\sim}}{\m{q;\sim}}\!\leq\!\cdot]\)
to a Gaussian distribution is small, 
then one can approximate \(\NPD{\cdot}{\m{q}}{\m{w}}\) 
using that Gaussian distribution with the help of 
\eqref{eq:Beta:CI:DF:L}. 
Theorem \ref{thm:KDtoN} pursues this idea 
to characterize \(\NPD{\cdot}{\m{q}}{\m{w}}\) 
up to a bounded explicit multiplicative error term uniformly 
on all closed subsets of \((0,1)\). 
For the case when \(\m{w}\) and \(\m{q}\) are probability 
mass functions on a countable set a similar and
qualitatively equivalent one-shot bound
was derived in \cite[\S III.B]{elkayamF16}.

The customary approach in bounding \(\NPD{\varepsilon}{\m{q}}{\m{w}}\),  
adopted explicitly or implicitly in much of the prior work 
(some of which is cited in \S\ref{sec:PriorWorkOnApproximations}), 
first invokes a bound on \(\NPD{\varepsilon}{\m{q}}{\m{w}}\)
in terms of the likelihood-ratio quantiles
such as \cite[Lemma 2.4]{tan14}, see \cite[(15)]{nakiboglu26D}, 
and then bounds the likelihood-ratio quantiles. 
With the help of \eqref{eq:Beta:CI:DF:L}, we not only 
avoid using likelihood-ratio quantiles completely,
but also obtain tighter results with briefer analysis.
Furthermore, it should be noted that Theorem \ref{thm:KDtoN}
can also be proved by first expressing \(\NPD{\cdot}{\m{q}}{\m{w}}\)
in terms of the likelihood ratio quantiles 
using\footnote{Whenever \(\norm{\m{q;\sim}}\) is finite, 
	\eqref{eq:thm:SNPL:IOSD:2:L} can be used instead of \eqref{eq:thm:SNPL:IOSD:1:L}.} 
\eqref{eq:thm:SNPL:IOSD:1:L}  and then bounding
the likelihood ratio quantiles by invoking
\cite[(2.34)]{tan14}. %%%%%\cite[Proposition 2.1]{tan14} %\cite[(33)]{tomamichelH13},%\cite[Lemma 5]{tomamichelT13},

When applied together with tilting,
Kolmogorov distance to normality hypothesis for 
the log-likelihood ratio distribution simplifies 
the analysis in the large deviations regime and
leads to one-shot bounds, as well.  
Theorem \ref{thm:TKDtoN} pursues this approach
for \(\m{v}=\gamma\m{v;\rno}\) 
and for an appropriately bounded \(\tau\); 
to characterize
\(\NPD{\tau e^{-\KLD{\m{v}}{\m{q}}}}{\m{w}}{\m{q}}\) 
for \(\rno\!\in\!(0,1)\) and 
\(\norm{\m{w;\sim}}\!-\!\NPD{\tau e^{-\KLD{\m{v}}{\m{q}}}}{\m{w}}{\m{q}}\) 
for \(\rno\!>\!1\), upto a bounded multiplicative error term
by invoking Theorem \ref{thm:KDtoN}. Neither 
Theorem \ref{thm:TKDtoN}, nor a qualitatively equivalent bound 
has not appeared before to the best of our knowledge.

In the memoryless case, 
hypothesis of Theorems \ref{thm:KDtoN} and \ref{thm:TKDtoN} 
are implied by the Berry--Esseen Theorem
and Corollaries \ref{cor:Memoryless:KDtoN}
and \ref{cor:Memoryless:TKDtoN} follow.
Corollary \ref{cor:Memoryless:KDtoN} is qualitatively 
equivalent to the previously known best results of 
this kind both for hypothesis testing
\cite[Theorem 3.1]{strassen62},
\cite[Lemma 14]{polyanskiythesis}, 
\cite[\S III.B]{elkayamF16}
and for lossless source coding
\cite[(44), Theorems 17 and 18]{kontoyiannisV14},
\cite[Theorems 5 and 6]{GavalakisK21},
discussed in \S\ref{sec:PriorWorkOnApproximations}.
Likewise, Corollary \ref{cor:Memoryless:TKDtoN}
recovers previously known best results 
of its kind for both for hypothesis testing
\cite{nakiboglu19-ISIT,nakiboglu20F,chengN20A,lunguK24}
and for lossless source coding
\cite{theocharousK25,theocharousGK26},
discussed in \S\ref{sec:PriorWorkOnApproximations}.
Corollary \ref{cor:Memoryless:TKDtoN}
demonstrates for the \(\rno\!\in\!(0,1)\) case, 
in contrast to prior work,  
neither \(\m{w}\) nor \(\m{q}\) need to
be a finite measure for these approximations 
to hold.

For the time-homogeneous discrete Markov case if
\(\tm{W}\) corresponds to an irreducible aperiodic 
Markov chain satisfying Dobrushin--Doeblin condition, 
see \cite[(1.1)]{nagaev57}, \cite[(0.1)]{nagaev61},
then the hypothesis of Theorem \ref{thm:KDtoN}
follows from the functional Berry--Esseen Theorem 
of Nagaev \cite[Theorem 1]{nagaev61} and 
Corollary \ref{cor:DiscreteMarkov:KDtoN} follows.
For the lossless source coding problem, 
Corollary \ref{cor:DiscreteMarkov:KDtoN}
generalizes the lower bound established 
in \cite[Theorem 20]{kontoyiannisV14}
and establishes the improvement 
of \cite[Theorem 19]{kontoyiannisV14}
conjectured\footnote{\!\cite{kontoyiannisV14} points out
	that \cite[Theorems 19]{kontoyiannisV14}
	can be improved but only by ``extending the involved proof 
	of'' \cite[Theorems 17]{kontoyiannisV14}.}
in \cite{kontoyiannisV14}, 
without making the finite state-space
assumption of \cite{kontoyiannisV14}.
The approximation error of
Corollary \ref{cor:DiscreteMarkov:KDtoN} 
for \(\ln\NPD{\cdot}{\m{q}}{\m{w}}\) is \(\bigo{1}\),
which is worse than \(\smallo{1}\) approximation error
derived in \cite{nagaevA02} under the additional
finite state-space and non-lattice log-likelihood ratio
assumptions. 
Without non-lattice log-likelihood ratio assumption
\cite[Theorem 9.6]{watanabeH17} with 
\(\smallo{\sqrt{\blx}}\) approximation error,
which is qualitatively equivalent to \cite{Yushkevich53} for 
the lossless source coding,
is the best approximation we are aware of, even  
for the finite state-space case.

Corollary \ref{cor:DiscreteMarkov:TKDtoN} establishes 
for the time-homogeneous discrete Markov case with a countable state-space 
the approximation corresponding to 
the one reported in Corollary \ref{cor:Memoryless:TKDtoN}
for the memoryless case, relying on the concept of 
\(R\)-positivity \cite{Nummelin,vere-Jones67,seneta} 
and Doob's \(\f{h}\)-transform. 
That is Corollary \ref{cor:DiscreteMarkov:TKDtoN} 
establishes \(\bigo{1}\) approximations
for \(\ln\!\NPDd{\tau e^{-\KLD{\m{v}}{\m{q}}}}{\m{w}}{\m{q}}\) 
if  \(\rno\!\in\!(0,1)\) and for 
\(\ln(\norm{\m{w;\sim}}\!-\!\NPDd{\tau e^{-\KLD{\m{v}}{\m{q}}}}{\m{w}}{\m{q}})\)
if  \(\rno\!>\!1\), assuming \(\abs{\ln\tau}\!=\!\bigo{\sqrt{\blx}}\). 
Previously known best approximations in the same 
regime both for hypothesis testing
\cite{watanabeH17,Koopmans60,NakagawaK93B,Natarajan85}
and lossless source coding 
\cite{Vasek80,DavissonLS81,Natarajan85},
are \(\bigo{\text{poly}(\log\blx)}\)
rather than \(\bigo{1}\).
Furthermore, except for \cite{Koopmans60}, 
previous results were derived 
under the additional finite state-space assumption.

Corollaries \ref{cor:Memoryless:KDtoN} and \ref{cor:DiscreteMarkov:KDtoN}
are non-asymptotic results following from the Berry--Esseen Theorems;
they can be interpreted as third order non-asymptotic Stein's lemmas for the memoryless
and discrete Markov cases. 
Theorem \ref{thm:NPD:CentralLimitTheorem} establishes 
the second order Stein's lemma for
the case when  log-likelihood-ratio of a standard 
simple hypothesis testing problem satisfies 
the Central Limit Theorem,
using only Theorem \ref{thm:KDtoN} 
and the fact that convergence in distribution 
to the normal distribution is metrized by 
the Kolmogorov distance.
For the Markov case the fact that Central Limit Theorem 
implies the second order Stein's lemma was previously
pointed out in \cite{watanabeH17}, as well,
see \cite[Corollary 7.2 and Theorem 9.6]{watanabeH17}.
Theorem \ref{thm:NPD:CentralLimitTheorem} establishes 
the same result far more generally.

\subsection{Outline}\label{sec:outline}
In \S\ref{sec:Preliminaries}, we recall the concepts 
and results we rely on while deriving our main 
results in \S\ref{sec:Approximations}. 
In \S\ref{sec:LRandLLR}, we 
recall the likelihood-ratio distribution, 
log-likelihood-ratio distribution,
and certain elementary properties of them. 
In \S\ref{sec:NeymanPearsonFunction}, 
we review elementary properties of
\(\NPD{\cdot}{\m{q}}{\m{w}}\).
In \S\ref{sec:MeasureChangeIdentities}, we recall
the application of measure change identities 
for \(\NPD{\cdot}{\m{q}}{\m{w}}\) with tilting
discussed  \cite[\S III.C]{nakiboglu26D}. 
In \S\ref{sec:GaussianMillsRatio}, we define Gaussian Mills
ratio and review certain well-known bounds on it that will be 
helpful both in our analysis and in interpreting our results. 

In \S\ref{sec:Approximations}, we derive our main  results, 
Theorems \ref{thm:KDtoN} and \ref{thm:TKDtoN},
which approximate Neyman--Pearson functions under small Kolmogorov 
distance to normality hypothesis without and with tilting, respectively.

\S\ref{sec:Applications} is devoted to applications.
In \S\ref{sec:Memoryless}, we consider the memoryless case
and establish Corollaries \ref{cor:Memoryless:KDtoN}
and \ref{cor:Memoryless:TKDtoN}. 
In \S\ref{sec:DiscreteMarkov}, we consider time-homogeneous discrete
Markov case with a possibly countably infinite number of states,
and establish Corollaries \ref{cor:DiscreteMarkov:KDtoN}
and \ref{cor:DiscreteMarkov:TKDtoN}. 
In \S\ref{sec:Asymptotic}, we introduce the 
standard simple asymptotic hypothesis testing problem, 
in its complete measure theoretic generality,
and show that the Central Limit Theorem for 
the log-likelihood-ratio implies 
the second order Stein's lemma
in Theorem \ref{thm:NPD:CentralLimitTheorem}.

In \S\ref{sec:Discussion}, we discuss 
the broader implications of the spectral approach 
proposed in this paper for information transmission problems,
and highlight several interesting technical questions
that have became more manageable as a result of this work.

\section{Preliminaries}\label{sec:Preliminaries}
\subsection[The LR and LLR]{The Likelihood-Ratio and Log-Likelihood-Ratio}\label{sec:LRandLLR}
%Recall that the Lebesgue decomposition theorem holds 
%not only for finite measures but also for \(\sigma\)-finite measures, 
%see \cite[Theorem 5.5.3]{dudley} and \cite[\S32, Theorem C]{halmos}.
%As a consequence, Radon-Nikodym Theorem for finite measures
%%,see e.g., \cite[Theorem 5.5.4]{dudley},
%generalizes to the \(\sigma\)-finite measures,
%see \cite[\S3.2]{bogachev}, \cite[\S31, Theorem B]{halmos}.
%Thus for any two \(\sigma\)-finite measures \(\m{w}\) and \(\rfm\)  
%satisfying   \(\m{w}\AC\rfm\),  
%there is a non-negative \(\rfm\)-measurable function  \(\der{\m{w}}{\rfm}\),
%called the Radon-Nikodym derivative of \(\m{w}\) with respect to \(\rfm\). 
\begin{definition}\label{def:lr}
For any pair of \(\sigma\)-finite measures \((\m{w},\m{q})\) 
on the same measurable space,
the likelihood-ratio \(\f{\ylr;\m{w},\m{q}}[\cdot]\)
and the likelihood-ratio\begin{subequations}\label{eq:def:lr} 
distribution \(\scq{\cdot}{\m{w}}{\m{q}}\) are defined as
\begin{align}
\label{eq:def:lrf}
\f{\ylr;\m{w},\m{q}}
&\DEF
\begin{cases}
\infty 
&\text{if~\(\der{\m{q}}{(\!\m{w}+\m{q}\!)}\!=\!0\),}
\\
\der{\m{w;\sim}}{\m{q}}
&\text{if~\(\der{\m{q}}{(\!\m{w}+\m{q}\!)}\!>\!0\),}
\end{cases}		
\\
\label{eq:def:lrcdf}
\scq{\tau}{\m{w}}{\m{q}} 
&\DEF \int \IND{\f{\ylr;\m{w},\m{q}}\leq\tau} \dif{\m{w}}
&
&\forall \tau\!\in\!\numbers{R},	
\end{align}
where \(\m{w;\sim}\) is the \(\m{q}\)-absolutely~\end{subequations} 
continuous component of \(\m{w}\). 	
\end{definition}
Note that the likelihood-ratio distribution  \(\scq{\cdot}{\m{w}}{\m{q}}\)
depends only on the absolutely continuous components of 
\(\m{w}\) and \(\m{q}\) in each other, 
as an immediate consequence of Definition \ref{def:lr}:
\begin{align}
	\label{eq:lrcdf:ACequivalence}
	\scq{\cdot}{\m{w}}{\m{q}} 
	&=\scq{\cdot}{\m{w;\sim}}{\m{q;\sim}}, 	
\end{align}
where \(\m{q;\sim}\) is the \(\m{w}\)-absolutely 
continuous component of \(\m{q}\) and 
\(\m{w;\sim}\) is the \(\m{q}\)-absolutely component of 
\(\m{w}\). Furthermore, 
\begin{align}
	\label{eq:lrf}
	\f{\ylr;\m{q},\m{w}}
	&=\tfrac{1}{\f{\ylr;\m{w},\m{q}}}
	&
	&(\m{w}\!+\!\m{q})\text{-a.e.},
\end{align}
 with the understanding 
that \(\tfrac{1}{0}\) and \(\tfrac{1}{\infty}\)
stand for \(\infty\) and \(0\), respectively.
\begin{definition}\label{def:LRQ}
For any pair of \(\sigma\)-finite measures \((\m{w},\m{q})\) on 
the same measurable space, 
the likelihood-ratio quantiles (LRQs)
\(\lscq{\cdot}{\m{w}}{\m{q}}:\numbers{R}\!\mapsto\!\overline{\numbers{R}}\) 
and 
\(\uscq{\cdot}{\m{w}}{\m{q}}:\numbers{R}\!\mapsto\!\overline{\numbers{R}}\) 
are defined as
\begin{subequations}
\label{eq:def:LRQ}	
\begin{align}
\label{eq:def:LRQ:LSC}
\lscq{\varepsilon}{\m{w}}{\m{q}}
&\DEF \inf\left\{\gamma\in\numbers{R}:
\scq{\gamma}{\m{w}}{\m{q}}
\geq\varepsilon\right\}
&
&\forall\varepsilon\!\in\!\numbers{R},
\\
\label{eq:def:LRQ:USC}
\uscq{\varepsilon}{\m{w}}{\m{q}}
&\DEF \inf\left\{\gamma\in\numbers{R}:
\scq{\gamma}{\m{w}}{\m{q}}
>\varepsilon\right\}
&
&\forall\varepsilon\!\in\!\numbers{R}.	
\end{align}				
\end{subequations}	
\end{definition}	
Customarily approximations for \(\NPD{\cdot}{\m{q}}{\m{w}}\) are derived 
first by bounding \(\NPD{\cdot}{\m{q}}{\m{w}}\) in terms of LRQs. 
We avoid doing that with the help of  \eqref{eq:Beta:CI:DF}. 
A more detailed discussion of LRQs can be found 
in \cite[\S II.C]{nakiboglu26D}.

\begin{definition}\label{def:llr}
For any pair of \(\sigma\)-finite measures \((\m{w},\m{q})\) 
on the same measurable space, 
the log-likelihood-ratio \(\f{\llr;\m{w},\m{q}}[\cdot]\)
and the log-likelihood-ratio\begin{subequations}\label{eq:def:llr} 
distribution \(\gcdf{\llr}{\cdot}{\m{w}}{\m{q}}\) are defined as
\begin{align}
\label{eq:def:llrf}
\f{\llr;\m{w},\m{q}}
&\DEF
\begin{cases}
	\infty 
	&\text{if~\(\der{\m{q}}{(\m{w}+\m{q})}\!=\!0\),}
	\\
	\ln\der{\m{w;\sim}}{\m{q}}
	&\text{if~\(\der{\m{q}}{(\m{w}+\m{q})}\!>\!0\),}
\end{cases}		
\\
\label{eq:def:llrcdf}
\gcdf{\llr}{\tau}{\m{w}}{\m{q}}
&\DEF \int \IND{\f{\llr;\m{w},\m{q}}\leq\tau} \dif{\m{w}}
&
&\forall \tau\!\in\!\numbers{R},	
\end{align}
where \(\m{w;\sim}\) is\end{subequations}~the 
\(\m{q}\)-absolutely continuous component of \(\m{w}\). 	
\end{definition}
Note that definitions in 
\eqref{eq:def:lr} and \eqref{eq:def:llr} imply
\begin{align}
\label{eq:llr}
\f{\llr;\m{w},\m{q}}
&=\ln\f{\ylr;\m{w},\m{q}}
&
&(\m{w}\!+\!\m{q})\text{-a.e.,}
\\
\label{eq:llrcdf}
\gcdf{\llr}{\tau}{\m{w}}{\m{q}}
&=\scq{e^{\tau}}{\m{w}}{\m{q}}
&
&\forall \tau\!\in\!\numbers{R}.
\intertext{Thus identities \eqref{eq:lrcdf:ACequivalence} 
and \eqref{eq:lrf} imply}
\label{eq:llrcdf:ACequivalence}
\gcdf{\llr}{\tau}{\m{w}}{\m{q}}
&=\gcdf{\llr}{\tau}{\m{w;\sim}}{\m{q;\sim}}
&
&\forall \tau\!\in\!\numbers{R},
\\
\label{eq:llrf}
\f{\llr;\m{w},\m{q}}
&=-\f{\llr;\m{q},\m{w}}
&
&(\m{w}\!+\!\m{q})\text{-a.e.}	
\end{align}

The case when \(\gcdf{\llr}{\tau}{\m{w}}{\m{q}}\!=\!0\)
for all \(\tau\!\in\!\numbers{R}\) is the singular case 
because it happens iff \(\m{w}\) and \(\m{q}\) 
are mutually singular, i.e., \(\m{w}\!\perp\!\m{q}\).
Recall that 
\(\m{w}\perp\m{q}\Leftrightarrow\norm{\m{w;\sim}}\!=\!0
\Leftrightarrow\norm{\m{q;\sim}}\!=\!0\).
We call 
the case when the log-likelihood-ratio distribution is a function 
of the form \(\gcdf{\llr}{\cdot}{\m{w}}{\m{q}}:\numbers{R}\!\mapsto\!\{0,\lambda\}\) 
to be the trivial case
and 
the case when the likelihood-ratio distribution is a surjective (onto) function 
of the form \(\gcdf{\llr}{\cdot}{\m{w}}{\m{q}}:\numbers{R}\!\mapsto\!\{0,\lambda\}\) 
to be the trivial-non-singular case.
Note that the trivial-non-singular case happens iff 
\(\m{w}\not\perp\m{q}\) and
\(\f{\llr;\m{w},\m{q}}\!=\!\ln\zeta\) holds \(\m{w;\sim}\)-a.e. 
some \(\zeta\!\in\!(0,\infty)\). Note that in the trivial-non-singular 
case \(\norm{\m{w;\sim}}\!=\!\lambda\) and 
\(\norm{\m{q;\sim}}\!=\!\sfrac{\lambda}{\zeta}\)

For any pair of \(\sigma\)-finite measures \(\m{w}\) and \(\m{q}\)
---not necessarily  satisfying \eqref{eq:assumption:nonvoid}---
\eqref{eq:Beta:CI:DF:L}, which follows from \eqref{eq:Beta:CI:DF} 
with the change of variable \(\tau\!=\!e^{-\tin}\), can be written 
in term of the log-likelihood ratio distribution \(\gcdf{\llr}{\cdot}{\m{w}}{\m{q}}\),
as
\begin{align}
\label{eq:thm:SNPL:CI:DF:L}
\NPD{\varepsilon}{\m{q}}{\m{w}}
&=\int_{-\infty}^{\infty}
e^{-\tin}\abp{\gcdf{\llr}{\tin}{\m{w}}{\m{q}}-\varepsilon}
\dif{\tin}
&
&\forall\varepsilon\geq\!0.
\end{align}
\begin{remark}\label{rem:LLRQvsLRQ}
\(\gcdf{\llr}[\wedge]{\cdot}{\m{w}}{\m{q}}
\!:\!\numbers{R}\!\mapsto\!\overline{\numbers{R}}\) 
and \(\gcdf{\llr}[\vee]{\cdot}{\m{w}}{\m{q}}
\!:\!\numbers{R}\!\mapsto\!\overline{\numbers{R}}\),
i.e., the log-likelihood ratio quantiles, 
can be defined using the definition of the likelihood ratio 
quantiles by replacing \(\scq{\cdot}{\m{w}}{\m{q}}\) 
with \(\gcdf{\llr}{\cdot}{\m{w}}{\m{q}}\)
in \eqref{eq:def:LRQ}. Then 
\(\gcdf{\llr}[\wedge]{\cdot}{\m{w}}{\m{q}}
\!=\!\ln\lscq{\cdot}{\m{w}}{\m{q}}\)
and \(\gcdf{\llr}[\vee]{\cdot}{\m{w}}{\m{q}}
\!=\!\ln\uscq{\cdot}{\m{w}}{\m{q}}\), 
with the understanding that
\(\ln(-\infty)\), \(\ln0\), and \(\ln\infty\) stand
for \(-\infty\), \(-\infty\), and \(\infty\),
respectively.
Furthermore, if \(\norm{\m{q;\sim}}\!<\!\infty\), 
then \cite[(61j), Theorem 1]{nakiboglu26D} implies
\begin{align}
\label{eq:thm:SNPL:IOSD:2:L}
\NPD{\varepsilon}{\m{q}}{\m{w}}
&=\norm{\m{q;\sim}}-\int_{0}^{\varepsilon}e^{-\f{f}[\tau]}\dif{\tau}
&
&\forall\varepsilon\!\geq\!0,		
\end{align}
for any  \(\f{f}\!:\!(0,\infty)\!\mapsto\!\numbers{R}\)  
s.t.  \(\gcdf{\llr}[\wedge]{\cdot}{\m{w}}{\m{q}}
\!\leq\!\f{f}[\cdot]\!\leq\!\gcdf{\llr}[\vee]{\cdot}{\m{w}}{\m{q}}\),
with the understanding \(e^{-\infty}=0\). 
More generally, if \eqref{eq:assumption:nonvoid} holds, 
i.e., in all non-void cases, the intergral representation established 
in \cite[(61g), Theorem 1]{nakiboglu26D} implies
\begin{align}
\label{eq:thm:SNPL:IOSD:1:L}
\NPD{\varepsilon}{\m{q}}{\m{w}}
&=\int_{\varepsilon}^{\infty}
e^{-\f{f}[\tau]}
\dif{\tau}
&
&\forall\varepsilon\!\geq\!0,	
\end{align}
for any  \(\f{f}\!:\!(0,\infty)\!\mapsto\!\numbers{R}\)    
s.t.  \(\gcdf{\llr}[\wedge]{\cdot}{\m{w}}{\m{q}}
\!\leq\!\f{f}[\cdot]\!\leq\!\gcdf{\llr}[\vee]{\cdot}{\m{w}}{\m{q}}\),
with the understanding \(e^{-\infty}\!=\!0\).
It is worth noting that if \(\norm{\m{w;\sim}}\) is finite,
then both \(\gcdf{\llr}[\vee]{\tau}{\m{w}}{\m{q}}\) and
\(\gcdf{\llr}[\wedge]{\tau}{\m{w}}{\m{q}}\) are infinite 
for all \(\tau\!>\!\norm{\m{w;\sim}}\).
\end{remark}

If \(\m{w}\) is a probability measure, then
\(\gcdf{\llr}{\cdot}{\m{w}}{\m{q}}\)
is the cumulative distribution of 
the extended real valued random variable \(\f{\llr;\m{w},\m{q}}\) 
in the probability space \((\outS,\outA,\m{w})\), 
as its name suggests.
Using the moments of \(\f{\llr;\m{w},\m{q}}\) one can bound
\(\NPD{\cdot}{\m{q}}{\m{w}}\) via \eqref{eq:thm:SNPL:CI:DF:L}.
For example, if \(\m{w}\) is a probability measure 
with a finite \(\EX[\m{w}]{\f{\llr;\m{w},\m{q}}^{2}}\),
then the Chebychev-Cantelli inequality and \eqref{eq:thm:SNPL:CI:DF:L} 
lead to the following non-asymptotic Stein's lemma,
which improves similar results reported before in
\cite[Lemma 15]{polyanskiythesis}, 
\cite[Lemma 59]{polyanskiyPV10}, 
\cite[(12)]{burnashev23}.
Proof of Lemma \ref{lem:NPD:ChebyshevCantelli},
which is elementary, is presented in 
Appendix \ref{sec:Proofs:SteinLemmas}
for completeness.
\begin{lemma}\label{lem:NPD:ChebyshevCantelli}
Let \(\m{w}\) be a probability measure and 
\(\m{q}\) be a \(\sigma\)-finite 
measure\begin{subequations}\label{eq:lem:NPD:ChebyshevCantelli}
satisfying \(\EX[\m{w}]{(\f{\llr;\m{w},\m{q}})^{2}}<\infty\), then 
\(\EX[\m{w}]{\f{\llr;\m{w},\m{q}}}\!\in\!\numbers{R}\) and
\begin{align}
	\label{eq:lem:NPD:ChebyshevCantelli:bound}
	\ln\tfrac{\Delta}{1+\Delta}\!-\!\sigma\sqrt{\tfrac{\varepsilon+\Delta}{1-\varepsilon}}	
	\!\leq\! 
	\ln\tfrac{\NPD{\varepsilon}{\m{q}}{\m{w}}}{1-\varepsilon}\!+\!\EX[\m{w}]{\f{\llr;\m{w},\m{q}}}
	&\!\leq\!\sigma\sqrt{\tfrac{1-\varepsilon}{\varepsilon}}
\end{align}		
for all \(\varepsilon\!\in\!(0,1)\), \(\Delta\!>\!0\), 
where
\(\sigma\DEF\sqrt{\EX[\m{w}]{\left(\f{\llr;\m{w},\m{q}}\!-\!\EX[\m{w}]{\f{\llr;\m{w},\m{q}}}\right)^{2}}}\).
%\(\sigma\) is defined as
%\begin{align}
%\label{eq:lem:NPD:ChebyshevCantelli:sigma}		
%\sigma
%&\DEF 
%\sqrt{\int \left(\ln \der{\m{w}}{\m{q}}
	%-\KLD{\m{w}}{\m{q}}\right)^{2}\dif{\m{w}}}.
%&
%&~
%\end{align}				
\end{subequations}	
\end{lemma}	
\begin{remark}
\(\ln\tfrac{1-\varepsilon}{\NPD{\varepsilon}{\m{q}}{\m{w}}}\) 
is called \(\varepsilon\)-hypothesis testing divergence and denoted by \(D_{h}^{\varepsilon}(\m{w}\Vert\m{q})\), see 
\cite[p. 7044]{tomamichelT13}, \cite[(2.6)]{tan14}. 
Note that for any probability measure \(\m{w}\), 
monotonicity of divided differences for convex functions 
and convexity of \(\NPD{\cdot}{\m{q}}{\m{w}}\)
imply that \(D_{h}^{\varepsilon}(\m{w}\Vert\m{q})\) is 
decreasing in \(\varepsilon\) and
\(D_{h}^{\varepsilon}(\m{w}\Vert\m{q})\geq -\ln \norm{\m{q;\sim}}\). 
Note that inequality holds as an equality 
for all \(\varepsilon\in(0,1)\) in the 
trivial case provided that \(\m{w}\AC\m{q}\). 		
\end{remark}

\subsection{Elementary Properties of \(\NPD{\cdot}{\m{q}}{\m{w}}\)}\label{sec:NeymanPearsonFunction}
The rNP-function \(\NPD{\cdot}{\m{q}}{\m{w}}\) is an extended real valued and convex. 
On the other hand, \eqref{eq:llrcdf:ACequivalence} 
and\begin{subequations}\label{eq:NPD:Obvious}~\eqref{eq:thm:SNPL:CI:DF:L} imply
\begin{align}
\label{eq:NPD:ACequivalence}
\NPD{\cdot}{\m{q}}{\m{w}}
&\!=\!\NPD{\cdot}{\m{q;\sim}}{\m{w;\sim}},
\\
\label{eq:NPD:Obvious:Negative}	
\NPD{\varepsilon}{\m{q}}{\m{w}}
&\!=\!\infty
&
&\forall\varepsilon<0,
\\
\label{eq:NPD:Obvious:Zero}	
\NPD{0}{\m{q}}{\m{w}}
&\!=\!\norm{\m{q;\sim}},
&
&
\\
\label{eq:NPD:Obvious:normWAC}	
\NPD{\varepsilon}{\m{q}}{\m{w}}
&\!=0\!
&
&\forall\varepsilon\!\geq\!\norm{\m{w;\sim}},		
\end{align}
Furthermore, in the non-void case, i.e., 
when \eqref{eq:assumption:nonvoid} holds,
\end{subequations}~the function
\(\NPD{\cdot}{\m{q}}{\m{w}}\!:\!(0,\norm{\m{w;\sim}})\!\mapsto\!(0,\norm{\m{q;\sim}})\) 
is decreasing and one-to-one, and hence invertible by
\cite[Theorem 1]{nakiboglu26D}.  
\begin{subequations}\label{eq:NDPInversion}
Given the definition in \eqref{eq:def:NPDr}, 
\(\NPD{\cdot}{\m{w}}{\m{q}}\!:\!(0,\norm{\m{q;\sim}})\mapsto(0,\norm{\m{w;\sim}})\) is the inverse 
of\footnote{If \(\norm{\m{w;\sim}}\!<\!\infty\), then 
	\(\norm{\m{w;\sim}}\) in \eqref{eq:NDPInversion:F}
	and
	\(0\) in \eqref{eq:NDPInversion:B} can be included in the intervals.
	If \(\norm{\m{q;\sim}}\!<\!\infty\), then 
	\(0\) in \eqref{eq:NDPInversion:F}
	and
	\(\norm{\m{q;\sim}}\) in \eqref{eq:NDPInversion:B} 
	can be included in the intervals.} 
\(\NPD{\cdot}{\m{q}}{\m{w}}\!:\!(0,\norm{\m{w;\sim}})\mapsto(0,\norm{\m{q;\sim}})\):
\begin{align} 
\label{eq:NDPInversion:F}	
\NPD{\NPD{\varepsilon}{\m{q}}{\m{w}}}{\m{w}}{\m{q}}
&=\varepsilon
&
&\forall \varepsilon\in(0,\norm{\m{w;\sim}}),
\\
\label{eq:NDPInversion:B}	
\NPD{\NPD{\tau}{\m{w}}{\m{q}}}{\m{q}}{\m{w}}
&=\tau
&
&\forall \tau\in(0,\norm{\m{q;\sim}}). 		
\end{align}
The identities in \eqref{eq:NPD:Obvious} 
and \eqref{eq:NDPInversion}
can be proved directly from the definition in \eqref{eq:def:NPDr},
without invoking \eqref{eq:thm:SNPL:CI:DF:L}
and \cite[Theorem 1]{nakiboglu26D}, explicitly.
\end{subequations}

In the singular case, i.e., when \(\m{w}\perp\m{q}\), NP-functions satisfy
\(\NPDd{\varepsilon}{\m{q}}{\m{w}}\!=\!\NPD{\varepsilon}{\m{q}}{\m{w}}\!=0\!\)
for all \(\varepsilon\!\geq\!0\).
Note that  a trivial-non-singular case can simultaneously be 
a void case.
In the trivial-non-singular-non-void case, rNP-function has the
following closed form expression 
\begin{align}
\label{eq:trivial-non-singular-non-void}	
\NPD{\varepsilon}{\m{q}}{\m{w}}
&=\norm{\m{q;\sim}}\abp{1\!-\!\tfrac{\varepsilon}{\norm{\m{w;\sim}}}}
&
&\forall \varepsilon\!\geq\!0.		
\end{align}

The effect of certain elementary modifications 
of \(\m{w}\) and \(\m{q}\) on \(\NPD{\cdot}{\m{q}}{\m{w}}\) 
given below follow from definition in \eqref{eq:def:NPDr} 
and evident pointwise relation 
that are valid for all \(\rv{T}\!\in\!\tmea{\outA}\). 
\begin{lemma}\label{lem:NPD:Elementary}
For any pair of \(\sigma\)-finite measures \((\m{w},\m{q})\) on 
the same measurable space \((\outS,\outA)\),
\(\NPD{\cdot}{\m{q}}{\m{w}}\) defined
\begin{subequations}\label{eq:lem:NPD:Elementary}in 
\eqref{eq:def:NPDr} satisfies
\begin{align}
\label{eq:lem:NPD:Elementary:ScalarMultiplication:mQ}
\NPD{\cdot}{\lambda\m{q}}{\m{w}}
&\!=\!\lambda\NPD{\cdot}{\m{q}}{\m{w}}
&
&\forall \lambda\!\in\!(0,\infty),
\\
\label{eq:lem:NPD:Elementary:ScalarMultiplication:mW}
\NPD{\cdot}{\m{q}}{\lambda\m{w}}
&\!=\!\NPD{\tfrac{\cdot}{\lambda}}{\m{q}}{\m{w}}
&
&\forall \lambda\!\in\!(0,\infty),
\\
\label{eq:lem:NPD:Elementary:Monotonicity:mQ}
\NPD{\cdot}{\m{\mu}}{\m{w}}
&\!\leq\!\NPD{\cdot}{\m{q}}{\m{w}}
&
&\forall\m{\mu}:\der{\m{\mu}}{\m{q}}\!\leq\!1\quad\m{q;\sim}\text{-a.e},
\\	
\label{eq:lem:NDP:Elementary:Monotonicity:mW}
\NPD{\cdot}{\m{q}}{\m{\mu}}
&\!\geq\!\NPD{\cdot}{\m{q}}{\m{w}}
&
&\forall\m{\mu}:\der{\m{w;\sim}}{\m{\mu}}\leq 1\quad\m{\mu}\text{-a.e},	
\end{align}			
where \(\m{w;\sim}\) 
is\end{subequations}~the \(\m{q}\)-absolutely component of \(\m{w}\)	
and \(\m{q;\sim}\) is the \(\m{w}\)-absolutely component of \(\m{q}\).
\end{lemma}

\subsection{Measure Change Identities With Tilting}\label{sec:MeasureChangeIdentities}
\begin{definition}\label{def:Tilted} 
For any pair of \(\sigma\)-finite measures \((\m{w},\m{q})\) 
\begin{subequations}\label{eq:def:Tilted} 
satisfying \(\m{w}\not\perp\m{q}\) and real number \(\rno\),
the tilted measure \(\m{v;\rno;\m{w},\m{q}}\) is defined 
as the following \(\m{w;\sim}\)-equivalent measure
\begin{align}
\label{eq:def:TiltedMeasure}
\der{\m{v;\rno;\m{w},\m{q}}}{\m{q}}
&\DEF (\der{\m{w;\sim}}{\m{q}})^{\rno}
&
&\m{q}\text{-a.e.}.
\intertext{Domain of the tilted measure's finiteness \(\SGBdomain{\m{w}}{\m{q}}\) is defined as}
\label{eq:def:Tilted:NormalizationFactor:domain} 
\SGBdomain{\m{w}}{\m{q}}
&\DEF\{\rno\in\numbers{R}:\norm{\m{v;\rno;\m{w},\m{q}}}<\infty\}.	
\end{align}	
\end{subequations} 	
\end{definition}
Note that the tilted measure \(\m{v;\rno;\m{w},\m{q}}\) also satisfies 
\begin{align}
\label{eq:TiltedMeasure}
\der{\m{v;\rno;\m{w},\m{q}}}{\m{w}}
&=(\der{\m{q;\sim}}{\m{w}})^{1-\rno}
&
&\m{w}\text{-a.e.}.		
\end{align}	
%Furthermore, \(\ln \norm{\m{v;\rno;\m{w},\m{q}}}\) is a convex function 
%as a result of H\"older's inequality \cite[Theorem 2.11.1]{bogachev}.
In the following, we denote \(\m{v;\rno;\m{w},\m{q}}\) 
simply by \(\m{v;\rno}\), whenever \(\m{w}\) and \(\m{q}\)
are clear from the context.

Definition \ref{def:Tilted} follows the information theorists approach 
to large deviations analysis that can be traced back to 
\cite{shannonGB67A,haroutunian68,augustin68,haroutunian77,augustin78}.
Customarily the tilted measure is defined as a probability measure
of the form \(\sfrac{\m{v;\rno}}{\norm{\m{v;\rno}}}\), 
e.g., \cite[Theorem 5 and (3.27)]{shannonGB67A} 
considering \(\rno\)'s in \((0,1)\). 
The primary advantage of avoiding the scaling is that
not only memorylessness but also Markov structure 
(and probably other structural assumption on \(\m{w}\) and \(\m{q}\)) 
are inherited by the tilted measure when there is no scaling, 
see \S\ref{sec:Memoryless} and \S\ref{sec:DiscreteMarkov}. 

For each \(\rno\in\SGBdomain{\m{w}}{\m{q}}\),
it is possible to express \(\NPD{\cdot}{\m{q}}{\m{w}}\) 
in terms of \(\NPD{\cdot}{\m{q}}{\m{v;\rno}}\), see
\cite[(79)]{nakiboglu26D}. 
Let \(\m{w}\) and \(\m{q}\) be \(\sigma\)-finite measures 
satisfying \eqref{eq:assumption:nonvoid},
then for any \(\rno\!\in\!\SGBdomain{\m{w}}{\m{q}}\)
\begin{subequations}\label{eq:TiltedCharacterization}
and \(\varepsilon\!\in\!(0,\norm{\m{w;\sim}})\)
\begin{align}
\label{eq:TiltedCharacterization:Q}
\NPD{\varepsilon}{\m{q}}{\m{w}}
&\!=\!\begin{cases}
	\norm{\m{q;\sim}}
	\!-\!\NPD{\mdv{\varepsilon}{\m{v;\rno}}}{\m{q}}{\m{v;\rno}}	
	&\text{if~\(\rno\!<\!0\),}	
	\\
	\mdv{\varepsilon}{\m{v;\rno}}
	&\text{if~\(\rno\!=\!0\),}
	\\
	\NPD{\fav{\varepsilon}{\m{v;\rno}}}{\m{q}}{\m{v;\rno}}	
	&\text{if~\(\rno\!>\!0\),}	
\end{cases}	
\\
\label{eq:TiltedCharacterization:W}	
\varepsilon
&\!=\!\begin{cases}
	\NPD{\mdv{\varepsilon}{\m{v;\rno}}}{\m{w}}{\m{v;\rno}}	
	&\text{if~\(\rno\!<\!1\),}
	\\
	\fav{\varepsilon}{\m{v;\rno}}
	&\text{if~\(\rno\!=\!1\),}
	\\
	\norm{\m{w;\sim}}\!-\!
	\NPD{\fav{\varepsilon}{\m{v;\rno}}}{\m{w}}{\m{v;\rno}}	
	&\text{if~\(\rno\!>\!1\),}			
\end{cases}
\end{align}			
where \end{subequations}
\(\fav{\varepsilon}{\m{v;\rno}}\) and 
\(\mdv{\varepsilon}{\m{v;\rno}}\) are 
defined\begin{subequations}\label{eq:FAV-MDV}~as
\begin{align}
\label{eq:assumption:MeasureChange:FalseAlarm}	
\fav{\varepsilon}{\m{v;\rno}}
&\DEF 
\displaystyle{\int}
\rv{T;\varepsilon}\dif{\m{v;\rno}}
&
&\forall\varepsilon\!\in\!\left(0,\norm{\m{w;\sim}}\right),
\\
\label{eq:assumption:MeasureChange:MissedDetection}	
\mdv{\varepsilon}{\m{v;\rno}}
&\DEF 
\displaystyle{\int}
\left(1\!-\!\rv{T;\varepsilon}\right)
\dif{\m{v;\rno}}
&
&\forall\varepsilon\!\in\!\left(0,\norm{\m{w;\sim}}\right),
\end{align}
for\end{subequations}~any optimal randomized test \(\rv{T;\varepsilon}\)
for Type I error volume \(\varepsilon\) satisfying both 
\(\int\rv{T;\varepsilon}\dif{\m{w}}\!=\!\varepsilon\)
and 
\(\int\!\left(1\!-\!\rv{T;\varepsilon}\right)\dif{\m{q}}
\!=\!\NPD{\varepsilon}{\m{q}}{\m{w}}\)
.
Note that \eqref{eq:assumption:MeasureChange:FalseAlarm}	
and \eqref{eq:assumption:MeasureChange:MissedDetection}	
imply
\begin{align}
\label{eq:MeasureChange}
\fav{\varepsilon}{\m{v;\rno}}
+
\mdv{\varepsilon}{\m{v;\rno}}
&=\norm{\m{v;\rno}}
&
&\forall\varepsilon\!\in\!\left(0,\norm{\m{w;\sim}}\right).	
\end{align}
%Furthermore, invoking \eqref{eq:NDPInversion}, 
%we can express the function 
%\(\fav{\cdot}{\m{v;\rno}}:(0,\norm{\m{w;\sim}})\mapsto(0,\norm{\m{v;\rno}})\) 
%in two distinct ways:
%\begin{subequations}\label{eq:TiltedCharacterizationV}
%\begin{align}
%	\label{eq:TiltedCharacterization:VQ}	
%\fav{\varepsilon}{\m{v;\rno}}
%&\!=\!\begin{cases}
%	\norm{\m{v;\rno}}
%	-\NPD{\norm{\m{q;\sim}}\!-\!\NPD{\varepsilon}{\m{q}}{\m{w}}}{\m{v;\rno}}{\m{q}}	
%	&\text{if~\(\rno\!<\!0\),}
%	\\
%	\norm{\m{v;\rno}}-\NPD{\varepsilon}{\m{q}}{\m{w}}
%	&\text{if~\(\rno\!=\!0\),}
%	\\
%	\NPD{\NPD{\varepsilon}{\m{q}}{\m{w}}}{\m{v;\rno}}{\m{q}}
%	&\text{if~\(\rno\!>\!0\),}			
%\end{cases}
%\\
%\label{eq:TiltedCharacterization:VW}	
%\fav{\varepsilon}{\m{v;\rno}}
%&\!=\!\begin{cases}
%	\norm{\m{v;\rno}}-\NPD{\varepsilon}{\m{v;\rno}}{\m{w}}	
%	&\text{if~\(\rno\!<\!1\),}
%	\\
%	\varepsilon
%	&\text{if~\(\rno\!=\!1\),}
%	\\
%	\NPD{\norm{\m{w;\sim}}\!-\!\varepsilon}{\m{v;\rno}}{\m{w}}	
%	&\text{if~\(\rno\!>\!1\).}			
%\end{cases}		
%\end{align}
%\end{subequations}
For our purposes identities in \eqref{eq:TiltedCharacterization}
suffice. These identities are, however, special cases of 
a more general measure change lemma \cite[Theorem 2]{nakiboglu26D}.

\begin{remark}\label{rem:trivial-non-singular-tilting}
In the trivial-non-singular case 
\(\der{\m{w;\sim}}{\m{q}}\!=\!\zeta\) holds \(\m{w;\sim}\)-a.e.
for some \(\zeta\!\in\!(0,\infty)\). 
Thus \(\m{v;\rno}\!=\!\zeta^{\rno-1}\m{w;\sim}\!=\!\zeta^{\rno}\m{q;\sim}\) 
holds \(\forall\rno\!\in\!\numbers{R}\).
Furthermore, trivial-non-singular case is non-void iff
\(\norm{\m{q;\sim}}\!\in\!(0,\infty)\), which is equivalent to
\(\norm{\m{w;\sim}}\!\in\!(0,\infty)\) for the 
trivial-non-singular case.
In the trivial-non-singular-non-void case 
\(\zeta\!=\!\sfrac{\norm{\m{w;\sim}}}{\norm{\m{q;\sim}}}\),
and \(\fav{\varepsilon}{\m{v;\rno}}\!=\!\varepsilon\zeta^{\rno-1}\)
for all \(\rno\!\in\!\numbers{R}\) and 
\(\varepsilon\!\in\!(0,\norm{\m{w;\sim}})\).		
\end{remark}
\subsection{Gaussian Mills Ratio}\label{sec:GaussianMillsRatio}
Recall that the Gaussian \(Q\)-function \(\GQF{\cdot}\)
and the Gaussian Mills ratio \(\GMR{\cdot}\) are defined 
in terms of 
the standard Gaussian cumulative distribution function
\(\GCD{\cdot}\) and 
the standard Gaussian probability density 
function \(\GD{\cdot}\) as
\begin{align}
\label{eq:def:GQF}
\GQF{\tau}
&\DEF 1-\GCD{\tau}
&
&\forall \tau\in\numbers{R}
\\
\label{eq:def:GMR}
\GMR{\tau}
&\DEF\tfrac{\GQF{\tau}}{\GD{\tau}}
&
&\forall \tau\!\in\!\numbers{R}.			
\end{align}
Then \(\GMR{\cdot}\!:\!\numbers{R}\!\mapsto\!(0,\infty)\)
is a decreasing strictly convex and invertible function
because 
\(\ln \GMR{\cdot}\!:\!\numbers{R}\!\mapsto\!\numbers{R}\) 
is such a function by \cite{baricz08}.
Its multiplicative inverse \(\sfrac{1}{\GMR{\cdot}}\) 
is a convex functions as well, see \cite{gasullU14}.

Note that
\(\ln\GMR{\tau\!+\!\delta}\!>\!\ln\GMR{\tau}\!+\!\tfrac{\GMR{\tau}[']}{\GMR{\tau}}\delta\)
for all \(\tau\!\in\!\numbers{R}\) and \(\delta\!\neq\!0\)
where \(\GMR{\tau}[']\!=\!\der{}{\tau}\GMR{\tau}\)
because \(\ln\GMR{\cdot}\) is strictly convex.
Since \(\ln\GMR{\cdot}\) is strictly decreasing 
as well, we have
\begin{align}
\label{eq:GMRBound:multiplicative:GeneralA}
\GMR{\tau}\!>\! 
\GMR{\tau\!+\!\delta}
&\!>\!\GMR{\tau}e^{\frac{\GMR{\tau}[']}{\GMR{\tau}}\delta}
&
&\forall \tau\in\numbers{R},~\delta>0,	
\end{align}
On the other hand \(\sfrac{\GMR{\tau}[']}{\GMR{\tau}}\) is
non-decreasing because  \(\ln \GMR{\cdot}\) is convex.
Then using the identity 
\(\GMR{\tau}[']=\tau\GMR{\tau}-1\)
we get
\begin{align}
\label{eq:GMRBound:multiplicative:GeneralB}
\GMR{\tau}
&\!>\!\GMR{\tau\!+\!\delta}
\!>\!\GMR{\tau}e^{(\dinp-\frac{1}{\GMR{\dinp}})\delta}
&
&\forall \tau\!\geq\!\dinp,\delta\!>\!0,\dinp\!\in\!\numbers{R}.
\intertext{On that other hand 
	\(\tfrac{1}{\GMR{-1.3}}\leq0.19\). Hence}
\label{eq:GMRBound:multiplicative}
1.5\delta
&\!\geq\! 
\ln\!\tfrac{\GMR{\tau}}{\GMR{\tau+\delta}}
\!\geq\!0
&
&\forall \tau\geq-1.3,~\delta\geq0.	
\end{align}
Furthermore, 
\begin{align}
\label{eq:GMRBound:positive}
%\!\!\tfrac{\tau}{1+\tau^{2}}
%\!\leq\!
\tfrac{2}{\tau+\sqrt{\tau^2+ 4}}
%\!\vee\! 
%\tfrac{\sfrac{\pi}{2}}{\tau+\sqrt{\tau^{2}+ \sfrac{\pi}{2}}}   
\!\leq\! 
\GMR{\tau}
&\!\leq\!
\tfrac{2}{\tau+\sqrt{\tau^{2}+\sfrac{8}{\pi}}}			
&
&\forall\tau\geq 0,
\end{align}	
by \cite[(10), (11), (12)]{borjesson79} and \cite[7.1.13]{AbramowitzStegun}. 
\begin{subequations}~Let 
	the function \(\f{g}[\cdot,\cdot]:\numbers{R}\times(0,1)\mapsto(0,\infty)\) be
\begin{align}
\label{eq:def:SGMR}
\f{g}[\dinp,\varepsilon]	
&\DEF e^{\frac{\dinp^{2}}{2}}
\GQF{\dinp-\IGQF{\varepsilon}},
\\
\label{eq:SGMR:Alternative}
&=\tfrac{\GQF{\dinp-\IGQF{\varepsilon}}}{\GD{\dinp}\sqrt{2\pi}},
\\
\label{eq:SGMR}
&=\GMR{\dinp\!-\!\IGQF{\varepsilon}}
\GD{\IGQF{\varepsilon}}e^{\dinp\IGQF{\varepsilon}}.
\intertext{Then}
\notag
\pder{}{\varepsilon}\f{g}[\dinp,\varepsilon]	
&=-e^{\dinp{\IGQF\varepsilon}},
\\
\label{eq:SGMR:epsilon:partial}
&=\tfrac{-\f{g}[\dinp,\varepsilon]}{\GMR{\dinp-\IGQF{\varepsilon}}}\tfrac{1}{\GD{\IGQF{\varepsilon}}}.
%\\
%\notag
%&=\tfrac{-\f{g}[\dinp,\varepsilon]}{\GMR{\dinp-\IGQF{\varepsilon}}}\tfrac{\GMR{\abs{\IGQF{\varepsilon}}}}{\varepsilon\wedge(1-\varepsilon)}.
\end{align}	
\end{subequations}
%{\color{purple}		
%%Using \eqref{eq:GMRBound:positive} and
%%confirming numerically for  \(\tau\in(-1.3,0)\), 
%%one observe that
%%\begin{align}
%%\label{eq:GMRBound:extended}
%%\tfrac{2}{3+2\tau}
%%\!\leq\! 
%%\GMR{\tau}
%%&\!\leq\!
%%\tfrac{2}{\tau+\sqrt{\tau^{2}+1.1}}
%%&
%%&\forall \tau\geq-1.3.			
%%\end{align}
%\begin{align}
%\label{eq:SGMR:s:partial}
%\pder{}{\dinp}\f{g}[\dinp,\varepsilon]	
%&=\dinp\f{g}[\dinp,\varepsilon]	 
%-e^{\dinp\IGQF{\varepsilon}}\GD{\IGQF{\varepsilon}}
%\\
%\notag
%&=\left(\dinp-\tfrac{1}{\GMR{\dinp\!-\!\IGQF{\varepsilon}}}\right) 
%\f{g}[\dinp,\varepsilon]	 
%\end{align}
%\(\f{g}[\dinp,\varepsilon]\)
%is decreasing in \(\dinp\) if 
%\(\varepsilon\geq0.5\).
%}	

\section[Approximations for randomized-NP-function]{Approximations for randomized-NP-function via Kolmogorov Distance to Normality}\label{sec:Approximations}
The log-likelihood-ratio distributions converge to 
a Gaussian distribution in Kolmogorov distance 
as result of the Berry--Esseen Theorems 
non-asymptotically and Central Limit Theorem asymptotically,
under various structural assumptions. 
Inspired by this observation, in this section we will bound 
Neyman--Pearson functions assuming that 
of log-likelihood ratio distributions are close to
a Gaussian (i.e., Normal) distribution in Kolmogorov distance.
In particular, we first approximate \(\NPD{\cdot}{\m{q}}{\m{w}}\) 
assuming \(\gcdf{\llr}{\cdot}{\m{w}}{\m{q}}\) is close to a 
Gaussian distribution in Kolmogorov distance and 
then bound \(\NPD{\cdot}{\m{w}}{\m{q}}\) assuming 
\(\gcdf{\llr}{\cdot}{\gamma\m{v;\rno}}{\m{w}}\) is close 
to a Gaussian distribution in Kolmogorov distance.

\begin{theorem}\label{thm:KDtoN}
If \(\m{w}\) and \(\m{q}\) are \(\sigma\)-finite measures
\begin{subequations}\label{eq:thm:KDtoN}satisfying
\begin{align}
\label{eq:thm:KDtoN:hypothesis}
\sup\nolimits_{\dinp\in\numbers{R}}\abs{\gcdf{\llr}{\xi\!+\!\sigma\dinp}{\m{w}}{\m{q}}-\GCD{\dinp}}	
%\sup\nolimits_{\dinp\in\numbers{R}}\abs{\gcdf{\llr}{\xi\!-\!\sigma\dinp}{\m{w}}{\m{q}}-\GQF{\dinp}}	
&\leq \delta,		
\end{align}
for a \(\xi\!\in\!\numbers{R}\),
a \(\sigma\!>\!0\), and 
a \(\delta\!\in\!(0,1)\), then
\begin{align}\label{eq:thm:KDtoN:upperbound}	
\!\!\!\NPD{\varepsilon}{\m{q}}{\m{w}}		
&\!\leq\! 
e^{-\xi+\frac{\sigma^{2}}{2}}\GQF{\sigma\!-\!\IGQF{\varepsilon\!-\!\delta}}
&
&\forall \varepsilon\!\in\!(\delta,1+\delta),
\\
\label{eq:thm:KDtoN:lowerbound}	
\!\!\!\NPD{\varepsilon}{\m{q}}{\m{w}}		
&\!\geq\!
e^{-\xi+\frac{\sigma^{2}}{2}}\GQF{\sigma\!-\!\IGQF{\varepsilon\!+\!\delta}}
&
&\forall \varepsilon\!\in\!(0,1\!-\!\delta),
\intertext{Furthermore, if \(\varepsilon\!\in\!(\delta,1\!-\!\delta\!-\!\GQF{\sigma})\), then}
\label{eq:thm:KDtoN:Strassen}
\!\!\!\NPD{\varepsilon}{\m{q}}{\m{w}}		
&\!=\!
e^{\!-\!\xi+\sigma\tau}\GMR{\sigma\!-\!\tau}\GD{\tau}\Delta,
%&
%&\forall\varepsilon\!\in\!(\delta,1\!-\!\delta\!-\!\GQF{\!\sigma\!}),\!
\end{align}
where \(\tau\!=\!\IGQF{\varepsilon}\)
and\end{subequations}		
~\(\Delta\)~satisfies
~\(\abs{\ln\Delta}\leq\tfrac{\delta(\sigma+0.5)\sqrt{2\pi}}{(1-\varepsilon-\delta)\wedge(\varepsilon-\delta)}\).			
\end{theorem}
\begin{proof}[Proof of Theorem \ref{thm:KDtoN}]
Note that \(\norm{\m{w;\sim}}\in[1\!-\!\delta,1\!+\!\delta]\) 
by \eqref{eq:thm:KDtoN:hypothesis} because 
\(\lim_{\dinp\uparrow\infty}
\gcdf{\llr}{\dinp}{\m{w}}{\m{q}}
=\norm{\m{w;\sim}}\). 
Thus \(\m{w}\) and \(\m{q}\)
satisfy \eqref{eq:assumption:nonvoid}.
\begin{align}
\notag	
\NPD{\varepsilon}{\m{q}}{\m{w}}	
&\mathop{=}^{(a)}
\sigma \int_{-\infty}^{\infty} 
e^{-(\xi+\sigma \dinp)}
\abp{\gcdf{\llr}{\xi\!+\!\sigma\dinp}{\m{w}}{\m{q}}
\!-\!\varepsilon
}\dif{\dinp},
\\
\notag
&\mathop{\leq}^{(b)}
e^{-\xi}\sigma
\int_{-\infty}^{\infty} e^{-\sigma \dinp}
\abp{\GCD{\dinp}\!+\!\delta\!-\!\varepsilon}\dif{\dinp},
\\
\notag
&\mathop{=}^{(c)}
e^{-\xi}\sigma
\int_{\IGCD{\varepsilon-\delta}}^{\infty}
e^{-\sigma \dinp}
(\GCD{\dinp}\!+\!\delta\!-\!\varepsilon)\dif{\dinp},						
\end{align}			
where \((a)\) follows from 	\eqref{eq:thm:SNPL:CI:DF:L}
for \(\tin\!=\!\xi\!+\!\sigma\dinp\), 
\((b)\) follows from the hypothesis in 
\eqref{eq:thm:KDtoN:hypothesis},
\((c)\) holds because 
\(\GCD{\cdot}\!:\!\numbers{R}\!\mapsto\!(0,1)\) is an 
invertible and increasing function.
Then \eqref{eq:thm:KDtoN:upperbound} follows 
from \eqref{eq:GaussianSpectralIntegralIdentityAlternative}
established below for \(\lambda\!=\!\IGCD{\varepsilon\!-\!\delta}\).\vspace{-.1cm}
%\begin{align}
%\notag
%\int_{-\infty}^{\lambda}\!e^{\sigma\dinp}
%\left(\!\GQF{\dinp}\!-\!\GQF{\lambda}\right)\dif{\dinp}
%&\mathop{=}^{}
%\int_{-\infty}^{\lambda}e^{\sigma\dinp}
%\int_{\dinp}^{\lambda}\GD{\tau}
%\dif{\tau}\dif{\dinp},
%\\
%\notag
%&\mathop{=}^{}
%\int_{-\infty}^{\lambda}\GD{\tau}
%\int_{-\infty}^{\tau}e^{\sigma\dinp}
%\dif{\dinp}\dif{\tau},
%\\
%\notag
%&\mathop{=}^{}
%\int_{-\infty}^{\lambda}
%\tfrac{\GD{\tau}e^{\sigma\tau}}{\sigma}
%\dif{\tau},
%\\
%\notag 
%&\!\mathop{=}^{}
%e^{\frac{\sigma^{2}}{2}}
%\int_{-\infty}^{\lambda}
%\tfrac{\GD{\tau-\sigma}}{\sigma}\dif{\tau},
%\\
%%\label{eq:GaussianSpectralIntegralIdentityAlternative}
%&\!\mathop{=}^{}
%\tfrac{\GQF{\sigma-\lambda}}{\sigma\GD{\sigma}\sqrt{2\pi}}.				
%\end{align}	
\begin{align}
\notag
\!\!\!\int_{\lambda}^{\infty}\!e^{-\sigma\dinp}
\left(\!\GCD{\dinp}\!-\!\GCD{\lambda}\right)\dif{\dinp}
&\mathop{=}^{}
\int_{\lambda}^{\infty}e^{-\sigma\dinp}
\int_{\lambda}^{\dinp}\GD{\tau}
\dif{\tau}\dif{\dinp},
\\
\notag
&\mathop{=}^{}
\int_{\lambda}^{\infty}\GD{\tau}
\int_{\tau}^{\infty}e^{-\sigma\dinp}
\dif{\dinp}\dif{\tau},
\\
\notag
&\mathop{=}^{}
\tfrac{1}{\sigma}
\int_{\lambda}^{\infty}
\GD{\tau}e^{-\sigma\tau}
\dif{\tau}
\\
\notag 
&\!\mathop{=}^{}
\tfrac{1}{\sigma}
\int_{\lambda}^{\infty}e^{\frac{\sigma^{2}}{2}}\GD{\tau+\sigma}\dif{\tau},
\\
\label{eq:GaussianSpectralIntegralIdentityAlternative}
&\!\mathop{=}^{}\tfrac{1}{\sigma}e^{\frac{\sigma^{2}}{2}}\GQF{\sigma+\lambda}.		
\end{align}
\eqref{eq:thm:KDtoN:lowerbound} is established using 
the lower bound on \(\gcdf{\llr}{\xi\!-\!\sigma\dinp}{\m{w}}{\m{q}}\)
in \eqref{eq:thm:KDtoN:hypothesis}	by following a similar 
analysis.
It is worth mentioning that that both 
\eqref{eq:thm:KDtoN:upperbound}	and \eqref{eq:thm:KDtoN:lowerbound}	
can be derived using \eqref{eq:thm:SNPL:IOSD:1:L} 
instead of \eqref{eq:thm:SNPL:CI:DF:L}.

To establish \eqref{eq:thm:KDtoN:Strassen}, first note that 
for all \(\varepsilon\in(\delta,1-\delta)\) there exists a
\(\phi\!\in\!(\varepsilon\!-\!\delta,\varepsilon\!+\!\delta)\) 
satisfying \(\NPD{\varepsilon}{\m{q}}{\m{w}}\!=\!e^{-\xi}\f{g}[\sigma,\phi]\)
as a result of intermediate value theorem,
\eqref{eq:thm:KDtoN:upperbound}, \eqref{eq:thm:KDtoN:lowerbound}, 
 and the definition of \(\f{g}[\cdot,\cdot]\) in \eqref{eq:def:SGMR}. 
Since \(\ln\f{g}[\cdot,\cdot]\) is continuously differentiable 
in its second argument,  as a result of Taylor's theorem there exists
a \(\phi_{0}\) between \(\phi\) and \(\varepsilon\) such that
\begin{align}
\label{eq:KolmogorovDistance:3}	
\ln \f{g}[\sigma,\phi]
&=\ln \f{g}[\sigma,\varepsilon]
+(\phi-\varepsilon)\tfrac{\pdimpf[\f{g}]{\varepsilon}[\sigma,\phi_{0}]}{\f{g}[\sigma,\phi_{0}]}.
\intertext{On the other hand, using \eqref{eq:SGMR:epsilon:partial} we get}
\notag
\abs{\tfrac{\pdimpf[\f{g}]{\varepsilon}[\sigma,\phi_{0}]}{\f{g}[\sigma,\phi_{0}]}}
&=\tfrac{1}{\GMR{\sigma-\IGQF{\phi_{0}}}}\tfrac{\GMR{\abs{\IGQF{\phi_{0}}}}}{(1-\phi_{0})\wedge \phi_{0}},
\\
\notag
&\mathop{\leq}^{(a)} \tfrac{1}{\GMR{\sigma-\IGQF{\phi_{0}}}}\tfrac{\sqrt{\sfrac{\pi}{2}}}{(1-\phi_{0})\wedge \phi_{0}},
\\
\notag
&\mathop{\leq}^{(b)} \tfrac{1}{\GMR{\sigma-\IGQF{\varepsilon+\delta}}}\tfrac{\sqrt{\sfrac{\pi}{2}}}{(1-\phi_{0})\wedge \phi_{0}},
\\
\notag
&\mathop{\leq}^{(c)} \tfrac{1}{\GMR{2\sigma}}\tfrac{\sqrt{\sfrac{\pi}{2}}}{(1-\phi_{0})\wedge \phi_{0}},
\\
\notag
&\mathop{\leq}^{(d)} (\sigma+\sqrt{\sigma^{2}+1})\tfrac{\sqrt{\sfrac{\pi}{2}}}{(1-\phi_{0})\wedge \phi_{0}},
\\
\label{eq:KolmogorovDistance:4}	
&\mathop{\leq}^{(e)} (\sigma+0.5)\tfrac{\sqrt{2\pi}}{(1-\phi_{0})\wedge \phi_{0}},
&
&~\hspace{1cm}			
\end{align}		
where \((a)\) holds because 
\(\GMR{\tau}\!\leq\!\sqrt{\sfrac{\pi}{2}}\) for all \(\tau\!>\!0\)
by \eqref{eq:GMRBound:positive}%\cite[7.1.13]{AbramowitzStegun}
,
\((b)\) holds  because \(\GMR{\cdot}\) and \(\IGQF{\cdot}\)
are both decreasing functions
and \(\phi_{0}\!\in\!(\varepsilon\!-\!\delta,\varepsilon\!+\!\delta)\),
\((c)\) holds because 
\(\GMR{\cdot}\) and \(\IGQF{\cdot}\) are both decreasing functions,
\(\varepsilon\!+\!\delta\!\leq\! 1\!-\!\GQF{\sigma}\) by hypothesis,
and \(\IGQF{1\!-\!\dinp}\!=\!-\IGQF{\dinp}\)
for all  \(\dinp\!\in\!(0,1)\), 
\((d)\) follows from \eqref{eq:GMRBound:positive}%\cite[7.1.13]{AbramowitzStegun}
,
\((e)\) follows from \(\sqrt{\sigma^{2}\!+\!1}\!\leq\!\sigma\!+\!1\).
Thus 
\eqref{eq:thm:KDtoN:Strassen} follows from
\eqref{eq:KolmogorovDistance:3}, \eqref{eq:KolmogorovDistance:4},
and 
\(\phi_{0}\!\in\!(\varepsilon\!-\!\delta,\varepsilon\!+\!\delta)\).
\end{proof}		

Theorem \ref{thm:KDtoN} assumes the cumulative distribution 
function of the log-likelihood ratio \(\f{\llr;\m{w},\m{q}}\)
in the measure space \((\outS,\outA,\m{w})\) 
is close to that of a normal (Gaussian) distribution 
to bound \(\NPD{\cdot}{\m{q}}{\m{w}}\). 
Let the measure \(\m{v}\) be \(\m{v}=\gamma\m{v;\rno}\) 
for a positive constant \(\gamma\)
and tilted measure \(\m{v;\rno}\) for an 
\(\rno\!\in\!\SGBdomain{\m{w}}{\m{q}}\!\setminus\!\{0,1\}\).
If the cumulative distribution function of 
\(\f{\llr;\m{w},\m{q}}\) in 
the measure space \((\outS,\outA,\m{v})\)
is close to that of a normal distribution 
then the cumulative distributions of 
both \(\f{\llr;\m{v},\m{w}}\) 
and \(\f{\llr;\m{v},\m{q}}\) are close to 
normal distributions and hence both  
 \(\NPD{\cdot}{\m{q}}{\m{v}}\) and
\(\NPD{\cdot}{\m{w}}{\m{v}}\) can be bounded 
using Theorem \ref{thm:KDtoN}.
Furthermore, \(\NPD{\cdot}{\m{q}}{\m{w}}\) and 
\(\NPD{\cdot}{\m{w}}{\m{q}}\) can be expressed in
terms 
 \(\NPD{\cdot}{\m{q}}{\m{v}}\) and
\(\NPD{\cdot}{\m{w}}{\m{v}}\) 
using \eqref{eq:lem:NPD:Elementary:ScalarMultiplication:mQ}
and \eqref{eq:lem:NPD:Elementary:ScalarMultiplication:mW}
of Lemma \ref{lem:NPD:Elementary} 
and the measure change identities in\eqref{eq:TiltedCharacterization}.
This is the main idea behind Theorem \ref{thm:TKDtoN} given 
in the following.
\begin{theorem}\label{thm:TKDtoN}
Let \(\m{w}\) and \(\m{q}\) be \(\sigma\)-finite measures  
satisfying \(\ent{1}{\m{w}}{\m{q}}\!\in\!(0,\infty)\)
and assume that an
\(\rno\!\in\!\SGBdomain{\m{w}}{\m{q}}\cap(0,\infty)\)
\begin{subequations}\label{eq:thm:TKDtoN}satisfies
\begin{align}
	\label{eq:thm:TKDtoN:hypothesis}	
	\sup\nolimits_{\dinp\in\numbers{R}}\abs{\gcdf{\llr}{\xi\!+\!\sigma\dinp}{\gamma\m{v;\rno}}{\m{w}}-\GCD{\dinp}}	
	&\leq \delta,		
\end{align}
for a \(\gamma>0\),
a \(\xi\in\numbers{R}\), 
a \(\sigma>0\), and 
a \(\delta\!\in\!(0,\sfrac{1}{8})\).
Let \(\f{\eta}[\cdot]\) be
\begin{align}
	\label{eq:thm:TKDtoN:eta:definition}		
	\f{\eta}[\epsilon]
	&\DEF e^{\frac{\rno\xi-\ln\gamma}{1-\rno}+\frac{\rno^{2} \sigma^{2}}{2(1-\rno)^2}}
	\GQF{\tfrac{\rno \sigma}{\abs{1-\rno}}\!-\!\IGQF{\epsilon}}
\end{align}
for all \(\epsilon\!\in\!(0,1)\) for 
\(\xi\), \(\sigma\), \(\gamma\) and \(\rno\) of \eqref{eq:thm:TKDtoN:hypothesis}.

If \(\rno\!\in\!(0,1)\), then 
for all \(\epsilon\!\in\!(3\delta,1\!-\!3\delta)\) there exists a 
unique \(\phi\) satisfying \(\abs{\phi-\epsilon}\!<\!3\delta\) and
\begin{align}
\label{eq:thm:TKDtoN:zeroone}
\NPD{\f{\eta}[\epsilon]}{\m{w}}{\m{q}}
&\!=\!
e^{-\xi+\frac{\sigma^{2}}{2}}\GQF{\sigma\!-\!\IGQF{1-\phi}}.
\\
\intertext{~~If \(\rno\!\in\!(1,\infty)\), then for all 
	\(\epsilon\!\in\!(2\delta,1\!-\!2\delta)\) there exists a 
	unique \(\phi\) satisfying \(\abs{\phi-\epsilon}\!<\!2\delta\) such that}
\label{eq:thm:TKDtoN:oneinfinity}
\NPD{\f{\eta}[\epsilon]}{\m{w}}{\m{q}}
&\!=\!\norm{\m{w;\sim}}
\!-\!
e^{-\xi+\frac{\sigma^{2}}{2}}\GQF{\sigma\!-\!\IGQF{\phi}}.		
\end{align}
Furthermore, if \(\delta\!\leq\!\sfrac{1}{10}\)
and \(\widetilde{\eta}\in[\f{\eta}[\sfrac{3}{5}],\f{\eta}[\sfrac{2}{5}]]\),
then \(\exists\Delta\) satisfying  both
\(\abs{\ln\Delta}\!\leq\!\tfrac{0.43}{1\wedge \rno}\!+\!(\sigma\!+\!2.3)15\sqrt{2\pi}\delta\)
and
\begin{align}
\label{eq:thm:TKDtoN:Strassen}	
\hspace{-.05cm}\NPD{\widetilde{\eta}}{\m{w}}{\m{q}}
&\!=\!
\begin{cases}
\!\f{\theta}[\rno,\sigma]
\widetilde{\eta}^{\frac{\rno-1}{\rno}}
\gamma^{-\frac{1}{\rno}}\Delta\!
&\text{if~}\rno\!\in\!(0,1),\!
\\	
\!\norm{\m{w;\sim}}\!-\!
\f{\theta}[\rno,\sigma]
\widetilde{\eta}^{\frac{\rno-1}{\rno}}
\gamma^{-\frac{1}{\rno}}\Delta\!
&\text{if~}\rno\!>\!1,\!
\end{cases}		
\end{align}
where  
\(\f{\theta}[\rno,\sigma]\!=\!
\left(\sfrac{1}{2\pi}\right)^{\frac{1}{2\rno}}
(\GMR{\sfrac{\rno \sigma}{\abs{\rno-1}}})^{\frac{1-\rno}{\rno}}
\GMR{\sigma}\).		
\end{subequations}						
\end{theorem}
\begin{remark}
	Note that for all \(\rno\!\in\!(0,\infty)\) as \(\sigma\) 
	increases \(\f{\theta}[\rno,\sigma]\) is bounded above
	and below tightly by bounds on the Gaussian Mills ratio %\(\GMR{\cdot}\) 
	given in \eqref{eq:GMRBound:positive}:
	\(\f{\theta}\!\sim\!\tfrac{\rno}{\abs{1-\rno}}\left(\sigma\sqrt{2\pi}\right)^{-\sfrac{1}{\rno}}\)
	as \(\sigma\to\infty\). 
\end{remark}
\begin{proof}[Proof of Theorem \ref{thm:TKDtoN}]
Let us first establish  \eqref{eq:thm:TKDtoN:zeroone}
and \eqref{eq:thm:TKDtoN:oneinfinity}.
To that end we will first invoke Theorem \ref{thm:KDtoN} 
to bound \(\NPD{\cdot}{\m{w}}{\gamma\m{v;\rno}}\)
and \(\NPD{\cdot}{\m{q}}{\gamma\m{v;\rno}}\), and then 
employ \eqref{eq:TiltedCharacterization}
and Lemma \ref{lem:NPD:Elementary}.

Note that \eqref{eq:thm:TKDtoN:hypothesis} ensures that 
the hypothesis of Theorem \ref{thm:KDtoN} is satisfied for
\(\NPD{\cdot}{\m{w}}{\gamma\m{v;\rno}}\).
Thus Theorem \ref{thm:KDtoN} and the intermediate value theorem
imply that for all \(\epsilon\!\in\!(\delta,1\!-\!\delta)\) 
there exists a \(\phi\!\in\!(\epsilon\!-\!\delta,\epsilon\!+\!\delta)\) satisfying 
\begin{align}
	\label{eq:TKDtoN:01}
	\NPD{\epsilon}{\m{w}}{\gamma\m{v;\rno}}	
	&\!=\!e^{-\xi+\frac{\sigma^{2}}{2}}\GQF{\sigma\!-\!\IGQF{\phi}}
	&
	&=e^{-\xi}\f{g}[\sigma,\phi].
\end{align}

In order to apply Theorem \ref{thm:KDtoN} to bound
\(\NPD{\cdot}{\m{q}}{\gamma\m{v;\rno}}\), we need to 
first ensure that the hypothesis of Theorem \ref{thm:KDtoN} 
is satisfied for \(\NPD{\cdot}{\m{q}}{\gamma\m{v;\rno}}\). 
To that end, first note that \eqref{eq:def:TiltedMeasure} 
and \eqref{eq:TiltedMeasure} imply
\begin{align}
	\notag
	\f{\llr;\gamma\m{v;\rno},\m{w}}	
	&=\ln\gamma+(\rno-1) \f{\llr;\m{w},\m{q}}
	&
	&\m{v;\rno}\text{-a.e.},
	\\
	\notag	
	\f{\llr;\gamma\m{v;\rno},\m{q}}	
	&=\ln\gamma+\rno \f{\llr;\m{w},\m{q}}
	&
	&\m{v;\rno}\text{-a.e.}.	
	\intertext{Thus}
	\notag%\label{eq:TKDtoN:02}
	\f{\llr;\gamma\m{v;\rno},\m{q}}	
	&=\tfrac{\rno}{\rno-1}\f{\llr;\gamma\m{v;\rno},\m{w}}	
	\!+\!\tfrac{1}{1-\rno}\ln\gamma
	&
	&\m{v;\rno}\text{-a.e.}.		
\end{align}
Then \eqref{eq:thm:TKDtoN:hypothesis} 
implies\footnote{Note that Kolmogorov distance between 
a continuous function \(\f{f}\) and a monotonic 
function does not change if the monotonic function 
is replaced by its upper-semicontinuous or
lower-semicontinuous variants. 
Thus for any continuous function \(\f{f}[\cdot]\) 
we have
\begin{align}
\notag
\sup\nolimits_{\dinp\in\numbers{R}}
\abs{\gcdf{\llr}{\dinp}{\m{v}}{\m{q}}-\f{f}[\dinp]}
&=\sup\nolimits_{\dinp\in\numbers{R}}
\abs{\lim\nolimits_{\tau\uparrow\dinp}\gcdf{\llr}{\tau}{\m{v}}{\m{q}}-\f{f}[\dinp]}
\end{align}}
\begin{align}
\notag%\label{eq:TKDtoN:03}
\sup\nolimits_{\dinp\in\numbers{R}}\abs{\gcdf{\llr}{\tfrac{\ln\gamma-\rno\xi}{1-\rno}
	+\tfrac{\rno\sigma}{\abs{\rno-1}}\dinp}{\gamma\m{v;\rno}}{\m{w}}\!-\!\GCD{\dinp}}
	&\!\leq\!\delta.			
\end{align}	
Thus Theorem \ref{thm:KDtoN} and the intermediate value theorem
imply that for all \(\varkappa\!\in\!(\delta,1\!-\!\delta)\) 
there exists a \(\epsilon\!\in\!(\varkappa\!-\!\delta,\varkappa\!+\!\delta)\) satisfying 
\begin{align}
\label{eq:TKDtoN:04}
\NPD{\varkappa}{\m{q}}{\gamma\m{v;\rno}}	
&\!=\!
\f{\eta}[\epsilon].	
\end{align}
Note that \(\f{\eta}[\cdot]\) defined in 
\eqref{eq:thm:TKDtoN:eta:definition}
is invertible, decreasing, and continuous on \((0,1)\). 
On the other hand 
\(\gamma\norm{\m{v;\rno}}\!\in\!(1\!-\!\delta,1\!+\!\delta)\)
by \eqref{eq:thm:TKDtoN:hypothesis} and 
\(\NPD{\cdot}{\m{q}}{\gamma\m{v;\rno}}\) 
is invertible, decreasing, and continuous on 
\((0,\gamma\norm{\m{v;\rno}})\). 
Thus \eqref{eq:TKDtoN:04} defines an invertible 
increasing and continuous function, i.e., 
\(\f{\zeta}[\cdot]\DEF\f{\eta;;-1}[\NPD{\cdot}{\m{q}}{\gamma\m{v;\rno}}]\), 
on \((\delta,1-\delta)\) satisfying
\(\abs{\f{\zeta}[\varkappa]\!-\!\varkappa}\!\leq\!\delta\)
for all \(\varkappa\) in \((\delta,1-\delta)\).
Then \(\f{\zeta;;-1}[\cdot]\) is an increasing function 
and \((2\delta,1-2\delta)\) is a subset of 
the domain of \(\f{\zeta;;-1}[\cdot]\). 
Thus \eqref{eq:NDPInversion} and
\eqref{eq:lem:NPD:Elementary:ScalarMultiplication:mQ}
of Lemma \ref{lem:NPD:Elementary} imply 
\begin{align}
\notag
\f{\zeta;;-1}[\epsilon]
&=\NPD{\f{\eta}[\epsilon]}{\gamma\m{v;\rno}}{\m{q}}
&
&\forall \epsilon\!\in\!(2\delta,1\!-\!2\delta),
\\
\label{eq:TKDtoN:05}
&=\gamma\NPD{\f{\eta}[\epsilon]}{\m{v;\rno}}{\m{q}}
&
&\forall \epsilon\!\in\!(2\delta,1\!-\!2\delta),
\\
\label{eq:TKDtoN:06}
\abs{\epsilon-\f{\zeta;;-1}[\epsilon]}
&\leq \delta
&
&\forall \epsilon\!\in\!(2\delta,1\!-\!2\delta).	
\end{align}
On the other hand, 
\(\f{\eta}[\epsilon]\!\in\!(0,\norm{\m{q;\sim}})\) 
for all \(\epsilon\!\in\!(2\delta,1\!-\!2\delta)\)
by \eqref{eq:TKDtoN:04}. Thus 
\(\NPD{\f{\eta}[\epsilon]}{\m{w}}{\m{q}}\!\in\!(0,\norm{\m{w;\sim}})\)
for all \(\epsilon\!\in\!(2\delta,1\!-\!2\delta)\).
Applying \eqref{eq:TiltedCharacterization:Q}
for \(\rno\!>\!0\) and
\(\varepsilon\!=\!\NPD{\f{\eta}[\epsilon]}{\m{w}}{\m{q}}\)
and invoking \eqref{eq:NDPInversion:B}, we get
\begin{align}
\notag	
\f{\eta}[\epsilon]
&\!=\!\NPD{\fav{\NPD{\f{\eta}[\epsilon]}{\m{w}}{\m{q}}}{\m{v;\rno}}}{\m{q}}{\m{v;\rno}}
&
&\forall \epsilon\!\in\!(2\delta,1\!-\!2\delta).
\end{align}
Invoking \eqref{eq:NDPInversion} again, this time for  
\(\NPD{\cdot}{\m{q}}{\m{v;\rno}}\), we get
\begin{align}
\notag%\label{eq:TKDtoN:08}
\!\NPD{\f{\eta}[\epsilon]}{\m{v;\rno}}{\m{q}}
&\!=\!\fav{\NPD{\f{\eta}[\epsilon]}{\m{w}}{\m{q}}}{\m{v;\rno}}
&
&\forall \epsilon\!\in\!(2\delta,1\!-\!2\delta).
\end{align}
Thus \eqref{eq:TKDtoN:05} and \eqref{eq:TKDtoN:06} imply
\begin{align}
\label{eq:TKDtoN:09}	
\abs{\epsilon-\gamma\fav{\NPD{\f{\eta}[\epsilon]}{\m{w}}{\m{q}}}{\m{v;\rno}}}
&\leq \delta
&
&\forall\epsilon\!\in\!(2\delta,1\!-\!2\delta).		
\end{align}
Since \(\gamma\norm{\m{v;\rno}}\!\in\!(1\!-\!\delta,1\!+\!\delta)\)
by \eqref{eq:thm:TKDtoN:hypothesis}, using triangle inequality 
together with \eqref{eq:MeasureChange}, we get 
\begin{align}
\label{eq:TKDtoN:10}	
\abs{1-\epsilon-\gamma\mdv{\NPD{\f{\eta}[\epsilon]}{\m{w}}{\m{q}}}{\m{v;\rno}}}
&\leq 2\delta
&
&\forall\epsilon\!\in\!(2\delta,1\!-\!2\delta).	
\end{align} 
Recall that  \(\NPD{\f{\eta}[\epsilon]}{\m{w}}{\m{q}}\in(0,\norm{\m{w;\sim}})\)
for all \(\epsilon\!\in\!(2\delta,1-2\delta)\).
Thus \eqref{eq:lem:NPD:Elementary:ScalarMultiplication:mW}
of Lemma \ref{lem:NPD:Elementary} and
 \eqref{eq:TiltedCharacterization:W} imply the following
 identity for all \(\epsilon\) in \((2\delta,1-2\delta)\).
\begin{align}
\notag	
\NPD{\f{\eta}[\epsilon]}{\m{w}}{\m{q}}
&\!=\!\begin{cases}
\NPD{\gamma\mdv{\NPD{\f{\eta}[\epsilon]}{\m{w}}{\m{q}}}{\m{v;\rno}}}{\m{w}}{\gamma\m{v;\rno}}	
&\text{if~\(\rno\!<\!1\),}
\\
%\fav{\NPD{\f{\eta}[\epsilon]}{\m{w}}{\m{q}}}{\m{v;\rno}}
%&\text{if~\(\rno\!=\!1\),}
\\
\norm{\m{w;\sim}}\!-\!
\NPD{\gamma\fav{\NPD{\f{\eta}[\epsilon]}{\m{w}}{\m{q}}}{\m{v;\rno}}}{\m{w}}{\gamma\m{v;\rno}}	
&\text{if~\(\rno\!>\!1\).}			
\end{cases}	
\end{align}
Then
\eqref{eq:TKDtoN:01} and \eqref{eq:TKDtoN:10} 
imply \eqref{eq:thm:TKDtoN:zeroone};
and  
\eqref{eq:TKDtoN:01}, and \eqref{eq:TKDtoN:09} 
imply \eqref{eq:thm:TKDtoN:oneinfinity}.

We will establish \eqref{eq:thm:TKDtoN:Strassen}
by invoking \eqref{eq:thm:TKDtoN:zeroone}
and \eqref{eq:thm:TKDtoN:oneinfinity}
together with Taylor's theorem.
Note that \eqref{eq:thm:TKDtoN:eta:definition},
\eqref{eq:thm:TKDtoN:zeroone},
and \eqref{eq:thm:TKDtoN:oneinfinity} can
be\begin{subequations}\label{eq:TKDtoN:11}~expressed 
in terms of \(\f{g}[\cdot,\cdot]\) defined in 
\eqref{eq:def:SGMR} as
\begin{align}
	\f{\eta}[\epsilon]
	&=e^{\frac{\rno\xi-\ln\gamma}{1-\rno}}
	\f{g}[\tfrac{\rno \sigma}{\abs{1-\rno}},\epsilon],
	\\
	\NPD{\f{\eta}[\epsilon]}{\m{w}}{\m{q}}
	&\!=\!
	e^{-\xi}\f{g}[\sigma,1-\phi],
	\\
	\NPD{\f{\eta}[\epsilon]}{\m{w}}{\m{q}}
	&\!=\!\norm{\m{w;\sim}}
	\!-\!
	e^{-\xi}\f{g}[\sigma,\phi].	
\end{align}	
\end{subequations}
Let \(\epsilon\) be the unique solution of 
\(\widetilde{\eta}\!=\!\f{\eta}[\epsilon]\) 
in \([\sfrac{2}{5},\sfrac{3}{5}]\)
and \(\phi\) be the corresponding number 
in \((\epsilon\!-\!3\delta,\epsilon\!+\!3\delta)\)
satisfying \eqref{eq:thm:TKDtoN:zeroone} if \(\rno\!\in\!(0,1)\)
and \eqref{eq:thm:TKDtoN:oneinfinity} if \(\rno\!\in\!(1,\infty)\).
\begin{subequations}\label{eq:TKDtoN:12}
Since \(\ln\f{g}[\cdot,\cdot]\) is continuously differentiable 
in its second argument, there exists \(\epsilon_{0}\) between 
\(\epsilon\) and \(\phi\) satisfying 
\begin{align}
	\label{eq:TKDtoN:12A}	
	\ln\f{g}[\sigma,1\!-\!\phi]
	&\!=\!
	\ln \f{g}[\sigma,1\!-\!\epsilon]
	\!+\!\tfrac{\pdimpf[\f{g}]{\varepsilon}[\sigma,1\!-\!\epsilon_{0}]}{\f{g}[\sigma,1\!-\!\epsilon_{0}]}(\epsilon\!-\!\phi)
	\intertext{if \(\rno\!\in\!(0,1)\) and satisfying}
	\label{eq:TKDtoN:12B}	
	\ln\f{g}[\sigma,\phi]
	&\!=\!\ln\f{g}[\sigma,\epsilon]
	\!+\!\tfrac{\pdimpf[\f{g}]{\varepsilon}[\sigma,\epsilon_{0}]}{\f{g}[\sigma,\epsilon_{0}]}(\phi\!-\!\epsilon),	
\end{align}
for \(\rno\!\in\!(1,\infty)\).	
\end{subequations}
Note that \(\epsilon_{0}\!\in\!(\sfrac{1}{10},\sfrac{9}{10})\) 
in either case. Let us proceed with bounding 
\(\pdimpf[\f{g}]{\varepsilon}[\sigma,\epsilon_{0}]\)
for an \(\epsilon_{0}\!\in\!(\sfrac{1}{10},\sfrac{9}{10})\):
\begin{align}
\notag	
\abs{\tfrac{\pdimpf[\f{g}]{\varepsilon}[\sigma,\epsilon_{0}]}{\f{g}[\sigma,\epsilon_{0}]}}
&=\tfrac{1}{\GMR{\sigma-\IGQF{\epsilon_{0}}}}\tfrac{\GMR{\abs{\IGQF{\epsilon_{0}}}}}{(1-\epsilon_{0})\wedge \epsilon_{0}}
\\
\notag
&\mathop{\leq}^{(a)} 
\tfrac{1}{\GMR{\sigma+\IGQF{\epsilon_{0}}}}
\tfrac{\sqrt{\sfrac{\pi}{2}}}{(1-\epsilon_{0})\wedge \epsilon_{0}},
\\
\notag
&\mathop{\leq}^{(b)} 
\tfrac{5\sqrt{2\pi}}{\GMR{\sigma+\IGQF{\sfrac{1}{10}}}},
\\
\notag
&\mathop{\leq}^{(c)} \tfrac{5\sqrt{2\pi}}{\GMR{\sigma+1.3}},
\\
\notag
&\mathop{\leq}^{(d)}(\sigma\!+\!1.3\!+\!\sqrt{(\sigma\!+\!1.3)^{2}\!+\!4})
2.5\sqrt{2\pi},
\\
\label{eq:TKDtoN:13}	
&\mathop{\leq}^{(e)} (\sigma+2.3)5\sqrt{2\pi},			
\end{align}
where \((a)\) holds because 
\(\GMR{\tau}\!\leq\!\sqrt{\sfrac{\pi}{2}}\) for all \(\tau\!>\!0\)
by \eqref{eq:GMRBound:positive},%\cite[7.1.13]{AbramowitzStegun}
\((b)\) holds  because \(\GMR{\cdot}\) and \(\IGQF{\cdot}\)
are both decreasing functions
and \(\epsilon_{0}\!\in\!(0.1,0.9)\),
\((c)\) follows from \(\IGQF{\sfrac{1}{10}}\!<\!1.3\) and the monotonicity of 
\(\GMR{\cdot}\),
\((d)\) follows from \eqref{eq:GMRBound:positive},
\((e)\) follows from \(\sqrt{\tau^{2}\!+\!4}\!\leq\!\tau\!+\!2\)
for \(\tau\geq0\).

On the other hand, using
\eqref{eq:GMRBound:multiplicative}, \eqref{eq:SGMR},
and invoking worst case assumptions via
\(\IGQF{\sfrac{2}{5}}\leq 0.26\), 
\begin{subequations}\label{eq:TKDtoN:14}
we get
\begin{align}
\label{eq:TKDtoN:14A}	
\!\abs{\tfrac{1-\rno}{\rno}\ln\f{g}[\tfrac{\rno\sigma}{\abs{1-\rno}},\epsilon]
	\!+\!\ln\tfrac{\f{g}[\sigma,1-\epsilon]}{\f{\theta}[\rno,\sigma]}}
&\!\leq\!\tfrac{0.43}{\rno}
&
&\text{if~}\rno\!<\!1,
\\
\label{eq:TKDtoN:14B}	
\!\abs{\tfrac{1-\rno}{\rno}\ln\f{g}[\tfrac{\rno\sigma}{\abs{1-\rno}},\epsilon]
	\!+\!\ln\tfrac{\f{g}[\sigma,\epsilon]}{\f{\theta}[\rno,\sigma]}}
&\!\leq\!0.43
&
&\text{if~}\rno\!>\!1.		
\end{align}		
\end{subequations}
\eqref{eq:thm:TKDtoN:Strassen} follows from 
\eqref{eq:TKDtoN:11},
\eqref{eq:TKDtoN:12},
\eqref{eq:TKDtoN:13},
and
\eqref{eq:TKDtoN:14}.
%{\color{magenta}
%\begin{align}
%\notag
%\varpi
%&\!=\!\tfrac{1-\rno}{\rno}\ln\f{g}[\tfrac{\rno}{1-\rno}\sigma,\varepsilon]
%+\ln\f{g}[\sigma,1\!-\!\varepsilon]-\ln\f{\theta}[\rno,\sigma]
%\\
%\notag
%&\!=\!\tfrac{1-\rno}{\rno}\ln\tfrac{\GMR{\frac{\rno}{1-\rno}\sigma-\IGQF{\varepsilon}}}{\GMR{\frac{\rno}{1-\rno}\sigma}}
%\!+\!\ln\tfrac{\GMR{\sigma+\IGQF{\varepsilon}}}{\GMR{\sigma}}
%\!-\!\tfrac{(\IGQF{\varepsilon})^{2}}{2\rno}
%\intertext{For \(\rno\in(1,\infty)\)}
%\notag
%\varpi
%&\!=\!\tfrac{1-\rno}{\rno}\ln\f{g}[\tfrac{\rno}{\rno-1}\sigma,\varepsilon]
%+\ln\f{g}[\sigma,1\!-\!\varepsilon]
%-\ln\f{\theta}[\rno,\sigma]
%\\
%\notag
%&\!=\!\tfrac{1-\rno}{\rno}\ln\tfrac{\GMR{\frac{\rno}{\rno-1}\sigma-\IGQF{\varepsilon}}}{\GMR{\frac{\rno}{\rno-1}\sigma}}
%\!+\!\ln\tfrac{\GMR{\sigma-\IGQF{\varepsilon}}}{\GMR{\sigma}}
%\!-\!\tfrac{(\IGQF{\varepsilon})^{2}}{2\rno}
%\end{align}
%}
%{\color{blue}
%\begin{align}
%\notag	
%0.2533
%&\leq
%\IGQF{\sfrac{2}{5}}
%&=-\IGQF{\sfrac{3}{5}}
%&%=0.253347
%\leq 0.2534,
%\\	
%\notag	
%0.3186
%&\leq
%\IGQF{\sfrac{3}{8}}
%&=-\IGQF{\sfrac{5}{8}}
%&%=0.31863936
%\leq 0.3187,
%\\	
%\notag	
%0.6744
%&\leq
%\IGQF{\sfrac{1}{4}}
%&=-\IGQF{\sfrac{3}{4}}
%&%=0.67448975
%\leq 
%0.675,
%\\	
%\notag	
%1.150
%&\leq
%\IGQF{\sfrac{1}{8}}
%&=-\IGQF{\sfrac{7}{8}}
%&%=1.15034938
%\leq 
%1.151,
%\\	
%\notag	
%1.281
%&\leq
%\IGQF{\sfrac{1}{10}}
%&=-\IGQF{\sfrac{9}{10}}
%&%=1.281552
%\leq
%1.282.							
%\end{align}
%}	  	 		
\end{proof}	

\section{Applications}\label{sec:Applications}
Under appropriate structural assumptions on \(\m{w}\) and \(\m{q}\),
the hypotheses of Theorems \ref{thm:KDtoN} and \ref{thm:TKDtoN} 
follow from Berry--Essen theorems non-asymptotically 
and from Central Limit Theorem  asymptotically. 
We will explore these implications 
for possibly non-stationary (i.e., time-inhomogeneous) 
memorlyless case in \S\ref{sec:Memoryless}
and for time-homogeneous discrete (i.e., countable state-space) 
Markov case in \S\ref{sec:DiscreteMarkov}.
Then, we will describe the 
asymptotic simple hypothesis testing problem 
and show that the Central Limit Theorem
and Theorem \ref{thm:KDtoN} imply a
second order Stein's lemma in \S\ref{sec:Asymptotic}.

\subsection{Memoryless Case}\label{sec:Memoryless}
In the memoryless case, \(\m{w}\) and \(\m{q}\) 
are assumed to be product measures.
Since both the normalized tilted measure and the likelihood ratio
inherit the product structure, the finite length implications 
of Theorems \ref{thm:KDtoN} and \ref{thm:TKDtoN} 
are immediate even in the non-stationary case,
provided that appropriate moment conditions hold. 
In models with memory, relating tilting operation to the
structural assumptions of the model is the main technical 
challenge, as we will see for the Markov case in 
\S\ref{sec:DiscreteMarkov}.

The product measure is determined by the measure of the product 
events, see \cite[Theorem 3.3.1]{bogachev}.
The product of two \(\sigma\)-finite measures is 
a \(\sigma\)-finite measure because Cartesian product
of two countable sets is also countable. A more detail
discussion products of measures can be found 
in \cite[\S 3.3]{bogachev}.	
\begin{assumption}\label{assumption:Memorylessness}
	\(\m{w}\) and \(\m{q}\) are \(\sigma\)-finite product measures
	of the form \(\m{w}=\otimes_{\tin=1}^{\blx}\m{w;\tin}\)
	and \(\m{q}=\otimes_{\tin=1}^{\blx}\m{q;\tin}\)
	for some positive integer \(\blx\),
	where \(\m{w;\tin}\) and \(\m{q;\tin}\)
	are \(\sigma\)-finite measures
	on the measurable space \((\outS_{\tin},\outA_{\tin})\),
	for each \(\tin\!\in\!\{1,\ldots,\blx\}\).	
\end{assumption}
The memorylessness assumption implies 
the additivity log-likelihood ratios:
if \(\m{w}\) and \(\m{q}\) satisfy
Assumption \ref{assumption:Memorylessness}, then 
\begin{align}
	\label{eq:Memorylessness:LLRAdditivity}
	\f{\llr;\m{w},\m{q}}
	&=\sum\nolimits_{\tin=1}^{\blx}
	\f{\llr;\m{w;\tin},\m{q;\tin}}
	&
	&\m{w;\sim}\text{-a.e.}.		
\end{align}
If \(\m{w;\tin}\)'s are probability measures, 
then \eqref{eq:Memorylessness:LLRAdditivity} and 
Fubini's theorem \cite[Theorem 3.4.4]{bogachev}
imply the additivity of \(\KLD{\m{w}}{\m{q}}\)
and \(\ln\norm{\m{v;\rno;\m{w},\m{q}}}\) 
provided that corresponding summands, i.e.,
\(\KLD{\m{w;\tin}}{\m{q;\tin}}\)'s or 
\(\ln \norm{\m{v;\rno;\m{w;\tin},\m{q;\tin}}}\)'s,
are finite.\footnote{The additivity of \(\ln\norm{\m{v;\rno;\m{w},\m{q}}}\) 
	holds even when \(\m{w;\tin}\)'s are not necessarily probability measures.}

\begin{corollary}\label{cor:Memoryless:KDtoN}
Let \((\m{w},\m{q})\) be a pair of measures satisfying 
Assumption \ref{assumption:Memorylessness},
for which \(\m{w;\tin}\) is a probability measure
\begin{subequations}\label{eq:cor:Memoryless:KDtoN}satisfying 
\(\abs{\KLD{\m{w;\tin}}{\m{q;\tin}}}\!<\!\infty\)
for all \(\tin\), and let \(\xi\), \(\sigma\),  \(\tlx\), 
and \(\delta\) be
\begin{align}
	\label{eq:cor:Memoryless:KDtoN:xi}		
	\xi
	&\!=\!\KLD{\m{w}}{\m{q}}
	\\
	\label{eq:cor:Memoryless:KDtoN:sigma}		
	\sigma^{2}
	&\!=\!\int\!\left(\f{\llr;\m{w},\m{q}}\!-\!\KLD{\m{w}}{\m{q}}\right)^{2}\dif{\m{w}}
	\\
	\label{eq:cor:Memoryless:KDtoN:absolutethirdmoment}		
	\tlx
	&\!=\!\sum\nolimits_{\tin=1}^{\blx}\!
	\int\!\abs{\f{\llr;\m{w;\tin},\m{q;\tin}}\!-\!\KLD{\m{w;\tin}}{\m{q;\tin}}}^{3}
	\dif{\m{w}},	
	\\
	\label{eq:cor:Memoryless:KDtoN:delta}		
	\delta
	&\!=\!0.56\sfrac{\tlx}{\sigma^{3}}.	
\end{align}
If \(\sigma\!>\!0\) and \(\delta\!\in\!(0,\sfrac{1}{2})\),
then \eqref{eq:thm:KDtoN:upperbound},
\eqref{eq:thm:KDtoN:lowerbound},
and \eqref{eq:thm:KDtoN:Strassen}
of Theorem \ref{thm:KDtoN}
hold for \(\xi\), \(\sigma\), and \(\delta\) defined above.	
\end{subequations}		
\end{corollary}
\begin{remark}
	If \((\m{w},\m{q})\) satisfies
	Assumption \ref{assumption:Memorylessness},
	\(\m{w;\tin}\) is a probability measure satisfying 
	\(\abs{\KLD{\m{w;\tin}}{\m{q;\tin}}}\!<\!\infty\)
	for all \(\tin\), and \(\sigma\!=\!0\), then 
	we are in the trivial-non-singular case,
	\(\f{\llr;\m{w},\m{q}}\!=\!\KLD{\m{w}}{\m{q}}\)
	holds \(\m{w}\)-a.s.,
	\(\KLD{\m{w}}{\m{q}}\!=\!-\ln\norm{\m{q;\sim}}\), 
	and \eqref{eq:trivial-non-singular-non-void} imply
	\begin{align}
		\notag
		\NPD{\varepsilon}{\m{q}}{\m{w}}
		&=e^{-\KLD{\m{w}}{\m{q}}}\abp{1-\varepsilon}
		&
		&\forall \varepsilon\geq 0.		
	\end{align}
	Hence \eqref{eq:thm:KDtoN:upperbound},
	\eqref{eq:thm:KDtoN:lowerbound},
	and \eqref{eq:thm:KDtoN:Strassen}
	of Theorem \ref{thm:KDtoN} hold for \(\delta\!=\!0\).
\end{remark}

\begin{proof}[Proof of Corollary \ref{cor:Memoryless:KDtoN}]
	Note that \(\m{w;\tin}\AC\m{q;\tin}\) because 
	\(\abs{\KLD{\m{w;\tin}}{\m{q;\tin}}}\) is finite. 
	Thus \(\f{\llr;\m{w;\tin},\m{q;\tin}}=\ln\der{\m{w;\tin}}{\m{q;\tin}}\)
	holds \(\m{w}\)-a.s. 
	Furthermore, we can calculate the first moment and the variance of 
	\(\f{\llr;\m{w},\m{q}}\) under \(\m{w}\) using 
	\eqref{eq:Memorylessness:LLRAdditivity} 
	and Fubini's theorem \cite[Theorem 3.4.4]{bogachev}:
	\begin{align}
		\notag
		\KLD{\m{w}}{\m{q}}
		&\!=\!\sum\nolimits_{\tin=1}^{\blx}\!\KLD{\m{w;\tin}}{\m{q;\tin}}
		\\
		\notag
		\sigma^{2}
		&\!=\!\sum\nolimits_{\tin=1}^{\blx}\!
		\int\!\left(\ln \der{\m{w;\tin}}{\m{q;\tin}}\!-\!\KLD{\m{w;\tin}}{\m{q;\tin}}\right)^{2}\!\dif{\m{w;\tin}}.		
	\end{align}
	Furthermore \eqref{eq:thm:KDtoN:hypothesis} holds for \(\xi\), 
	\(\sigma\), and \(\delta\) defined in \eqref{eq:cor:Memoryless:KDtoN} 
	as a result of Berry--Esseen Theorem \cite{berry41,esseen42,shevtsova10}.	
\end{proof}
Implications of \eqref{eq:thm:KDtoN:Strassen} for \(\NPD{\cdot}{\m{q}}{\m{w}}\)
on closed subintervals of \((0,1)\) becomes more apparent
when considered for the stationary memoryless case, i.e., 
when \(\m{w;\tin}\!=\!\m{w;1}\) and \(\m{q;\tin}\!=\!\m{q;1}\)
for all \(\tin\) for some \(\m{w;1}\) and \(\m{q;1}\).
Note that \(\KLD{\m{w}}{\m{q}}=\blx\KLD{\m{w;1}}{\m{q;1}}\),
\(\sigma=\sigma_{1}\sqrt{\blx}\), and
\(\delta=\sfrac{\delta_{1}}{\sqrt{\blx}}\) for
some \(\sigma_{1}\) and \(\delta_{1}\) in the stationary case. 
Thus\footnote{To convert the hypothesis of \eqref{eq:thm:KDtoN:Strassen}
	to a lower bound on \(\sqrt{\blx}\), we employ the fact that
	\(\GQF{\dinp}\leq\tfrac{1}{\dinp\sqrt{2\pi}}\)
	for all \(\dinp\geq0\) .} 
for all \(\blx\geq (\tfrac{\sigma_{1}\delta_{1}+\sfrac{1}{\sqrt{2\pi}}}{\epsilon_{1} \sigma_{1}})^{2}\)
the following equality holds for all  \(\varepsilon\in[\epsilon_{1},1\!-\!\epsilon_{1}]\)
\begin{align}
	\NPD{\varepsilon}{\m{q}}{\m{w}}		
	&\!=\!\tfrac{\f{\Delta}[\varepsilon]}{\sqrt{2\pi}}
	e^{\!-\!\blx\KLD{\m{w;1}}{\m{q;1}}+\sqrt{\blx}\sigma_{1}\tau+\frac{\tau^{2}}{2}}
	\GMR{\sqrt{\blx}\sigma_{1}\!-\!\tau},
\end{align}
where \(\tau\!=\!\IGQF{\varepsilon}\), 
\(\abs{\ln\f{\Delta}[\varepsilon]}\!\leq\!\tfrac{(\sigma_{1}\sqrt{\blx}+0.5)\delta_{1}\sqrt{2\pi}}{\epsilon_{1}\sqrt{\blx}-\delta_{1}}\)
and the Gaussian Mills ratio  \(\GMR{\sqrt{\blx}\sigma_{1}\!-\!\tau}\) 
is bounded tightly by \eqref{eq:GMRBound:positive}
because \(\blx\geq (\tfrac{\sigma_{1}\delta_{1}+\sfrac{1}{\sqrt{2\pi}}}{\epsilon_{1} \sigma_{1}})^{2}\)
ensures \(\sqrt{\blx}\sigma_{1}\!\geq\!\IGQF{\epsilon_{1}}\!\geq\!\tau\). 

\begin{corollary}\label{cor:Memoryless:TKDtoN}
Let \((\m{w},\m{q})\) be a pair of measures satisfying 
Assumption \ref{assumption:Memorylessness}
for \((\m{w;\tin},\m{q;\tin})\) 
pairs\begin{subequations}\label{eq:cor:Memoryless:TKDtoN}~
satisfying 
\(\norm{\m{v;\rno;\m{w;\tin},\m{q;\tin}}}\!<\!(0,\infty)\) 
for all \(\tin\) 
for some  \(\rno\!\in\!(0,\infty)\!\setminus\!\{1\}\),
and let \(\xi\), \(\sigma\),  \(\tlx\), 
and \(\delta\) be
\begin{align}
	\label{eq:cor:Memoryless:TKDtoN:gamma}		
	\gamma
	&\!=\!\sfrac{1}{\norm{\m{v;\rno;\m{w},\m{q}}}}
	\\
	\label{eq:cor:Memoryless:TKDtoN:xi}		
	\xi
	&\!=\!\KLD{\m{v}}{\m{w}}
	\\
	\label{eq:cor:Memoryless:TKDtoN:sigma}		
	\sigma^{2}
	&\!=\! (\rno\!-\!1)^{2}\int\!\left(\f{\llr;\m{w},\m{q}}
	\!-\!\EX[\m{v}]{\f{\llr;\m{w},\m{q}}}\right)^{2}\dif{\m{v}},
	\\
	\label{eq:cor:Memoryless:TKDtoN:absolutethirdmoment}		
	\tlx
	&\!=\! \abs{\rno\!-\!1}^{3}
	\sum\nolimits_{\tin=1}^{\blx}
	\int\abs{\f{\llr;\m{w;\tin},\m{q;\tin}}-\EX[\m{v}]{\f{\llr;\m{w;\tin},\m{q;\tin}}}}^{3}\dif{\m{v}},	
	\\
	\label{eq:cor:Memoryless:TKDtoN:delta}		
	\delta
	&\!=\!0.56\sfrac{\tlx}{\sigma^{3}},	
\end{align}		
where \(\m{v}\!=\!\gamma\m{v;\rno;\m{w},\m{q}}\)\end{subequations}.
If \(\abs{\xi}\!<\!\infty\), \(\sigma\!>\!0\),
and \(\delta\!\in\!(0,\sfrac{1}{10})\)
then \eqref{eq:thm:TKDtoN:zeroone},
\eqref{eq:thm:TKDtoN:oneinfinity},
and \eqref{eq:thm:TKDtoN:Strassen}
of Theorem \ref{thm:TKDtoN}
hold for \(\gamma\), \(\xi\), \(\sigma\), \(\delta\) defined above.	
\end{corollary}
If the hypotheses\begin{subequations}\label{eq:SGB:identity} of 
Corollary \ref{cor:Memoryless:TKDtoN} hold, then
\begin{align}
	\label{eq:SGB:identity:W}
	\KLD{\m{v}}{\m{w}}
	&\!=\!(\rno\!-\!1)
	\EX[\m{v}]{\f{\llr;\m{w},\m{q}}}\!+\!\ln\gamma, 
	\\
	\label{eq:SGB:identity:Q1}
	\KLD{\m{v}}{\m{q}}
	&\!=\!\rno\EX[\m{v}]{\f{\llr;\m{w},\m{q}}}\!+\!\ln\gamma,
	\\
	\label{eq:SGB:identity:Q2}
	&\!=\!\tfrac{\rno\xi-\ln\gamma}{\rno-1}
\end{align}
for \(\m{v}\!=\!\gamma\m{v;\rno;\m{w},\m{q}}\).
The identities in \eqref{eq:SGB:identity} are present 
in \cite[Theorem 5]{shannonGB67A} 
for\end{subequations}~the case when \(\outS\) is a
finite set and \(\m{w}\) and \(\m{q}\) are 
probability measures.				
Note that the expression on the right hand side 
of \eqref{eq:SGB:identity:Q2} shows up in 
\eqref{eq:thm:TKDtoN:eta:definition} defining 
\(\f{\eta}[\cdot]\).

\begin{remark}
	If \((\m{w},\m{q})\) satisfies
	Assumption \ref{assumption:Memorylessness}
	for pairs \((\m{w;\tin},\m{q;\tin})\) satisfying
	\(\norm{\m{v;\rno;\m{w;\tin},\m{q;\tin}}}\!\in\!(0,\infty)\) 
	for all \(\tin\) for some  \(\rno\!\in\!(0,\infty)\),
	and \(\abs{\xi}\!<\!\infty\), \(\sigma\!=\!0\),
	then we are in the trivial-non-singular case,
	\(\f{\llr;\m{w},\m{q}}
	\!=\!\ln\norm{\m{w;\sim}}\!-\!\ln\norm{\m{q;\sim}}\)
	holds \(\m{w}\)-a.s.,
	\(\KLD{\m{v}}{\m{w}}\!=\!-\ln\norm{\m{w;\sim}}\),
	\(\KLD{\m{v}}{\m{q}}\!=\!-\ln\norm{\m{q;\sim}}\),
	and \eqref{eq:trivial-non-singular-non-void} imply
	\begin{align}
		\NPD{\tau}{\m{w}}{\m{q}}
		&=e^{-\KLD{\m{v}}{\m{w}}}\abp{1-\tau e^{\KLD{\m{v}}{\m{q}}}}
		&
		&\forall \tau\geq0.	
	\end{align}
	Hence, \eqref{eq:thm:TKDtoN:zeroone}
	\eqref{eq:thm:TKDtoN:oneinfinity},
	and \eqref{eq:thm:TKDtoN:Strassen}
	of Theorem \ref{thm:TKDtoN} holds for \(\delta\!=\!0\).
\end{remark}
\begin{proof}[Proof of Corollary \ref{cor:Memoryless:TKDtoN}]
	Since \(\norm{\m{v;\rno;\m{w;\tin},\m{q;\tin}}}\!<\!(0,\infty)\) 
	for all \(\tin\), \eqref{eq:Memorylessness:LLRAdditivity}  
	and Fubini's theorem \cite[Theorem 3.4.4]{bogachev} imply
	\begin{align}
		\notag	
		\norm{\m{v;\rno;\m{w},\m{q}}}
		&\!=\!\prod\nolimits_{\tin=1}^{\blx}
		\norm{\m{v;\rno;\m{w;\tin},\m{q;\tin}}},
		\\
		\notag
		\f{\llr;\m{v},\m{w}}
		&\!=\!\sum\nolimits_{\tin=1}^{\blx}
		\left[(\rno-1)\f{\llr;\m{w;\tin},\m{q;\tin}}-\ln\norm{\m{v;\rno;\m{w;\tin},\m{q;\tin}}}\right]
		&
		&\m{v}\text{-a.s.}.
		\intertext{Consequently, \(\m{v}\) inherits the product 
			structure of \(\m{w}\) and \(\m{q}\), i.e.,}
		\notag	
		\m{v}	
		&\!=\!\bigotimes\nolimits_{\tin=1}^{\blx}\tfrac{\m{v;\rno;\m{w;\tin},\m{q;\tin}}}{\norm{\m{v;\rno;\m{w;\tin},\m{q;\tin}}}}.
	\end{align}
	Thus \(\f{\llr;\m{v},\m{w}}\) is a sum of
	random variables that are independent under \(\m{v}\).
	Hence  \eqref{eq:thm:TKDtoN:hypothesis} holds for \(\gamma\), 
	\(\xi\), \(\sigma\), \(\delta\) defined in \eqref{eq:cor:Memoryless:TKDtoN} 
	as a result of Berry--Esseen Theorem \cite{berry41,esseen42,shevtsova10}.	
\end{proof}
Implications of \eqref{eq:thm:TKDtoN:Strassen} for \(\NPD{\cdot}{\m{q}}{\m{w}}\) 
in the memoryless case becomes more apparent when considered for the stationary
case:
If \(\m{w;\tin}\!=\!\m{w;1}\) and \(\m{q;\tin}\!=\!\m{q;1}\) for all \(\tin\) 
for some \(\m{w;1}\) and \(\m{q;1}\) satisfying 
\(\norm{\m{v;\rno;\m{w;1},\m{q;1}}}\!<\!(0,\infty)\) for some 
\(\rno\!\in\!(0,\infty)\!\setminus\!\{1\}\), then 
\(\ln\norm{\m{v;\rno;\m{w},\m{q}}}\!=\!\blx\ln\norm{\m{v;\rno;\m{w;1},\m{q;1}}}\),
\(\KLD{\m{v}}{\m{w}}\!=\!\blx\KLD{\m{v;1}}{\m{w;1}}\)
%\(\KLD{\m{v}}{\m{q}}\!=\!\blx\KLD{\m{v;1}}{\m{q;1}}\) 
for \(\m{v;1}\!=\!\sfrac{\m{v;\rno;\m{w;1},\m{q;1}}}{\norm{\m{v;\rno;\m{w;1},\m{q;1}}}}\), 
\(\sigma\!=\!\sigma_{1}\sqrt{\blx}\) and \(\delta\!=\!\sfrac{\delta_{1}}{\sqrt{\blx}}\). 
Let \(\f{\tau}[\cdot]\) be
\begin{align}
	\notag	
	%\label{eq:thm:TKDtoN:eta:definition}		
	\f{\tau}[\epsilon]
	&\DEF \tfrac{\rno^{2} \sigma^{2}}{2(1-\rno)^2}+\ln \GQF{\tfrac{\rno \sigma}{\abs{1-\rno}}\!-\!\IGQF{\epsilon}}.
\end{align}
For all \(\blx\geq (10 \delta_{1})^{2}\) and 
\(\tau_{1}\!\in\![\f{\tau}[\sfrac{3}{5}],\f{\tau}[\sfrac{2}{5}]]\), then \(\exists\Delta\) satisfying  both
\(\abs{\ln\Delta}\!\leq\!\tfrac{0.43}{1\wedge \rno}\!+\!(\sigma_{1}\!+\!(\sfrac{2.3}{\blx}))15\sqrt{2\pi}\delta_{1}\)
\begin{align}
	\notag	
	%\label{eq:thm:TKDtoN:Strassen}	
	&\!\NPD{e^{\tau_{1}-\blx\KLD{\m{v;1}}{\m{q;1}}}}{\m{w}}{\m{q}}
	\\
	\notag	
	&\hspace{.5cm}\!=\!
	\begin{cases}
		\Delta\f{\theta}_{\blx}
		e^{\frac{\rno-1}{\rno}\tau_{1}-\blx\KLD{\m{v;1}}{\m{w;1}}}\!,
		&\text{if~}\rno\!\in\!(0,1),\!
		\\	
		\norm{\m{w;1,\sim}}^{\blx}\!-\!
		\Delta\f{\theta}_{\blx}
		e^{\frac{\rno-1}{\rno}\tau_{1}-\blx\KLD{\m{v;1}}{\m{w;1}}}\!
		&\text{if~}\rno\!>\!1,\!
	\end{cases}	
\end{align}
where  
\(\f{\theta}_{\blx}\!=\!
\left(\sfrac{1}{2\pi}\right)^{\frac{1}{2\rno}}
(\GMR{\sfrac{\rno \sigma_{1}\sqrt{\blx}}{\abs{\rno-1}}})^{\frac{1-\rno}{\rno}}
\GMR{\sigma_{1}\sqrt{\blx}}\). As a result of \eqref{eq:GMRBound:positive}:
\(\f{\theta}\!\sim\!\tfrac{\rno}{\abs{1-\rno}}\left(\sigma_{1}\sqrt{2\pi \blx}\right)^{-\sfrac{1}{\rno}}\)
as \(\blx\to\infty\). 	
\subsection{Discrete Markov Case}\label{sec:DiscreteMarkov}
Tests between time-homogeneous \(\sigma\)-finite Markov measures 
provide a relatively simple model with memory 
for the simple hypothesis testing problem. 
To investigate the problem for Markov measures at a level of generality 
commensurate with our framework thus far, we must ---at the very least--- 
consider \(\sigma\)-bounded transition measures.
We defer this generalization to \S\ref{sec:Asymptotic}
and consider only the discrete models,
i.e., models with a countable state-space,
which are rich enough to illustrate some
of the most important subtleties of the problem and of ensuring 
the hypotheses of Theorems \ref{thm:KDtoN} and \ref{thm:TKDtoN}.

Let us recall standard notational conventions about
discrete Markov measures, first. 
For countable sets \(\inpS\) and \(\outS\), a discrete 
transition measure \(\tm{W}\) from \(\inpS\) into \(\outS\), 
is a function of the from
\(\tm{W}\!:\!\inpS\!\times\!\sss{\outS}\!\mapsto\![0,\infty]\),
satisfying 
\(\tm{W}[\dinp;\oev]\!=\!\sum_{\dout\in\oev}\tm{W}[\dinp;\{\dout\}]\)
for all \(\dinp\!\in\!\inpS\) and \(\oev\!\subset\!\outS\). 
With customary abuse of notation, we use \(\tm{W}[\dinp;\dout]\), 
rather than \(\tm{W}[\dinp;\{\dout\}]\) for singletons and 
employ \(\tm{W}\) to denote 
both the transition measure described above
and 
the corresponding countably infinite dimensional matrix with 
non-negative entries whose rows and columns correspond to 
elements of \(\inpS\) and \(\outS\), respectively.
With this interpretation, we define the support \(\supp{\tm{W}}\) 
of the discrete transition measure \(\tm{W}\) as the set of 
\((\dinp,\dout)\) pairs for which \(\tm{W}[\dinp;\dout]\) is positive:
\begin{align}
	\label{eq:def:Support}	
	\supp{\tm{W}}
	&\DEF\{(\dinp,\dout)\!\in\!\inpS\!\times\!\outS:\tm{W}[\dinp;\dout]\!>\!0\}.
\end{align} 
A discrete transition measure \(\tm{W}\) is called
\begin{itemize}
	\item \(\sigma\)-finite iff  
	\(\tm{W}[\dinp;\dout]\!<\!\infty~\forall\dinp\!\in\!\inpS,\dout\!\in\!\outS\),
	\item \(\sigma\)-bounded iff
	\(\sup_{\dinp\in\inpS,\dout\in\outS}\tm{W}[\dinp;\dout]\!<\!\infty\),
	\item bounded iff  
	\(\sup_{\dinp\in\inpS}\sum_{\dout}\tm{W}[\dinp;\dout]\!<\!\infty\),
	\item a transition probability  iff  
	\(\sum_{\dout}\!\tm{W}[\dinp;\dout]\!=\!1~\forall\dinp\!\in\!\inpS\).
\end{itemize}  
%\begin{definition}\label{def:DiscreteMarkovKernel}
\begin{subequations}\label{eq:def:DiscreteMarkovKernel}
	For any discrete \(\sigma\)-finite transition measure
	\(\tm{W}\) from \(\outS\) into \(\outS\)
	and \(\blx\!\in\!\numbers{Z}[+]\),
	discrete \(\sigma\)-finite transition measure
	\(\tm{W;;\otimes\blx\!}\) 
	from \(\outS\) into \(\outS_{1}^{\blx}\)
	and discrete transition measure 
	\(\tm{W;;\blx\!}\) from \(\outS\) into \(\outS\)
	are defined via their values for singletons as
	\begin{align}
		\label{eq:def:DiscreteMarkovKernel:Path}	
		\tm{W;;\otimes\blx\!}[\dout_{0};\dout_{1}^{\blx}]	
		&\DEF \prod\nolimits_{\jnd=1}^{\blx}
		\tm{W}[\dout_{\jnd-1};\dout_{\jnd}]
		&
		&\forall \dout_{0}^{\blx}\!\in\!\outS_{0}^{\blx},
		\\
		\label{eq:def:DiscreteMarkovKernel:KolmogorovChapman}
		\tm{W;;\blx\!}[\dout_{0};\dout_{\blx}]	
		&\DEF \sum\limits_{\dout_{1}^{\blx-1}\!\in\outS_{1}^{\blx-1}}
		\!\!\tm{W;;\otimes\blx\!}[\dout_{0};\dout_{1}^{\blx}]	
		&
		&\forall \dout_{0},\dout_{\blx}\!\in\!\outS.\!		
	\end{align}	
	For \(\sigma\)-bounded \(\tm{W}\)'s, 
	\(\tm{W;;\blx\!}\)'s are not necessarily, even, \(\sigma\)-finite.
	If \(\tm{W}\) is bounded, then \(\tm{W;;\blx\!}\) is
	also bounded and it is the \(n^{\text{th}}\) power of 
	\(\tm{W}\) as a countably infinite dimensional matrix. 
\end{subequations}	
%\end{definition} 
If \(\tm{W}\) is a transition probability, 
then \(\tm{W;;\otimes\blx\!}[\dout_{0};\cdot]\) 
and \(\tm{W;;\blx\!}[\dout_{0};\cdot]\) 
specify the probabilities of \(\blx\)-step trajectories (i.e., paths)  
and \(\blx\)-step transitions, respectively, for the corresponding
discrete Markov chain for the initial state \(\dout_{0}\).

The equivalence classes and related concepts about discrete Markov chains, 
e.g., \cite[\S 4.2]{gallagerSP}, \cite[\S 8.4]{shiryaev2019probability2}, 
extend naturally  to \(\sigma\)-finite discrete transition measures, 
\cite{vere-Jones67,seneta,Nummelin}, because they are in essence 
determined by the support of the transition probabilities as 
defined \eqref{eq:def:Support}.
Let \(\tm{W}\) be a \(\sigma\)-finite discrete transition measure 
from \(\outS\) to \(\outS\) and \(\supp{\tm{W}}\) be its support. 
Then a \(\dout\!\in\!\outS\) is accessible from an 
\(\dinp\!\in\!\outS\), i.e., \(\dinp\!\rightarrow\!\dout\), 
iff \(\exists\blx\!\in\!\numbers{Z}[+]\) such that 
\((\dinp,\dout)\!\in\!\supp{\tm{W;;\blx}}\).
States \(\dinp\) and \(\dout\) are equivalent, 
i.e. \(\dinp\!\leftrightarrow\!\dout\), iff both 
\(\dinp\!\rightarrow\!\dout\), 
and \(\dout\!\rightarrow\!\dinp\) hold. 
\(\supp{\tm{W}}\) partitions the set of states \(\outS\) into 
disjoint equivalence classes.
Each equivalence class \(\set{S}\) is either a singleton of 
the form \(\{\dinp\}\) satisfying \(\nexists\dout\in\outS\) 
such that \(\dinp\leftrightarrow\dout\), or it is a set 
satisfying for each of its elements \(\dinp\) 
the following condition: \(\dout\in\set{S}\) iff 
\(\dinp\leftrightarrow\dout\).
An equivalence class \(\set{S}\) is closed 
(i.e., essential according to \cite{seneta}) iff 
\((\dinp,\dout)\notin\supp{\tm{W}}\)
for all \(\dinp\!\in\!\set{S}\) and 
\(\dout\!\notin\!\set{S}\).
An equivalence class \(\set{S}\) is periodic iff 
\(\exists\blx_{0}\!\geq\!2\) such that 
\((\dinp,\dinp)\notin \supp{\tm{W;;\blx}}\) for all 
\(\dinp\!\in\!\set{S}\) unless \(\blx\) is an intiger 
multiple of \(\blx_{0}\). 
An equivalence class \(\set{S}\) is  aperiodic iff it is 
not periodic.
A discrete transition measure \(\tm{W}\) is said to be 
irreducible if it has a unique equivalence class
and 
indecomposable if it has a unique closed equivalence class. 	
%Generalization of these concept to transition measures 
%without discreteness is possible; but that discussion 
%is more nuanced \cite{Nummelin}

Both for the simple hypothesis testing problem and 
lossless source coding problem Markov transition measures of interest 
have typically been the ones associated with a time-homogeneous 
irreducible aperiodic Markov chains on a finite state-space. 
Such Markov chains have unique stationary distributions 
and the convergence of \(\blx\)-step transition probabilities to this unique 
stationary distribution is geometric, see \cite[Theorem 4.3.5]{gallagerSP}.
For Markov chains with countably infinite state-spaces 
the convergence of \(\blx\)-step transition probabilities to 
the stationary distribution is ensured for all initial states for 
positive-recurrent irreducible aperiodic Markov chains, 
see \cite[6.26]{gallagerSP}, 
\cite[Theorem 3, \S 8.6]{shiryaev2019probability2}. 
Even then, the convergence to the stationary distribution
is neither necessarily uniform over the states 
\cite[\S 6.3.3]{gallagerSP}, nor geometric.
For transition probabilities both 
Dobrushin--Doeblin condition 
and Doeblin's minorization condition
are necessary-and-sufficient conditions for 
the uniform geometric convergence of 
\(\blx\)-step transition probabilities to the stationary distribution 
of the Markov chain in total variation distance over the initial states, 
see \cite{Nummelin,nagaev57,nagaev61};
we state these conditions for the discrete case. 
Dobrushin--Doeblin condition immediately 
leads to specific convergence parameters.
Doeblin's minorization condition, on the other hand, 
can be extended without modification to transition measures
that are not transition probabilities.

A discrete transition probability \(\tm{W}\) 
from \(\outS\) to \(\outS\) satisfies
Dobrushin--Doeblin condition for \((k_{0},\delta_{0})\) 
iff constants \(k_{0}\!\in\!\numbers{Z}[+]\)
and \(\delta_{0}\!\in\!(0,1)\) satisfy,
see \cite[(1.1)--(1.4)]{nagaev57}, 
\begin{align}
	\label{eq:DobrushinDoeblin}	
	\norm{\tm{W;;k_{0}\!}[\dinp;\cdot]\!-\!\tm{W;;k_{0}\!}[\dout;\cdot]}
	&\!\leq\!2\delta_{0}
	&
	&\forall\dinp,\dout\!\in\!\outS.
	\intertext{If Dobrushin--Doeblin condition is satisfied, then
		there exist  constants 
		\(\gamma\!\in\!(0,\infty)\) and \(\rho\!\in\!(0,1)\) satisfying}
	\label{eq:DobrushinDoeblin:Alternative}	
	\norm{\m{p;\!\tm{W}}[\cdot]\!-\!\tm{W;;\blx\!}[\dout;\cdot]}	
	&%\!\leq\!\delta_{0}^{\lfloor\frac{\blx}{k_{0}}\rfloor}
	\!<\!2\gamma \rho^{\blx}
	&
	&\forall\dout\!\in\!\outS,
	\blx\!\in\!\numbers{Z}[+],
\end{align}		
where \(\m{p;\!\tm{W}}[\cdot]\) is the stationary distribution 
of \(\tm{W}\), e.g., \eqref{eq:DobrushinDoeblin:Alternative} holds 
for \(\gamma=\sfrac{1}{\delta_{0}}\) and
\(\rho=\delta_{0}^{\sfrac{1}{k_{0}}}\),
see \cite[(0.2)]{nagaev61}.

A discrete transition measure \(\tm{W}\) 
from \(\outS\) to \(\outS\) satisfies 
Doeblin's minorization condition for 
\((\mlx,\gamma,\m{\rfm})\) iff \(\mlx\!\in\!\numbers{Z}[+]\), 
\(\gamma\!\in\!(0,\infty)\),
and \(\m{\rfm}\) is a probability measure on \(\outS\) satisfying,
see \cite[Theorem 6.15, Remarks 6.1]{Nummelin},
\begin{align}
	\label{eq:DoeblinMinorization}	
	\tm{W;;\mlx}[\dinp;\dout]
	&\geq \gamma\m{\rfm}[\dout]
	&
	&\forall \dinp,\dout\in\outS.	
	\intertext{
		Evidently, \eqref{eq:DoeblinMinorization} holds iff the following condition
		holds
	}
	\label{eq:DoeblinMinorization:Alternative}	
	\ent{\gamma}{\tm{W;;\mlx}[\dinp;\cdot]}{\m{\rfm}}	
	&=\gamma
	&
	&\forall \dinp\in\outS.	
\end{align}

For any discrete transition measure \(\tm{W}\) from \(\inpS\) to \(\outS\)
and \(\sigma\)-finite measure \(\m{p}\) on \(\inpS\),
the  measure  \(\m{p}\!\otimes\!\tm{W}\) on \(\inpS\!\times\!\outS\)
is defined via its value on singletons as
\begin{align}
	\m{p\!\otimes\!W}[\{(\dinp,\dout)\}]
	&\!=\!\m{p}[\dinp]\tm{W}[\dinp;\dout]	
	&
	&\forall\dinp\!\in\!\inpS,\dout\!\in\!\outS.		
\end{align}
Evidently, if  \(\m{p}\) is \(\sigma\)-finite 
and \(\tm{W}\) is \(\sigma\)-bounded,
then \(\m{p}\!\otimes\!\tm{W}\) is \(\sigma\)-finite.
If \(\m{p}\) is a probability measure
and \(\tm{W}\) is a transition probability,
then \(\m{p}\!\otimes\!\tm{W}\) is a probability measure. 

The functional Berry--Esseen Theorem of Nagaev
in \cite{nagaev61} implies the following lemma 
through a standard state-space 
enlargement argument and Jensen's inequality.
\begin{lemma}\label{lem:CSSMFBE}
	Let \(\tm{W}\) be a discrete transition probability 
	satisfying \eqref{eq:DobrushinDoeblin}	 
	with the stationary distribution \(\m{p;\!\tm{W}}\) 
	and \(\tm{Q}\) be a \(\sigma\)-finite discrete transition measure
	\begin{subequations}
		satisfying \(\f{m;4}<\infty\), where 
		\begin{align}
			\label{eq:lem:CSSMFBE:MomentSupremum}	
			\f{m;k}
			&\!=\!\sup\nolimits_{\dinp}
			\sum\nolimits_{\dout}
			\abs{\ln\tfrac{\tm{W}[\dinp;\dout]}{\tm{Q}[\dinp;\dout]}}^{k}
			\tm{W}[\dinp;\dout]
			&
			&\forall k\!\in\!\numbers{Z}[+].
		\end{align}
		For all positive integers \(\blx\), 
		let the random vector \(\out_{0}^{\blx+1}\) be distributed as 
		\(\m{p;\tm{W}}\!\otimes\!\tm{W;;\otimes\blx+1}\).
		Then the following expectations and limit, 
		defining \(\overline{\xi}\) and \(\overline{\sigma}\), 
		exist and are finite and \(\rv{S;\blx}\) is defined as
		\begin{align}
			\label{eq:lem:CSSMFBE:xibar}		
			\!\overline{\xi}
			&\!=\!
			\EX{\ln\tfrac{\tm{W}[\out_{0};\out_{1}]}{\tm{Q}[\out_{0};\out_{1}]}},
			\\
			\label{eq:lem:CSSMFBE:sigmabar}		
			\!\overline{\sigma}^{2}
			&\!=\!\lim\limits_{\blx\to\infty}\EX{\tfrac{1}{\blx}\left(\! 
				\ln\tfrac{\tm{W;;\otimes\blx\!}[\out_{0};\out_{1}^{\blx}]}{\tm{Q;;\otimes\blx}[\out_{0};\out_{1}^{\blx}]}
				-\blx\overline{\xi}\right)^{\!2}},
			\\
			\label{eq:lem:CSSMFBE:sum}
			\!\rv{S;\blx}
			&\!=\!\tfrac{1}{\overline{\sigma}\sqrt{\blx}}
			\left[\!\ln\!\tfrac{\tm{W;;\otimes\blx+1}[\out_{0};\out_{1}^{\blx+1}]}{\tm{Q;;\otimes\blx+1}[\out_{0};\out_{1}^{\blx+1}]}
			-(\blx\!+\!1)\overline{\xi}\right].
		\end{align}
		If \(\overline{\sigma}>0\),
		then \(\rv{S;\blx}\) satisfies
		\begin{align}
			\abs{\PX{\rv{S;\blx}
					\!\leq\! \tau }[\out_{0}\!=\!\dout]
				\!-\!\GCD{\tau}}
			&\!\leq\! \overline{\delta}
			&
			&\forall \tau\!\in\!\numbers{R}, \dout\in\outS,
		\end{align}
		where \(\overline{\delta}\) is defined in terms of 
		\(\rho\!=\!(\delta_{0})^{\frac{1}{1+k_{0}}}\), \(\f{M}[\rho]\), \(\f{c}[\rho]\), as
		\begin{align}
			\label{eq:lem:CSSMFBE:Mrho}
			\f{M}[\rho]
			&\!=\!3\tfrac{3^{k_{0}}(1+k_{0})(2+4\rho)+1}{1-\rho},
			\\
			\label{eq:lem:CSSMFBE:crho}
			\f{c}[\rho]
			&\!=\!136(\f{M}[\rho])^{3}+\tfrac{32}{3}(\f{M}[\rho])^{2}+1,
			\\
			\label{eq:lem:CSSMFBE:deltabar}
			\overline{\delta}
			&\!=\!c_{1} \tfrac{\f{m;3} \f{c}[\rho]}{\overline{\sigma}^{3}\sqrt{\blx}}
			\!+\!c_{2}\tfrac{\f{m;1}}{\overline{\sigma}\sqrt{\blx}}
			\!+\!c_{3}(\tfrac{1\!+\!2\rho}{3})^{\blx}(1\!+\!\tfrac{\f{m;1}}{\overline{\sigma}}),
		\end{align}
		for universal constants \(c_{1}\), \(c_{2}\), \(c_{3}\) 
		that do not depend on \(\tm{W}\) or \(\tm{Q}\).
		Furthermore, \(\exists(\f{\blx;0},\f{A})\)
		determined by \((k_{0},\delta_{0})\) such that
		\begin{align}
			\label{eq:lem:CSSMFBE:deltabar-bound}
			\overline{\delta}
			&\leq \tfrac{\f{A}}{\sqrt{\blx}}\left(1+\tfrac{\f{m;1}}{\overline{\sigma}}+\tfrac{\f{m;3}}{\overline{\sigma}^{3}}\right)
			&
			&\forall \blx\geq\blx_{0}.
		\end{align}
	\end{subequations}
\end{lemma}
Constants \(c_{1}\), \(c_{2}\), \(c_{3}\) are universal, 
but Lemma \ref{lem:CSSMFBE} is not universal 
because the coefficients of the ratios of the moments depend 
on \(\tm{W}\) via \(\delta_{0}\) and \(k_{0}\). 
\begin{proof}[Proof of Lemma \ref{lem:CSSMFBE}]
	Note that \(\f{m;1}\), \(\f{m;2}\), and \(\f{m;3}\) are finite 
	as a result of Jensen's inequality and 
	the convexity of \(\abs{\cdot}^{\rno}\) 
	for \(\rno\geq1\) because \(\f{m;4}\) is finite by assumption.
	To establish the lemma, we cannot invoke \cite[Theorem 1]{nagaev61}
	to the Markov chain of \(\out_{\tin}\)'s 
	because summands of \(\rv{S;\blx}\) are 
	\(\ln\tfrac{\tm{W}[\out_{\tin-1};\out_{\tin}]}{\tm{Q}[\out_{\tin-1};\out_{\tin}]}\)
	hence not of the the form \(\f{f}[\out_{\tin}]\). 
	We will invoke \cite[Theorem 1]{nagaev61} to the Markov chain 
	of \((\out_{\tin-1},\out_{\tin})\) pairs.
	
	Let \(\tm{U}\) be a discrete transition measure 
	from \(\outS\times\outS\) into \(\outS\times\outS\),
	defined as \(\tm{U}[(\dinp_{1},\dinp_{2});(\dout_{1},\dout_{2})]	
	\!=\!\IND{\dinp_{2}=\dout_{1}}
	\tm{W}[\dinp_{2};\dout_{2}]\). Then
	\begin{align}
		\notag	
		\tm{U;;\otimes\blx}[\dsta_{0};\dsta_{1}^{\blx}]		
		&=\IND{\dsta_{0,2}^{\blx-1}=\dsta_{1,1}^{\blx}}		
		\tm{W;;\otimes\blx}[\dsta_{0,2};\dsta_{1,2}^{\blx}],
		\\
		\notag	
		\tm{U;;\blx}[\dsta_{0};\dsta_{\blx}]		
		&=\tm{W;;\blx-1}[\dsta_{0,2};\dsta_{\blx,1}]		
		\tm{W}[\dsta_{\blx,1};\dsta_{\blx,2}].
	\end{align}
	Thus \(\m{p;\tm{U}}\!=\!\m{p;\!\tm{W}}\!\otimes\!\tm{W}\). 
	Furthermore, if \(\tm{W}\) satisfies Dobrushin--Doeblin condition 
	for \((k_{0},\delta_{0})\),
	then \(\tm{U}\) satisfies Dobrushin--Doeblin condition 
	for \((k_{0}\!+\!1,\delta_{0})\).
	If \(\sta_{1}^{\blx}\!\sim\!\m{p}\!\otimes\!\tm{U;;\blx-1}\)
	for \(\m{p}\!=\!\IND{\dout=\cdot}\!\otimes\!\tm{W}\),
	and \(\out_{\tin}\!=\!\sta_{\tin,2}\), then 
	\(\out_{1}^{\blx}\!\sim\!\tm{W;;\otimes\blx\!}[\dout;\cdot]\).
	Then for \(\f{m;11}\) defined below, rather than \(\f{m;1}\),
	Lemma \ref{lem:CSSMFBE} follows from 
	\cite[(0.4) and Theorem 1]{nagaev61}
	for 
	initial distribution \(\m{p}[\dsta]\!=\!\IND{\dout=\dout_{1}}\!\tm{W}[\dout;\dout_{2}]\), 
	transition probability \(\tm{U}\), 
	and
	function \(\f{f}[\dsta]\!=\!\ln\!\tfrac{\tm{W}[\dout_{1};\dout_{2}]}{\tm{Q}[\dout_{1};\dout_{2}]}\), 
	where \(\dsta=(\dout_{1},\dout_{2})\).
	\begin{align}
		\notag	
		\f{m;11}
		&\!=\!\EX{\abs{\ln\tfrac{\tm{W}[\out_{0};\out_{1}]}{\tm{Q}[\out_{0};\out_{1}]}}}[\out_{0}\!=\!\dout].
	\end{align}
	Lemma \ref{lem:CSSMFBE} holds for  \(\f{m;1}\)
	because \(\f{m;11}\leq \f{m;1}\) by definition.
\end{proof}

The conditional Kullaback--Leibler divergence is defined as 
\begin{align}
	\label{eq:def:CKLD}
	\CKLD{\tm{W}}{\tm{Q}}{\m{p}}
	&\DEF 
	\KLD{\m{p}\otimes\tm{W}}{\m{p}\otimes\tm{Q}}.	
\end{align}
Thus \(\overline{\xi}\) defined in \eqref{eq:lem:CSSMFBE:xibar}
is equal to \(\CKLD{\tm{W}}{\tm{Q}}{\m{p;\tm{W}}}\).
\begin{assumption}\label{assumption:DiscreteMarkov}
\(\m{w}\) and \(\m{q}\) are \(\sigma\)-finite measures
on \(\outS_{0}^{\blx+1}\) satisfying
\(\m{w}=\m{w;0}\otimes\tm{W;;\otimes\blx+1}\)
and
\(\m{q}=\m{q;0}\otimes\tm{Q;;\otimes\blx+1}\)
for some countable set \(\outS\),
\(\sigma\)-finite measures \(\m{w;0}\) and \(\m{q;0}\)
on \(\outS\),
and \(\sigma\)-finite transition measures \(\tm{W}\) and \(\tm{Q}\) 
from \(\outS\) to \(\outS\).
\end{assumption}
\begin{remark}
Note that any \(k\)-step discrete transition measure 
\(\tm{W}\) from \(\outS_{1}^{k}\) to \(\outS\) can be 
represented as a
\(1\)-step discrete transition measure 
\(\tm{U}\) from \(\outS_{1}^{k}\) to \(\outS_{1}^{k}\) 
defined by
\begin{align}
	\notag	
	\tm{U}[\ama{1}{k};\bma{1}{k}]	
	&=\IND{\ama{2}{k}=\bma{1}{k-1}}	\tm{W}[\ama{1}{k};\bmn{k}]
\end{align}
Consequently, restricting attention to \(1\)-step
discrete transition measures 
in Corollaries \ref{cor:DiscreteMarkov:KDtoN}
and \ref{cor:DiscreteMarkov:TKDtoN} 
incurs no loss of generality.
%Thus, we only consider one-step discrete transition 
%measures in Corollaries \ref{cor:DiscreteMarkov:KDtoN}
%and \ref{cor:DiscreteMarkov:TKDtoN} without loss of generality. 
\end{remark}	

\begin{corollary}\label{cor:DiscreteMarkov:KDtoN}
Let \((\m{w},\m{q})\) be a pair of measures satisfying 
Assumption \ref{assumption:DiscreteMarkov},
for a probability measure \(\m{w;0}\) and
transition probability \(\tm{W}\)
satisfying \eqref{eq:DobrushinDoeblin},
for which \(\f{m;4}\), defined in 
\eqref{eq:lem:CSSMFBE:MomentSupremum},
and \(\EX[\m{w;0}]{\left(\ln\der{\m{w;0}}{\m{q;0}}\right)^{2}}\)
are\begin{subequations}\label{eq:cor:DiscreteMarkov:KDtoN}~finite.
Let \(\xi\), \(\sigma\),  and \(\delta\) be
\begin{align}
	\label{eq:cor:DiscreteMarkov:KDtoN:xi}			
	\xi
	&\!=\! 
	(\blx+1) \CKLD{\tm{W}}{\tm{Q}}{\m{p;\tm{W}}}+\KLD{\m{w;0}}{\m{q;0}},
	\\
	\label{eq:cor:DiscreteMarkov:KDtoN:sigma}		
	\sigma
	&\!=\!
	\overline{\sigma}\sqrt{\blx},
	\\
	\label{eq:cor:DiscreteMarkov:KDtoN:delta}		
	\delta
	&\!=\!
	\overline{\delta}+\tfrac{1}{ \overline{\sigma}^{2}\blx \sqrt{8\pi e}}
	\EX[\m{w;0}]{\ln^{2}\der{\m{w;0}}{\m{q;0}}},	
\end{align}
for \(\overline{\sigma}\) and \(\overline{\delta}\) 
are defined \eqref{eq:lem:CSSMFBE:sigmabar} and
\eqref{eq:lem:CSSMFBE:deltabar}.	
\end{subequations}Then \eqref{eq:thm:KDtoN:upperbound},
\eqref{eq:thm:KDtoN:lowerbound},
and \eqref{eq:thm:KDtoN:Strassen}
of Theorem \ref{thm:KDtoN}
hold for \(\xi\), \(\sigma\), and \(\delta\) defined above
whenever \(\sigma\!>\!0\) 
and \(\delta\!\in\!(0,\sfrac{1}{2})\).
\end{corollary}			
If \(\m{w;0}\!=\!\m{q;0}\), then 
Corollary \ref{cor:DiscreteMarkov:KDtoN} follows from 
Lemma \ref{lem:CSSMFBE} and Theorem \ref{thm:KDtoN}. 
To prove Corollary \ref{cor:Memoryless:KDtoN} for 
\(\m{w;0}\!\neq\!\m{q;0}\) case 
without assuming \(\abs{\ln\m{w;0}[\dout]-\ln\m{q;0}[\dout]}\)
to be \(\m{w;0}\)-a.s. bounded,
we invoke the following lemma.
\begin{lemma}\label{lem:KolmogorovDistanceBound}
Let \(\inp\) and \(\sta\) be a random variable satisfying
\begin{align}
	\notag	
	\sup\nolimits_{\tau}
	\abs{\PX{\sta\leq \tau}[\inp]-\GCD{\sfrac{\tau}{\sigma}}}
	&\leq \overline{\delta }
	&
	&\text{a.s.}.
\end{align}	
Let \(\f{f}\) be a function such that
\(\EX{\f{f}[\inp]}\!=\!0\). Then
\begin{align}
	\notag	
	\sup\nolimits_{\tau}
	\abs{\PX{\sta\!+\!\f{f}[\inp]\!\leq\!\tau}-\GCD{\sfrac{\tau}{\sigma}}}
	&\leq \overline{\delta}+\tfrac{1}{ \sigma^{2} \sqrt{8\pi e } }\EX{(\f{f}[\inp])^{2}}.
\end{align}	
\end{lemma}
Proof of Lemma \ref{lem:KolmogorovDistanceBound} is presented 
in Appendix \ref{sec:Proof:lem:KolmogorovDistanceBound}.
\begin{proof}[Proof of Corollary \ref{cor:DiscreteMarkov:KDtoN}]
If \(\out_{0}^{\blx+1}\!\sim\!\m{w}\), then by
Lemma \ref{lem:CSSMFBE}, the hypothesis of 
Lemma \ref{lem:KolmogorovDistanceBound} holds for  
\(\inp=\out_{0}\), 
\(\overline{\delta}\) defined in \eqref{eq:lem:CSSMFBE:deltabar},
\(\sigma=\overline{\sigma}\sqrt{\blx}\), 
\(\f{f}[\dinp]=\ln\tfrac{\m{w;0}[\dinp]}{\m{q;0}[\dinp]}
-\KLD{\m{w;0}}{\m{q;0}}\), 
and
\begin{align}
	\notag
	\sta
	&=\ln\!\tfrac{\tm{W;;\otimes\blx+1}[\out_{0};\out_{1}^{\blx+1}]}{\tm{Q;;\otimes\blx+1}[\out_{0};\out_{1}^{\blx+1}]}
	\!-\!(\blx\!+\!1)\CKLD{\tm{W}}{\tm{Q}}{\m{p;\tm{W}}}.
\end{align}	
Then the hypothesis of Theorem \ref{thm:KDtoN}
follows from Lemma \ref{lem:KolmogorovDistanceBound} 
for \(\xi\), \(\sigma\), and \(\delta\) defined
in \eqref{eq:cor:DiscreteMarkov:KDtoN:xi},
\eqref{eq:cor:DiscreteMarkov:KDtoN:sigma},
and
\eqref{eq:cor:DiscreteMarkov:KDtoN:delta},
respectively, because
\begin{align}
	\notag
	\f{\llr;\m{w},\m{q}}
	&=\sta+\f{f}[\out_{0}]+\KLD{\m{w;0}}{\m{q;0}}.	
\end{align}
Then Corollary \ref{cor:DiscreteMarkov:KDtoN}
follows from  Theorem \ref{thm:KDtoN}.		
\end{proof}
	
For the simple hypothesis testing problem,
Markov structure ---like memorylessness--- is hereditary 
under the tilting operation in the sense that
if \((\m{w},\m{q})\) satisfies Assumption \ref{assumption:DiscreteMarkov},
then both  \((\m{v;\rno},\m{q})\) and \((\m{v;\rno},\m{w})\) satisfy 
Assumption \ref{assumption:DiscreteMarkov} for the same integer \(\blx\). 
To demonstrate this property more explicitly, 
let us introduce the concept of tilted transition measure. 
Let \(\tm{W}\) and \(\tm{Q}\) be \(\sigma\)-finite discrete transition 
measures from \(\inpS\) to \(\outS\). 
Then for any \(\rno\!\in\!\numbers{R}\) 
the order \(\rno\) tilted transition measure \(\tm{V;\rno;\!\tm{W}\!,\!\tm{Q}\!}\) 
from \(\inpS\) to \(\outS\) is defined as
\begin{subequations}
	\label{eq:def:TiltedTransitionMeasure}
	\begin{align}
		\hspace{-.1cm}\supp{\tm{V;\rno;\!\tm{W}\!,\!\tm{Q}}}
		&\DEF \supp{\tm{W}}\cap\supp{\tm{Q}},
		\\
		\hspace{-.1cm}\tm{V;\rno;\!\tm{W}\!,\!\tm{Q}\!}[\dinp;\dout]
		&\DEF\tm{W}[\dinp;\dout]^{\rno}\!\tm{Q}[\dinp;\dout]^{1-\rno}\!
		&
		&\forall(\dinp,\dout)\!\in\!\supp{\tm{V;\rno;\!\tm{W}\!,\!\tm{Q}}}.
	\end{align}
\end{subequations}
Then for any \((\m{w},\m{q})\) pair satisfying Assumption \ref{assumption:DiscreteMarkov}, 
the tilted measure \(\m{v;\rno;\m{w},\m{q}}\) defined in \eqref{eq:def:TiltedMeasure}
satisfies
\begin{align}
	\label{eq:DiscreteMarkov:TiltedTransitionMeasure}	
	\m{v;\rno;\m{w},\m{q}}
	&\!=\!\m{v;\rno;\m{w;0},\m{q;0}}\otimes\tm{V;\rno;\!\tm{W}\!,\!\tm{Q},\otimes(\blx+1)}.
	&
	~
\end{align}
Unlike memorylessness, however, the Markov structure is not 
preserved with the scaling of \(\m{v;\rno;\m{w},\m{q}}\) with 
\(\norm{\m{v;\rno;\m{w},\m{q}}}\). 
Nevertheless, one can construct a probability measure with 
the Markov structure using Doob's \(\f{h}\)-transform. 

Let \(\tm{V}\) be a \(\sigma\)-finite discrete transition 
measure from \(\outS\) to \(\outS\) and 
\(\f{h}\!:\!\outS\!\mapsto\!(0,\infty)\) be an eigenfunction of 
\(\tm{V}\) for a positive eigenvalue \(\lambda\) satisfying 
\(\tm{V}\f{h}=\lambda\f{h}\). Then Doob's \(\f{h}\)-transform of 
\(\tm{V}\), denoted by \(\tm{V;\!\f{h}}\), is defined pointwise as 
\begin{align}
	\label{eq:def:DoobsTransform}	
	\tm{V;\!\f{h}}[\dinp;\dout]
	&\DEF\tfrac{\tm{V}[\dinp;\dout] \f{h}[\dout]}{\lambda \f{h}[\dinp]}
	&
	&\forall \dinp,\dout\!\in\!\outS.
\end{align}
Note that \(\tm{V;\!\f{h}}\) is a discrete transition probability 
from \(\outS\) to \(\outS\) by construction. 
Furthermore,\begin{subequations}\label{eq:DoobsTransform}	
corresponding probabilities of \(\blx\)-step trajectories 
(i.e., paths)  and \(\blx\)-step transitions satisfy
\begin{align}
	\label{eq:DoobsTransform:npath}	
	\!\tm{V;\!\f{h};\otimes\blx}[\dout_{0};\dout_{1}^{\blx}]
	&\DEF\tfrac{\tm{V;;\otimes\blx}[\dout_{0};\dout_{1}^{\blx}] \f{h}[\dout_{\blx}]}{\lambda^{\blx} \f{h}[\dout_{0}]}
	&
	&\forall \dout_{0}^{\blx}\!\in\!\outS_{0}^{\blx},
	\blx\!\in\!\numbers{Z}[+\!],
	\\
	\label{eq:DoobsTransform:nstep}	
	\!\tm{V;\!\f{h};\blx}[\dout_{0};\dout_{\blx}]
	&\DEF\tfrac{\tm{V;;\blx}[\dout_{0};\dout_{\blx}] \f{h}[\dout_{\blx}]}{\lambda^{\blx} \f{h}[\dout_{0}]}
	&
	&\forall \dout_{0},\dout_{\blx}\!\in\!\outS,\blx\!\in\!\numbers{Z}[+\!].
\end{align}
In\end{subequations}~the following, we will invoke 
\eqref{eq:def:DiscreteMarkovKernel:Path},
\eqref{eq:DiscreteMarkov:TiltedTransitionMeasure},
and \eqref{eq:DoobsTransform} 
to express \(\m{v;\rno;\m{w},\m{q}}\) for a \((\m{w},\m{q})\) 
pair satisfying Assumption \ref{assumption:DiscreteMarkov} in terms of 
\(\tm{V;\!\f{h};\otimes\blx+1}\) for the case when 
\(\tm{V}\!=\!\tm{V;\rno;\!\tm{W}\!,\!\tm{Q}\!}\). 
Thus the existence of Doob's \(\f{h}\)-transform
---at least for the approriate closed equivalence class 
of \(\tm{V;\rno;\!\tm{W}\!,\!\tm{Q}\!}\)--- 
is necessary for our analysis to go through. 

If \(\tm{V}\) is irreducible, aperiodic, and finite
and \(\outS\) is a finite set, 
then there exists a unique \(\f{h}\), of the form 
\(\f{h}\!:\!\outS\!\mapsto\!(0,\infty)\), satisfying 
\(\tm{V}\f{h}\!=\!\lambda \f{h}\) for the maximum 
modulus eigen value \(\lambda\)  by Perron-Frobenius theorem, 
\cite[Theorem 8.4.4]{hornJohnson},
as previously noted in 
\cite{watanabeH17,NakagawaK93B,Natarajan85,Vasek80,WolferW23}. 
If \(\tm{V}\) is irreducible, aperiodic, and \(\sigma\)-finite
and \(\outS\) is a countably infinite set, 
then a more nuanced picture emerges. 
For the case when \(\tm{V;;\blx}\) is \(\sigma\)-finite
for all positive integers \(\blx\), 
e.g., when \(\tm{V}\) is bounded, 
\(R\)-recurrence of \(\tm{V}\)
---as defined in \cite{vere-Jones67}---
implies the existence of a unique \(\f{h}\) of the form 
\(\f{h}\!:\!\outS\!\mapsto\!(0,\infty)\)  satisfying 
\(\tm{V}\f{h}=\lambda \f{h}\) by \cite[Theorem 4.1]{vere-Jones67}.
Let us summarize some of the fundamental findings of 
the spectral theory of infinite non-negative matrices 
from \cite{vere-Jones67,seneta}.
\begin{lemma}\label{lem:CPclassification}
For any irreducible aperiodic bounded discrete 
transition measure \(\tm{V}\) from \(\outS\) to \(\outS\)
there exists a \(\lambda\!\in\!(0,\infty)\) satisfying 
\begin{align}
	\label{eq:lem:CPclassification}	
	\lim\nolimits_{\blx\to\infty}	
	\sqrt[\blx]{\tm{V;;\blx}[\dinp;\dout]}
	&=\lambda 
	&
	&\forall \dinp,\dout\in\outS.
\end{align}
Either \(\sum_{\blx=1}^{\infty}(\sfrac{1}{\lambda})^{\blx}\tm{V;;\blx}[\dinp;\dout]\!<\!\infty\)
for all \( \dinp\) and \(\dout\) in \(\outS\)
and \(\tm{V}\) is said to be \(R\)-transient, 
or 
\(\sum_{\blx=1}^{\infty}(\sfrac{1}{\lambda})^{\blx}\tm{V;;\blx}[\dinp;\dout]\!=\!\infty\)
for all \( \dinp\) and \(\dout\) in \(\outS\)
and \(\tm{V}\) is said to be \(R\)-recurrent.
Similarly, for an \(R\)-recurrent \(\tm{V}\), either
\(\lim\nolimits_{\blx\to\infty}(\sfrac{1}{\lambda})^{\blx}\tm{V;;\blx}[\dinp;\dout]\!=\!0\)
for all \( \dinp\) and \(\dout\) in \(\outS\)
and \(\tm{V}\) is said to be \(R\)-null, 
or 
\(\lim\nolimits_{\blx\to\infty}(\sfrac{1}{\lambda})^{\blx}\tm{V;;\blx}[\dinp;\dout]\!>\!0\)
for all \( \dinp\) and \(\dout\) in \(\outS\)
and \(\tm{V}\) is said to be \(R\)-positive. 
Furthermore, if \(\tm{V}\) is \(R\)-recurrent, 
then there exists 
a unique (upto a scaling) \(R\)-invariant function 
\(\f{h}\!:\!\outS\!\mapsto\!(0,\infty)\) satisfying 
\(\tm{V}\f{h}\!=\!\lambda\f{h}\) 
and a unique (upto a  scaling) \(R\)-invariant measure 
\(\m{\pi}\!:\!\outS\!\mapsto\!(0,\infty)\) satisfying 
\(\m{\pi}\tm{V}\!=\!\lambda\m{\pi}\). 
\end{lemma}	
\begin{proof}[Proof of Lemma \ref{lem:CPclassification}]
There exists a non-negative \(\lambda\)  
satisfying \eqref{eq:lem:CPclassification}	
by\footnote{The existence of positive, possibly infinite, 
	\(\lambda\) satisfying \eqref{eq:lem:CPclassification} 
	also follows from \cite[Theorem 6.1]{seneta} 
	and Hadamard formula, \cite[Lemma 1.1.8]{krantzparks}.} 
\cite[Theorem A]{vere-Jones67}.  
\(\lambda\) is positive because 
\(\supp{\tm{V;;\blx}}\!=\!\outS\!\times\!\outS\) 
for all \(\blx\) large enough and 
\(\tm{V;;\mlx+\blx}[\dinp;\dinp] 
\!\geq\!\tm{V;;\mlx}[\dinp;\dinp] 
\tm{V;;\blx}[\dinp;\dinp]\)
for all \(\mlx,\blx\!\in\!\numbers{Z}[+]\) 
and \(\dinp\!\in\!\outS\).
Furthermore, \(\lambda\) is finite
because boundedness of \(\tm{V}\) implies the
existence of a real number \(M\) 
satisfying \(\tm{V}\f{\ones}\!\leq\!\f{\ones} M\); 
hence satisfying
\(\tm{V;;\blx}\f{\ones}\!\leq\!\f{\ones} M^{\blx}\) 
for all positive integers \(\blx\).
Dichotomies about
\(\sum_{\blx=1}^{\infty}(\sfrac{1}{\lambda})^{\blx}\tm{V;;\blx}[\dinp;\dout]\)
and 
\(\lim\nolimits_{\blx\to\infty}(\sfrac{1}{\lambda})^{\blx}\tm{V;;\blx}[\dinp;\dout]\)
are established in \cite[Theorem B]{vere-Jones67}. 
The existence of a unique  invariant function \(\f{h}\) 
and measure \(\m{\pi}\) for \(R\)-recurrent \(\tm{V}\)
are established in \cite[Theorem 4.1]{vere-Jones67}.
\end{proof}

Evidently, if \(\tm{V;\!\f{h}}\) is the Doob's \(\f{h}\)-transform of 
\(\tm{V}\) for the \(\lambda\) in \eqref{eq:lem:CPclassification},
then \(\tm{V}\) is  \(R\)-transient/\(R\)-null/\(R\)-positive
iff \(\tm{V;\!\f{h}}\) is transient/null-recurrent/positive-recurrent as characterized
in \cite[Ch. 6]{gallagerSP}, \cite[\S8.5 Theorem 5]{shiryaev2019probability2}.
%\cite[Theorem 6.2.6, 6.3.5]{gallagerSP} 
Since we are building on \cite{nagaev61}, via Lemma \ref{lem:CSSMFBE}, 
we will only discuss the case when \(\tm{V;\!\f{h}}\) satisfies 
the Doeblin's minorization condition. 
Lemma \ref{lem:CPpositivity} in the following, 
presents the characterization of \(R\)-positivity
in terms of \(R\)-invariant measure and \(R\)-invariant 
function of \cite{vere-Jones67,seneta,Nummelin}, recalled in
Lemma \ref{lem:CPclassification}, and 
investigates implications of this characterization 
for Doeblin's minorization condition.
\begin{lemma}\label{lem:CPpositivity}
Let \(\tm{V}\) be an irreducible aperiodic bounded
discrete transition measure from \(\outS\) to \(\outS\),
then \(\tm{V}\) is \(R\)-positive and 
\eqref{eq:lem:CPclassification} holds
iff there exist 
\(\f{h}\!:\!\outS\!\mapsto\!(0,\infty)\) 
and
\(\m{\pi}\!:\!\outS\!\mapsto\!(0,\infty)\)
satisfying 
\(\tm{V}\f{h}\!=\!\lambda\f{h}\),
\(\m{\pi}\tm{V}\!=\!\lambda\m{\pi}\),
\(\m{\pi}\f{h}\DEF\sum_{\dinp}\m{\pi}[\dinp]\f{h}[\dinp]\!<\!\infty\)
for some \(\lambda\!\in\!(0,\infty)\).
Furthermore, let \(\tm{V}\) be \(R\)-positive,
then 
\(\tm{V}\) satisfies Doeblin's minorization condition 
and \(\sup_{\dout}\f{h}[\dout]\!<\!\infty\)
iff
\(\tm{V;\!\f{h}}\) satisfies Doeblin's minorization condition 
and \(\inf_{\dout}\f{h}[\dout]\!>\!0\).	
\end{lemma}	
\begin{proof}[Proof of Lemma \ref{lem:CPpositivity}]
The characterization of \(R\)-positivity is established in
\cite[Criterion III]{vere-Jones67}, %\cite[Theorem D]{vere-Jones67}
see\footnote{The same characterization extends to the
	general transition measures for 
	\(\m{\pi}\f{h}\DEF\int\!\f{h}\dif{\m{\pi}}\),	
	as well, see \cite[Definition 5.3]{Nummelin}
	and \cite[Proposition 5.8]{Nummelin}.}
also \cite[Theorem 6.4]{seneta}.

For any \(R\)-positive \(\tm{V}\), the \(R\)-invariant function
\(\f{h}\) satisfies \(\f{h}\!=\!\lambda^{-\mlx}\tm{V;;\mlx}\f{h}\)
for any \(\mlx\!\in\!\numbers{Z}[+]\). 
Then Doeblin's minorization condition for \(\tm{V}\)
implies \(\f{h}\!\geq\!(\m{\rfm}\f{h})\lambda^{-\mlx}\gamma \f{\ones}\).
Thus \(\inf_{\dout}\f{h}[\dout]\!>\!0\). If 
\(\sup_{\dout}\f{h}[\dout]\!<\!\infty\), then 
\(\tm{V;\!\f{h}}\) satisfies Doeblin's minorization condition 
as a result of 
\eqref{eq:def:DiscreteMarkovKernel:KolmogorovChapman} and
\eqref{eq:DoobsTransform}.

For any \(R\)-positive \(\tm{V}\), let us define 
\(\f{g}\!:\!\outS\!\mapsto\!(0,\infty)\) to be the pointwise
multiplicative inverse of \(\f{h}\), i.e.,  
\(\f{g}[\dout]\!=\!\sfrac{1}{\f{h}[\dout]}\) for all 
\(\dout\!\in\!\outS\). 
Then the Doeblin's minorization condition
for \(\tm{V;\!\f{h}}\) and \eqref{eq:DoobsTransform} implies
\(\f{g}[\dout_{0}]\tm{V;;\mlx}[\dout_{0};\dout_{\mlx}]
\!\geq\!\lambda^{\mlx}\gamma \m{\rfm}[\dout_{\mlx}]\f{g}[\dout_{\mlx}]\)
for all \(\dout_{0}\), \(\dout_{\mlx}\) in \(\outS\).  
On the other hand, 
\(\tm{V}\f{\ones}\!<\!M\f{\ones}\)
and hence \(\tm{V;;\mlx}\f{\ones}\!<\!M^{\mlx}\f{\ones}\)
hold for a finite \(M\)
because \(\tm{V}\) is bounded. Thus
\(\inf_{\dout}\f{g}[\dout]\!
\geq\!(\m{\rfm}\f{g})(\sfrac{\lambda}{M})^{\mlx}
\gamma\!>\!0\). 
Hence \(\sup_{\dout}\f{h}[\dout]\!<\!\infty\).
If  we also have \(\inf_{\dout}\f{h}[\dout]\!>\!0\), then 
\(\tm{V}\) satisfies Doeblin's minorization condition 
as a result of 
\eqref{eq:def:DiscreteMarkovKernel:KolmogorovChapman} 
and \eqref{eq:DoobsTransform}.	
\end{proof}	
\begin{remark}\label{rem:IndependenceOfRPositivtyAndDoeblinHypothesis}
Common limit value \(\lambda\) in \eqref{eq:lem:CPclassification} 
is \(1\) for any recurrent transition probability \(\tm{V}\). 
Thus \(R\)-positivity of \(\tm{V}\) does 
not imply Doeblin's minorization condition for \(\tm{V}\), 
because there are positive-recurrent transition
probabilities that do not satisfy Doeblin's minorization,
e.g., birth--death Markov chains \cite[\S6.4]{gallagerSP}. 
One might be tempted to think that Doeblin's minorization 
condition for \(\tm{V}\) implies  the \(R\)-positivity of 
\(\tm{V}\), because Doeblin's minorization condition 
for transition probabilities implies positive-recurrence.
This, however, is not true there are 
\(R\)-transient\footnote{The transition measure
	\(\tm{V}[\dinp;\dout]\!=\!\tfrac{1}{8}\IND{\!\dout=1\!}
	\!+\!\tfrac{\dinp^{2}+2\dinp}{2(\dinp+2)^{2}}\IND{\!\dout=\dinp+1\!}\)
	from \(\numbers{Z}[+]\) to \(\numbers{Z}[+]\) 
	satisfies \(\tm{V}\f{h}\!=\!(\sfrac{1}{2})\f{h}\) for
	\(\f{h}[\dinp]\!=\!(\dinp\!+\!1)^{2}\) and  \(\tm{V}\) is \(R\)-transient because 
	\(\tm{V;\!\f{h}\!}[\dinp;\dout]\!=\!\tfrac{1}{(\dinp+1)^{2}}\IND{\!\dout=1\!}
	\!+\!\tfrac{\dinp^{2}+2\dinp}{(\dinp+1)^{2}}\IND{\!\dout=\dinp+1\!}\) 
	is transient.}
and \(R\)-null\footnote{The transition measure
	\(\tm{V}[\dinp;\dout]\!=\!\tfrac{1}{4}\IND{\!\dout=1\!}
	\!+\!\tfrac{\dinp}{2(\dinp+2)}\IND{\!\dout=\dinp+1\!}\)
	from \(\numbers{Z}[+]\) to \(\numbers{Z}[+]\) 
	satisfies 
%	\(\m{\pi}\tm{V}\!=\!(\sfrac{1}{2})\m{\pi}\) 
%	for \(\m{\pi}[\dinp]\!=\!\tfrac{1}{(\dinp+1)\dinp}\) and 
	\(\tm{V}\f{h}\!=\!(\sfrac{1}{2})\f{h}\) for \(\f{h}[\dinp]\!=\!\dinp\!+\!1\) 
 	and \(\tm{V}\) is \(R\)-null because
  	\(\tm{V;\!\f{h}}[\dinp;\dout]\!=\!\tfrac{1}{\dinp+1}\IND{\!\dout=1\!}
	\!+\!\tfrac{\dinp}{\dinp+1}\IND{\!\dout=\dinp+1\!}\) is null-recurrent.} 
discrete transition measures satisfying Doeblin's minorization condition.
A set of sufficient conditions for \(R\)-positivity 
of discrete substochastic transition measures is 
presented in \cite[Theorem 1]{FerrariKM96}; 
corresponding conditions for bounded discrete transition 
measures can be obtained using the fact that any bounded
transition measure \(\tm{V}\) satisfies
\(\tm{V}\!=\!\gamma\tm{U}\) for a substochastic transition measure \(\tm{U}\)
and \(\gamma\!\in\![1,\infty)\).
\end{remark}

Dobrushin--Doeblin condition assumed for 
Corollary \ref{cor:DiscreteMarkov:KDtoN}
implies the uniqueness of the closed equivalence class,
i.e., indecomposablity, for the Markov chain. 	
The tilting operation described in 
\eqref{eq:def:TiltedTransitionMeasure}
can, in principle, change the equivalence classes,
i.e., the equivalence classes of \(\tm{V;\rno;\tm{W},\tm{Q}}\) 
and \(\tm{W}\) may be different. 
One can refrain from coping with the subtleties arising 
from this issue explicitly and ensure that
supports of \(\tm{V;\rno;\tm{W},\tm{Q}}\) and \(\tm{W}\) 
are the same, i.e., \(\supp{\tm{V;\rno;\tm{W},\tm{Q}}}\!=\!\supp{\tm{W}}\),
by assuming either \( \supp{\tm{W}}\!=\!\supp{\tm{Q}}\),
see \cite{nagaevA02,nagaevA03,watanabeH17},
or \(\supp{\tm{W}}\!=\!\supp{\tm{Q}}\!=\!\outS\!\times\!\outS\),
see \cite{Natarajan85,NakagawaK93B}.
Evidently, this issue does not show up in 
the lossless source coding problem 
considered in \cite{Vasek80,DavissonLS81}  
because \(\supp{\tm{Q}}\!=\!\outS\!\times\!\outS\).
One can, however, avoid making such assumptions
in the simple hypothesis testing problem as well
by considering the restrictions of 
the transition measures.

For any discrete transition measure \(\tm{V}\) 
from \(\outS\) to \(\outS\)  and \(\set{S}\subset\outS\),
the restriction \(\tm{V;\!|\set{S}}\) of \(\tm{V}\) to \(\set{S}\) 
is a discrete transition measure from \(\set{S}\) to \(\set{S}\) 
defined pointwise  as
\begin{align}
\label{eq:def:Restriction}	
\tm{V;\!|\set{S}}[\dinp;\dout]
&=\tm{V}[\dinp;\dout]
&
&\forall \dinp,\dout\in\set{S}.
\end{align} 
If either \(\set{S}\) or its complement 
\(\outS\setminus\set{S}\) is closed, i.e., 
\((\dinp,\dout)\notin\supp{\tm{V}}\) either 
for all \(\dinp\!\in\!\set{S}\) and \(\dout\!\notin\!\set{S}\)
or 
for all \(\dinp\!\notin\!\set{S}\) and \(\dout\!\in\!\set{S}\),
then
\begin{align}
\label{eq:Restriction}		
\tm{V;;\blx}[\dinp;\dout]
&=\tm{V;\!|\set{S};\blx}[\dinp;\dout]
&
&\forall \dinp,\dout\in\set{S}.
\end{align} 
Thus if either \(\set{S}\) or its complement is closed then 
the restriction of \(\tm{V;;\blx}\) to \(\set{S}\) 
is equal to the \(\blx^{\text{th}}\) power of \(\tm{V;\!|\set{S}}\),
i.e., \(\tm{V^{\blx};\!|\set{S}}=\tm{V;\!|\set{S};\blx}\).

\begin{corollary}\label{cor:DiscreteMarkov:TKDtoN}
Let \((\m{w},\m{q})\) be a pair of measures satisfying 
Assumption \ref{assumption:DiscreteMarkov},
\(\set{S}\) be a closed equivalence class of 
\(\supp{\tm{W}}\cap\supp{\tm{Q}}\)
satisfying \(\m{w;0}[\dout]\m{q;0}[\dout]\!=\!0\)
for all \(\dout\!\notin\!\set{S}\)
and \(\norm{\m{v;\rno;\m{w;0},\m{q;0}}}\!\in\!(0,\infty)\)
for some \(\rno\!\in\!(0,\infty)\!\setminus\!\{1\}\). 
If the restriction of \(\tm{V;\rno;\tm{W},\tm{Q}}\) to \(\set{S}\)
is a bounded \(R\)-positive transition measure satisfying 
Doeblin's minorization condition 
with a bounded \(R\)-invariant function 
\(\f{h}\!:\!\set{S}\!\mapsto\!(0,\infty)\),
i.e., \(\sup_{\dout\in\set{S}}\f{h}[\dout]\!<\!\infty\),
then \(\inf_{\dout\in\set{S}}\f{h}[\dout]\!>\!0\),
and\begin{subequations}\label{eq:cor:DiscreteMarkov:TKDtoN}
there exist
\(\lambda\!\in\!(0,\infty)\),
\(k_{0}\!\in\!\numbers{Z}[+]\),
\(\delta_{0}\!\in\!(0,1)\) satisfying
\begin{align}
	\label{eq:cor:DiscreteMarkov:TKDtoN:CPclassification}	
	\lim\nolimits_{\blx\to\infty}	
	\sqrt[\blx]{\tm{V;\rno;\tm{W},\tm{Q},\blx}[\dinp;\dout]}
	&=\lambda 
	&
	&\forall\dinp,\dout\!\in\!\set{S},
	\\
	\label{eq:cor:DiscreteMarkov:TKDtoN:DobrushinDoeblin}	
	\norm{\tm{V;\!\f{h};k_{0}\!}[\dinp;\cdot]\!-\!\tm{V;\!\f{h};k_{0}\!}[\dout;\cdot]}
	&\!\leq\!2\delta_{0}
	&
	&\forall\dinp,\dout\!\in\!\set{S},
\end{align}
where \(\tm{V;\!\f{h}}\) is a transition probability 
from \(\set{S}\) to \(\set{S}\) defined as
\begin{align}
	\label{eq:cor:DiscreteMarkov:TKDtoN:DoobsTransform}		
	\tm{V;\!\f{h}}[\dinp;\dout]
	&=\tfrac{\f{h}[\dout]}{\lambda \f{h}[\dinp]}\tm{V;\rno;\tm{W},\tm{Q}}[\dinp;\dout]
	&
	&\forall\dinp,\dout\!\in\!\set{S},
	\\
	\label{eq:cor:DiscreteMarkov:TKDtoN:RinvariantRatio}
	\varsigma
	&=\left(\sup\nolimits_{\dinp,\dout\in\set{S}}\tfrac{\f{h}[\dout]}{\f{h}[\dinp]}\right)^{\frac{1}{\abs{1-\rno}}}.
\end{align}
If \(\f{m;4}\), defined below in 
\eqref{eq:cor:DiscreteMarkov:TKDtoN:MomentSupremum}, 
is finite, then the expectations and limit, 
defining \(\overline{\xi}\) and \(\overline{\sigma}\) 
exist and are finite
\begin{align}
	\label{eq:cor:DiscreteMarkov:TKDtoN:MomentSupremum}	
	\f{m;k}
	&\!=\!\sup\limits_{\dinp\in\set{S}}
	\sum\limits_{\dout\in\set{S}}
	\abs{\ln\tfrac{\tm{V;\!\f{h}}[\dinp;\dout]}{\tm{W}[\dinp;\dout]}}^{k}
	\tm{V;\!\f{h}}[\dinp;\dout]
	\qquad~\forall k\!\in\!\numbers{Z}[+],
	\\
	\label{eq:cor:DiscreteMarkov:TKDtoN:xibar}		
	\!\overline{\xi}
	&\!=\!
	\EX{\ln\tfrac{\tm{V;\!\f{h}}[\out_{0};\out_{1}]}{\tm{W}[\out_{0};\out_{1}]}},
	\\		
	\label{eq:cor:DiscreteMarkov:TKDtoN:sigmabar}		
	\!\overline{\sigma}^{2}
	&\!=\!\lim\limits_{\blx\to\infty}\EX{\tfrac{1}{\blx}\left(\!
		\!\ln\!\tfrac{\tm{V;\!\f{h};\otimes\blx\!}[\out_{0};\out_{1}^{\blx}]}{\tm{W;;\otimes\blx}[\out_{0};\out_{1}^{\blx}]}
		\!-\!\blx\overline{\xi}\!\right)^{\!2}},	
\end{align}
where \(\out_{0}^{\blx+1}\) is distributed as 
\(\m{p;\!\tm{V;\!\f{h}}}\!\otimes\!\tm{V;\!\f{h};\otimes\blx+1}\)
for all \(\blx\). If \(\overline{\sigma}\!>\!0\)
\(\EX[\m{v;0}]{\!\ln^{2}\der{\m{v;0}}{\m{w;0}}\!}\!<\!\infty\) 
for \(\m{v;0}\!=\!\tfrac{\m{v;\rno;\m{w;0},\m{q;0}}}{\norm{\m{v;\rno;\m{w;0},\m{q;0}}}}\),
and \(\sqrt{\blx}\!\geq\!\tfrac{\abs{1-\rno}\varsigma}{\rno\IGQF{0.4}\overline{\sigma}}\)
then \eqref{eq:thm:TKDtoN:Strassen}
of Theorem \ref{thm:TKDtoN} hold for all 
\(\tilde{\eta}\in[\varsigma\f{\eta}[\sfrac{3}{5}],\sfrac{\f{\eta}[\sfrac{2}{5}]}{\varsigma}]\)
for a \(\Delta\) satisfying
\(\abs{\ln\Delta}\!\leq\!\tfrac{0.43}{1\wedge \rno}\!+\!(\sigma\!+\!2.3)15\sqrt{2\pi}\delta\!+\!\varsigma\)
for \(\gamma\), \(\xi\), \(\sigma\), \(\delta\) defined in the following
whenever \(\delta\!\in\!(0,\sfrac{1}{10})\):
\begin{align}
	\label{eq:cor:DiscreteMarkov:TKDtoN:gamma}
	\gamma
	&\!=\!\sfrac{1}{(\lambda^{\blx+1}\norm{\m{v;\rno;\m{w;0},\m{q;0}}})}
	\\
	\label{eq:cor:DiscreteMarkov:TKDtoN:xi}
	\xi
	&\!=\! 
	(\blx+1)\CKLD{\tm{V;\!\f{h}}}{\tm{W}}{\m{p;\!\tm{V;\!\f{h}}}}+\KLD{\m{v;0}}{\m{w;0}},
	\\
	\label{eq:cor:DiscreteMarkov:TKDtoN:sigma}
	\sigma
	&\!=\!
	\overline{\sigma}\sqrt{\blx},
	\\
	\label{eq:cor:DiscreteMarkov:TKDtoN:delta}
	\delta
	&\!=\!\overline{\delta}
	\!+\!\tfrac{1}{ \overline{\sigma}^{2}\blx \sqrt{8\pi e}}
	\EX[\m{v;0}]{\ln^{2}\der{\m{v;0}}{\m{w;0}}},
\end{align}
where \(\overline{\delta}\) is given in \eqref{eq:lem:CSSMFBE:deltabar} 
for \(\f{m;k}\) in \eqref{eq:cor:DiscreteMarkov:TKDtoN:MomentSupremum},	
\(\f{M}[\rho]\) in \eqref{eq:lem:CSSMFBE:Mrho},
\(\f{c}[\rho]\) in \eqref{eq:lem:CSSMFBE:crho},
and \(\rho\!=\!(\delta_{0})^{\frac{1}{1+k_{0}}}\)
for \(\delta_{0}\) and \(k_{0}\) 
in \eqref{eq:cor:DiscreteMarkov:TKDtoN:DobrushinDoeblin}.	
\end{subequations}	
\end{corollary}	
It is worth mentioning that if closed equivalence class
\(\set{S}\) of Corollary  \ref{cor:DiscreteMarkov:TKDtoN} 
is a finite subset of \(\outS\), then the restriction of 
\(\tm{V;\rno;\tm{W},\tm{Q}}\) to \(\set{S}\)
is always an  \(R\)-positive, bounded transition measure 
satisfying Doeblin's minorization condition and 
\(\EX[\m{v;0}]{\left(\ln\m{v;0}\!-\!\ln\m{w;0}\right)^{2}}\)
is always finite. 	
\begin{proof}[Proof of Corollary \ref{cor:DiscreteMarkov:TKDtoN}]
Note that \(\set{S}\) is a closed equivalence class of 
the order \(\rno\) tilted transition measure 
\(\tm{V;\rno;\tm{W},\tm{Q}}\), as well. As a result 
\(\tm{V;\rno|\set{S};\tm{W},\tm{Q}}\), i.e.,
the restriction of \(\tm{V;\rno;\tm{W},\tm{Q}}\) to \(\set{S}\), 
is irreducible. The restriction is also aperiodic  
because it satisfies Doeblin's minorization condition.
Since the equivalence class  \(\set{S}\) is closed,
\begin{align}
	\notag
	\tm{V;\rno|\set{S};\tm{W},\tm{Q},\blx}[\dinp;\dout]
	&=\tm{V;\rno;\tm{W},\tm{Q},\blx}[\dinp;\dout]
	&
	&\forall \dinp,\dout\in\set{S},\blx\!\in\!\numbers{Z}[+].
\end{align}
Then \eqref{eq:cor:DiscreteMarkov:TKDtoN:CPclassification} holds for a 
\(\lambda\!\in\!(0,\infty)\) by Lemma \ref{lem:CPclassification},
and \(\tm{V;\!\f{h}}\) defined in \eqref{eq:cor:DiscreteMarkov:TKDtoN:DoobsTransform} 
is transition measure satisfying 
Doeblin's minorization condition and \(R\)-invariant function \(\f{h}\) 
satisfies \(\inf_{\dout\in\set{S}}\f{h}[\dout]\!>\!0\) 
by Lemma \ref{lem:CPpositivity}. 
Then \(\tm{V;\!\f{h}}\) satisfies Dobrushin--Doeblin condition 
and there exist \(k_{0}\!\in\!\numbers{Z}[+]\)
and \(\delta_{0}\!\in\!(0,1)\) satisfying
\eqref{eq:cor:DiscreteMarkov:TKDtoN:DobrushinDoeblin}
because these two conditions are equivalent for transition 
probabilities.	 

Note that \(\m{w;\sim}[\outS_{0}^{\blx+1}\!\setminus\!\set{S}_{0}^{\blx+1}]\!=\!0\). 
Let the measure \(\m{s}\AC\m{w;\sim}\) be  
\begin{align}
	%\label{eq:cor:DiscreteMarkov:1}
	\notag
	\m{s}[\dout_{0}^{\blx+1}]
	&\!=\!\m{q}[\dout_{0}^{\blx+1}]
	\left(\tfrac{\f{h}[\dout_{\blx+1}]}{\f{h}[\dout_{0}]}\right)^{\frac{1}{1-\rno}}
	&
	&\forall \dout_{0}^{\blx+1}\in\set{S}_{0}^{\blx+1}.
\end{align}
Then 
\begin{align}
	\label{eq:cor:DiscreteMarkov:2}	
	\sfrac{\m{s}}{\varsigma}
	\leq\m{q}
	&\leq \varsigma \m{s}
	&
	&\m{w;\sim}\text{-a.e..}
\end{align}
Note that \(\gamma\m{v;\rno;\m{w},\m{s}}=\m{v;0}\m{V;\!\f{h};\otimes(\blx+1)}\).
If \(\out_{0}^{\blx+1}\!\sim\!\gamma\m{v;\rno;\m{w},\m{s}}\), then 
by Lemma \ref{lem:CSSMFBE}, the hypothesis of 
Lemma \ref{lem:KolmogorovDistanceBound} holds for  
\(\inp=\out_{0}\), 
\(\overline{\delta}\) defined in \eqref{eq:lem:CSSMFBE:deltabar},
\(\sigma=\overline{\sigma}\sqrt{\blx}\), 
\(\f{f}[\dinp]=\ln\tfrac{\m{v;0}[\dinp]}{\m{w;0}[\dinp]}
-\KLD{\m{v;0}}{\m{w;0}}\), 
and
\begin{align}
	\notag
	\sta
	&=\ln\!\tfrac{\tm{V;\!\f{h};\otimes\blx+1}[\out_{0};\out_{1}^{\blx+1}]}{\tm{W;;\otimes\blx+1}[\out_{0};\out_{1}^{\blx+1}]}
	\!-\!(\blx\!+\!1)\CKLD{\tm{V;\!\f{h}}}{\tm{W}}{\m{p;\tm{V;\!\f{h}}}}.
\end{align}	
Then for \((\m{w},\m{s})\) the hypothesis of Theorem \ref{thm:TKDtoN}
follows from Lemma \ref{lem:KolmogorovDistanceBound} 
for \(\gamma\), \(\xi\), \(\sigma\), and \(\delta\) 
defined in \eqref{eq:cor:DiscreteMarkov:TKDtoN:gamma},
\eqref{eq:cor:DiscreteMarkov:TKDtoN:xi},
\eqref{eq:cor:DiscreteMarkov:TKDtoN:sigma},
and
\eqref{eq:cor:DiscreteMarkov:TKDtoN:delta},
respectively, because
\begin{align}
	\notag
	\f{\llr;\gamma\m{v;\rno;\m{w},\m{s}},\m{w}}
	&=\sta+\f{f}[\out_{0}]+\KLD{\m{v;0}}{\m{w;0}}.	
\end{align}
Thus \eqref{eq:thm:TKDtoN:zeroone},
\eqref{eq:thm:TKDtoN:oneinfinity},
and \eqref{eq:thm:TKDtoN:Strassen}
of Theorem \ref{thm:TKDtoN}
hold for \(\NPD{\cdot}{\m{w}}{\m{s}}\), rather than 
\(\NPD{\cdot}{\m{w}}{\m{q}}\).
On the other hand as result of 
\eqref{eq:lem:NPD:Elementary:ScalarMultiplication:mW},
\eqref{eq:lem:NDP:Elementary:Monotonicity:mW},
of Lemma \ref{lem:NPD:Elementary}
and \eqref{eq:cor:DiscreteMarkov:2},
we have
\begin{align}
	%\label{eq:cor:DiscreteMarkov:3}
	\notag
	\NPD{\tfrac{\cdot}{\sfrac{1}{\varsigma}}}{\m{w}}{\m{s}}
	=\NPD{\cdot}{\m{w}}{\sfrac{\m{s}}{\varsigma}}
	&\!\leq\!\NPD{\cdot}{\m{w}}{\m{q}}\!\leq\!
	\NPD{\cdot}{\m{w}}{\varsigma\m{s}}=
	\NPD{\tfrac{\cdot}{\varsigma}}{\m{w}}{\m{s}}.
\end{align}
Then \eqref{eq:thm:TKDtoN:Strassen}
of Theorem \ref{thm:TKDtoN} hold for all 
\(\tilde{\eta}\in[\varsigma\f{\eta}[\sfrac{3}{5}],\sfrac{\f{\eta}[\sfrac{2}{5}]}{\varsigma}]\)
for a \(\Delta\) satisfying
\(\abs{\ln\Delta}\!\leq\!\tfrac{0.43}{1\wedge \rno}\!+\!(\sigma\!+\!2.3)15\sqrt{2\pi}\delta\!+\!\varsigma\)
as a result of \eqref{eq:thm:TKDtoN:Strassen}
of Theorem \ref{thm:TKDtoN} for \(\NPD{\cdot}{\m{w}}{\m{s}}\).
Note that 
\(\sqrt{\blx}\!\geq\!\tfrac{\abs{1-\rno}\ln\varsigma}{\rno\IGQF{0.4}\overline{\sigma}}\)
ensures
\(\tfrac{\f{\eta}[\sfrac{2}{5}]}{\varsigma}\geq \varsigma\f{\eta}[\sfrac{3}{5}]\)
because
\begin{align}
	\notag	
	\ln \tfrac{\f{\eta}[\sfrac{2}{5}]}{\varsigma^{2}\f{\eta}[\sfrac{3}{5}]}
	&=\tfrac{2\rno\sigma \IGQF{0.4}}{\abs{1-\rno}}
	-2\ln\varsigma+\ln\tfrac{\GMR{\frac{\rno \sigma}{\abs{1-\rno}}-\IGQF{\sfrac{2}{5}}}}{\GMR{\frac{\rno \sigma}{\abs{1-\rno}}+\IGQF{\sfrac{2}{5}}}}
	\\
	\notag
	&\geq \tfrac{2\rno\IGQF{0.4}}{\abs{1-\rno}}
	\left[\overline{\sigma}\sqrt{\blx}
	-\tfrac{\abs{1-\rno}\ln\varsigma}{\rno\IGQF{0.4}}
	\right].
\end{align}	
\end{proof}

\subsection{Asymptotic Case}\label{sec:Asymptotic}
To pose the asymptotic simple hypothesis testing problem
and describe the asymptotic bounds in a generality 
that is commensurate with the framework we have employed thus 
far, let us first define the transition measures 
(i.e., the measure kernels), 
\cite[\S 10.7]{bogachev}, \cite[\S I.6]{cinlar}.
\begin{definition}\label{def:TransitionMeasure}
	Let \((\inpS,\inpA)\) and \((\outS,\outA)\) be measurable spaces
	and \(\tm{W}\) be a mapping from \(\inpS\times\outA\) to \([0,\infty]\).
	Then \(\tm{W}\) is called a transition measure
	from \((\inpS,\inpA)\) into \((\outS,\outA)\) iff 
	the following two conditions hold:
	\begin{enumerate}[(i)]
		\item For every \(\dinp\!\in\!\inpS\), 
		the function \(\tm{W}[\dinp;\cdot]\) is
		a measure on \(\outA\)\!.
		\item  For every \(\oev\!\in\!\outA\), 
		the function \(\tm{W}[\cdot;\oev]\) is
		\(\inpA\)-measurable.	
	\end{enumerate}
	If \(\tm{W}[\dinp;\cdot]\) is a probability measure for all 
	\(\dinp\!\in\!\inpS\), then 
	\(\tm{W}\) is called a 
	transition probability (probability kernel).
\end{definition}
A transition measure \(\tm{W}\) from \((\inpS,\inpA)\) into \((\outS,\outA)\)
is said to be finite if 
\(\tm{W}[\dinp;\outS]\!<\!\infty\) for all \(\dinp\!\in\!\inpS\) 
and \(\sigma\)-finite if 
\(\tm{W}[\dinp;\cdot]\) is \(\sigma\)-finite for all \(\dinp\!\in\!\inpS\).
Similarly, \(\tm{W}\) is said to be bounded if
\(\tm{W}[\cdot;\outS]\) is a bounded function
and \(\sigma\)-bounded if there exists a (countable)
\(\outA\)-measurable partition \(\{\oev_{\blx}\}_{\blx\in\numbers{Z}}\) 
of \(\outS\) such that \(\tm{W}[\cdot;\oev_{\blx}]\) is a 
bounded\footnote{We refrain from introducing concepts
	of \(\Sigma\)-boundedness and \(\Sigma\)-finiteness
	introduced in \cite[\S I.6]{cinlar} for conceptual parsimony.
	Note that every \(\sigma\)-finite transition measure 
	is also a \(\Sigma\)-finite transition measure 
	and every \(\sigma\)-bounded transition measure 
	is also a \(\Sigma\)-bounded transition measure
	for the definitions employed in  in \cite[\S I.6]{cinlar}.} 
function for each \(\blx\).

\begin{lemma}\label{lem:TransitionMeasure}
	Let \(\tm{W}\) be a \(\sigma\)-bounded 
	transition measure from \((\inpS,\inpA)\) into \((\outS,\outA)\) 
	and \(\rfm\) be a \(\sigma\)-finite measure on \(\inpA\). Then 
	there exists a unique \(\sigma\)-finite measure \(\mu\) on 
	\(\inpA\otimes\outA\) with 
	\begin{align}
		\label{eq:lem:TransitionMeasure:Joint}
		\m{\mu}[\oev_{\dinp}\!\times\!\oev_{\dout}]	
		&\!=\!
		\int_{\oev_{\dinp}}\!\tm{W}[\dinp;\oev_{\dout}]\m{\rfm}[\dif{\dinp}]
		&
		&\forall\oev_{\dinp}\!\in\!\inpA,\oev_{\dout}\!\in\!\outA.	
	\end{align}
	In addition for any non-negative 
	\(\inpA\otimes\outA\)-measurable function 
	\(\f{f}\) the mapping 
	\(\dinp\mapsto\int_{\outS} 
	\f{f}[\dinp,\dout]
	\tm{W}[\dinp;\dif{\dout}]\) defines
	a \(\inpA\)-measurable non-negative function
	satisfying
	\begin{align}
		\label{eq:lem:TransitionMeasure:Fubini:nonnegative}
		\!\!\int_{\inpS\times\outS}\!\f{f}[\dinp,\dout] \m{\mu}[\dif{(\dinp,\dout)}]	
		&\!=\!\int_{\inpS}\!\int_{\outS}\! 
		\f{f}[\dinp,\dout]
		\tm{W}[\dinp;\dif{\dout}]
		\m{\rfm}[\dif{\dinp}].\!	
	\end{align}	
\end{lemma}
Lemma \ref{lem:TransitionMeasure} is a generalization 
of \cite[Theorem 10.7.2]{bogachev} 
for probability measures to \(\sigma\)-finite measures,
which follows from 
\cite[Proposition 6.9 and Theorem 6.11]{cinlar}.

\begin{remark}
	With the construction  given in Assumption \ref{assumption:DiscreteMarkov}, 	
	\(\m{w}\) and \(\m{q}\) are guaranteed to be \(\sigma\)-finite 
	for \(\sigma\)-finite discrete transition measures 
	\(\tm{W}\) and \(\tm{Q}\) because \(\outS\) is countable. 
	When we apply the same construction to transitions measures 
	of the form described in Definition \ref{def:TransitionMeasure},
	we rely on \cite[Theorem 6.11]{cinlar} to 
	ensure that \(\m{w}\) and \(\m{q}\) are \(\sigma\)-finite;
	hence we will assume \(\tm{W}\) and \(\tm{Q}\)
	to be \(\sigma\)-bounded rather merely \(\sigma\)-finite. 	
\end{remark}

Invoking the sign based decomposition
\(\f{f}\!=\!\f{f;;+}\!-\!\f{f;;-}\), we see that
\eqref{eq:lem:TransitionMeasure:Fubini:nonnegative}
holds for any \(\mu\)-integrable function \(\f{f}\).
Furthermore, the mapping 
\(\dinp\!\mapsto\!\int_{\outS} 
\f{f}[\dinp,\dout]\tm{W}[\dinp;\dif{\dout}]\) 
defines a \(\inpA\)-measurable function that is finite 
\(\m{\rfm}\)-a.e. for any \(\m{\mu}\)-integrable function \(\f{f}\). 
We invoke these assertions about \(\m{\mu}\)-integrable functions 
only for the case of when \(\tm{W}\) is a 
transition probability and \(\m{\rfm}\) is probability measure, 
which is covered by \cite[Theorem 10.7.2]{bogachev}.

We adopt the notation similar to 
\cite[(6.23)]{cinlar} and denote \(\m{\mu}[\cdot]\)
defined in \eqref{eq:lem:TransitionMeasure:Joint} 
by \(\m{\rfm}\otimes\tm{W}\).
Now we are ready to pose the asymptotic simple 
hypothesis testing problem. 

For all positive integers \(\blx\),
let \((\outS_{\blx},\outA_{\blx})\) be a measurable space,
and let \(\outS_{1}^{\blx}\) and \(\outA_{1}^{\blx}\) be corresponding
(ordered)\begin{subequations}\label{eq:def:ASHTP}
	Cartesian product set and (ordered) product 
	\(\sigma\)-algebra, 
	\begin{align}
		\label{eq:def:ASHTP:SampleSpace}
		\outS_{1}^{\blx}
		&=\outS_{1}^{\blx-1}\times\outS_{\blx}
		&
		&\forall \blx\!\in\!\{2,3,\ldots\},
		\\ 
		\label{eq:def:ASHTP:SigmaAlgebra}
		\outA_{1}^{\blx}
		&=\outA_{1}^{\blx-1}\otimes\outA_{\blx}
		&
		&\forall \blx\!\in\!\{2,3,\ldots\}.		
	\end{align}
	Let \(\m{w;1}\) and \(\m{q;1}\) be \(\sigma\)-finite
	measures on \(\outA_{1}\) and for each \(\blx\) in 
	\(\{2,3,\ldots\}\), let \(\tm{W;\blx}\) 
	and \(\tm{Q;\blx}\) be \(\sigma\)-bounded 
	transition measures from \((\outS_{1}^{\blx-1},\outA_{1}^{\blx-1})\) 
	into \((\outS_{\blx},\outA_{\blx})\), then \(\m{w;1;\blx}\) and
	\(\m{q;1;\blx}\) are \(\sigma\)-finite
	measures on \(\outA_{1}^{\blx}\) defined as
	\begin{align}
		\label{eq:def:ASHTP:NullHypothesis}
		\m{w;1;\blx}
		&=\m{w;1;\blx-1}\otimes\tm{W;\blx}
		&
		&\forall \blx\!\in\!\{2,3,\ldots\},
		\\ 
		\label{eq:def:ASHTP:AlternativeHypothesis}
		\m{q;1;\blx}
		&=\m{q;1;\blx-1}\otimes\tm{Q;\blx}
		&
		&\forall \blx\!\in\!\{2,3,\ldots\}.	
	\end{align}
	The asymptotic simple hypothesis testing problem is the study 
	of the asymptotic behavior of 
	\(\NPD{\cdot}{\m{q;1;\blx}}{\m{w;1;\blx}}\) 
	as \(\blx\) tends to infinity, 
	under various structural assumptions on 
	\(\{(\m{w;1;\blx},\m{q;1;\blx})\}_{\blx\in\numbers{Z}[+]}\). 
\end{subequations} 
\begin{definition}\label{def:SASHTP}
	Asymptotic simple hypothesis testing problem for
	\(\{(\m{w;1;\blx},\m{q;1;\blx})\}_{\blx\in\numbers{Z}[+]}\)
	described in \eqref{eq:def:ASHTP} is called standard 
	iff \(\m{w;1}\) is a probability measure
	and \(\tm{W;\blx}\) is a transition probability
	for all \(\blx\!\in\!\{2,3,\ldots\}\). 
\end{definition}
In the following, we will only be interested 
in the standard case, for which probability measures 
\(\{\m{w;1;\blx}\}_{\blx\in\numbers{Z}[+]}\)
uniquely extend to a probability measure on 
\(\outA_{1}^{\infty}\), as demonstrated by
Ionescu Tulcea, see \cite[Theorem 10.7.4]{bogachev}. 
We denote the resulting probability measure
and corresponding expectation by \(\PX[\m{w}]{\cdot}\) and 
\(\EX[\m{w}]{\cdot}\), 
respectively.\footnote{We do not need the existence of the unique extension 
	\(\PX[\m{w}]{\cdot}\), either to define \(\overline{D}\) and \(\overline{\sigma}\), 
	or to obtain the results discussed in the following. 
	However, \(\PX[\m{w}]{\cdot}\) makes the connection to classical limit theorems 
	for sums of random variables more apparent than it would be otherwise.} 
Furthermore, \(\{\outA_{1}^{\blx}\}_{\blx\in\numbers{Z}[+]}\) form a 
filtration in \(\outA_{1}^{\infty}\) and 
\(\{(\f{\llr;\m{w;1;\blx},\m{q;1;\blx}},\outA_{1}^{\blx})\}_{\blx\in\numbers{Z}[+]}\) 
form stochastic sequence in  \(\outA_{1}^{\infty}\)
by construction, see \cite[\S 7.1]{shiryaev2019probability2}. %\cite[\S VII.1]{shiryaev} 
Thus
\begin{align}
	\notag	
	\EX[\m{w}]{\f{\llr;\m{w;1;\blx},\m{q;1;\blx}}}
	&=\KLD{\m{w;1;\blx}}{\m{q;1;\blx}}
	&
	&\forall \blx\in\numbers{Z}[+],
\end{align}
whenever the expectation exists.
For a standard asymptotic simple hypothesis testing problem,
when %\begin{subequations}\label{eq:def:SASHTP}
the defining limit exists,
we define \(\overline{D}\) as
\begin{align}
	\label{eq:def:SASHTP:mean}		
	\overline{D}
	&\DEF\lim\nolimits_{\blx\to\infty}\tfrac{1}{\blx}
	\EX[\m{w}]{\f{\llr;\m{w;1;\blx},\m{q;1;\blx}}}.
	%\\
	%\label{eq:def:SASHTP:sigma}		
	%\overline{\sigma}
	%&\DEF\lim\nolimits_{\blx\to\infty}
	%\sqrt{\tfrac{1}{\blx}
		%	\EX[\m{w}]{\left(\f{\llr;\m{w;1;\blx},\m{q;1;\blx}}\!-\!
			%		\KLD{\m{w;1;\blx}}{\m{q;1;\blx}}\right)^{2}}}.
\end{align}
%\end{subequations}	
The log-likelihood-ratio of a standard asymptotic simple 
hypothesis testing problem is said to satisfy the weak 
law of large numbers iff\footnote{Note that
	\(\overline{D}\!\in\!\numbers{R}\) excludes both
	\(\overline{D}\!=\!\infty\) and
	\(\overline{D}\!=\!-\infty\). Since 
	\(\norm{\m{q;1;\blx}}\) can be infinite,
	not only \(\overline{D}\), but also 
	\(\KLD{\m{w;1;\blx}}{\m{q;1;\blx}}\)'s 
	can be \(-\infty\), in principle.} 
\(\overline{D}\in\numbers{R}\), and
\begin{align}\label{eq:assumption:WeakLawOfLargeNumbers}
	\lim\limits_{\blx\to\infty}
	\PX[\m{w}]{\abs{\tfrac{1}{\blx}\f{\llr;\m{w;1;\blx},\m{q;1;\blx}}
			\!-\!\overline{D}}>\varsigma}
	&\!=\!0
	&
	&\forall\varsigma\!>\!0.
\end{align}
\begin{lemma}[The First Order Asymptotic Stein's Lemma]\label{lem:NPD:WeakLawOfLargeNumbers}
	If the log-likelihood-ratio of a standard asymptotic simple 
	hypothesis testing problem satisfies weak law of large 
	numbers, i.e. \eqref{eq:assumption:WeakLawOfLargeNumbers}, 
	then 
	\begin{align}
		\label{eq:lem:NPD:WeakLawOfLargeNumbers}
		\lim\nolimits_{\blx\to\infty}\tfrac{1}{\blx}\ln 
		\NPD{\varepsilon}{\m{q;1;\blx}}{\m{w;1;\blx}}
		&\!=\!-\overline{D}
		&
		&\forall \varepsilon\!\in\!(0,1).		
	\end{align}		
\end{lemma}
Lemma \ref{lem:NPD:WeakLawOfLargeNumbers} 
follows from \eqref{eq:thm:SNPL:CI:DF:L}, i.e., \eqref{eq:Beta}, 
see Appendix \ref{sec:Proofs:SteinLemmas} for a proof.

The log-likelihood-ratio of a standard asymptotic simple 
hypothesis testing problem is said to satisfy the central 
limit theorem iff \(\overline{D}\in\numbers{R}\),
and there exist a \(\overline{\sigma}>0\) satisfying
\begin{align}\label{eq:assumption:CentralLimitTheorem}
\lim\limits_{\blx\to\infty}
\PX[\m{w}]{\tfrac{\f{\llr;\m{w;1;\blx},\m{q;1;\blx}}-\blx\overline{D}}{\sqrt{\blx}}\!\leq\!
	\overline{\sigma}\dinp}
&\!=\GCD{\dinp}
&
&\forall\dinp\!\in\!\numbers{R}.
\end{align}
\begin{theorem}[The Second Order Asymptotic Stein's Lemma]\label{thm:NPD:CentralLimitTheorem}
If the log-likelihood-ratio of a standard asymptotic simple 
hypothesis testing problem satisfies Central Limit Theorem, 
i.e., \eqref{eq:assumption:CentralLimitTheorem}, then 
\begin{align}
\label{eq:thm:NPD:CentralLimitTheorem}
\lim\limits_{\blx\to\infty}\tfrac{1}{\overline{\sigma}\sqrt{\blx}}
\left(\ln \NPD{\varepsilon}{\m{q;1;\blx}}{\m{w;1;\blx}}
\!+\!\blx \overline{D}\right)
&\!=\!\IGQF{\varepsilon}
&
&\forall \varepsilon\!\in\!(0,1).		
\end{align}	
\end{theorem}
\begin{proof}[Proof of Theorem \ref{thm:NPD:CentralLimitTheorem}]
First note that \eqref{eq:assumption:CentralLimitTheorem} is nothing 
but the convergence of the sequence of distribution functions 
corresponding to the random variables
\(\left\{\tfrac{1}{\overline{\sigma}\sqrt{\blx}}(\f{\llr;\m{w;1;\blx},\m{q;1;\blx}}\!-\!\blx\overline{D})\right\}_{\blx\in\numbers{Z}[+]}\) 
to standard Gaussian cumulative distribution function \(\GCD{\cdot}\),
see \cite[Definition 1, \S3.1]{shiryaev2016probability1}. 
This is equivalent to the weak convergence of corresponding 
sequence of probability measures to the standard Gaussian measure 
on \(\numbers{R}\) by \cite[Theorem 2]{shiryaev2016probability1}.
On the other hand the weak convergence convergence to 
the Gaussian measure is metrized by the Kolmogorov distance
by \cite[Theorem 6]{gibbsS02} because Gaussian measure is 
absolutely continuous in the Lebesgue measure. 
Thus \eqref{eq:assumption:CentralLimitTheorem} 
implies that for all \(\delta\!>\!0\) there exists an \(\blx_{0}\) 
such that
\begin{align}
\notag
\sup\nolimits_{\dinp\in\numbers{R}}
\abs{\PX[\m{w}]{\tfrac{\f{\llr;\m{w;1;\blx},\m{q;1;\blx}}-\blx\overline{D}}{ \overline{\sigma} \sqrt{\blx}}\!\leq\!\dinp}
-\GCD{\dinp}}
&\!\leq\!\delta
&
&\forall \blx\!\geq\!\blx_{0}.
\end{align}	
Consequently, for all \(\delta\!>\!0\) there exists 
an \(\blx_{0}\) such that for all \(\blx\!\geq\!\blx_{0}\),
probability measure \(\m{w;1;\blx}\) and
\(\sigma\)-finite measure \(\m{q;1;\blx}\) 
satisfies \eqref{eq:thm:KDtoN:hypothesis}
for \(\xi=\blx\overline{D}\),
\(\sigma=\overline{\sigma} \sqrt{\blx}\),
and \(\delta\). Then 
for all \(\varepsilon\!\in\!(0,1)\), 
\(\delta\in(0,\varepsilon\wedge(1\!-\!\varepsilon))\),
\eqref{eq:thm:KDtoN:Strassen} of Theorem \ref{thm:KDtoN} 
and \eqref{eq:GMRBound:positive} imply
\begin{align}
	\notag
	\limsup\limits_{\blx\to\infty}
	\tfrac{1}{\overline{\sigma}\sqrt{\blx}}
	\left(\ln \NPD{\varepsilon}{\m{q;1;\blx}}{\m{w;1;\blx}}
	\!+\!\blx \overline{D}\right)
	&\!\leq\!\IGQF{\varepsilon}\!+\!\tfrac{\delta\sqrt{2\pi}}{(1-\delta-\varepsilon)\wedge(\varepsilon-\delta)},
	\\
	\notag
	\liminf\limits_{\blx\to\infty}
	\tfrac{1}{\overline{\sigma}\sqrt{\blx}}
	\left(\ln \NPD{\varepsilon}{\m{q;1;\blx}}{\m{w;1;\blx}}
	\!+\!\blx \overline{D}\right)
	&\!\geq\!\IGQF{\varepsilon}\!-\!
	\tfrac{\delta\sqrt{2\pi}}{(1-\delta-\varepsilon)\wedge(\varepsilon-\delta)}.	
\end{align}	
Thus
\(\limsup\) expression less than or equal to 
\(\IGQF{\varepsilon}\),
and 
\(\liminf\) expression is greater than or equal 
to \(\IGQF{\varepsilon}\).
Hence \eqref{eq:thm:NPD:CentralLimitTheorem} holds 
for all \(\varepsilon\!\in\!(0,1)\).	
\end{proof}				

It is worth mentioning that Theorem \ref{thm:NPD:CentralLimitTheorem} 
is instructive even in the stationary and memoryless
case because the absolute third moment of a random variable 
can be divergent even when Lindenberg condition's are satisfied 
and Central Limit Theorem holds. 
Likewise in the time-homogeneous Markov case 
and non-stationary memoryless case
there are incidences in which 
hypotheses of  Corollaries \ref{cor:Memoryless:KDtoN}
and \ref{cor:DiscreteMarkov:KDtoN} fail but
the hypothesis of Theorem \ref{thm:NPD:CentralLimitTheorem}
holds. 
Theorem \ref{thm:NPD:CentralLimitTheorem} demonstrates that 
Central Limit Theorem implies a second order asymptotic Stein's lemma.
Using Theorem \ref{thm:KDtoN} one can also establish third order 
order asymptotic Stein's lemma tying the rate of convergence to
normal distribution in the Central Limit Theorem to the third order
term in asymptotic Stein's lemma.

\section{Discussion}\label{sec:Discussion}

Exact characterizations of optimal performance for 
an information transmission problem are of limited use 
if they are difficult to compute. 
Theorems \ref{thm:KDtoN}, \ref{thm:TKDtoN}, and 
\ref{thm:NPD:CentralLimitTheorem} establish 
tractable and tight approximations by assuming 
the Kolmogorov distance to normality for the 
log-likelihood ratio distribution is bounded
by \(\delta\).  
This approach allows us not only to derive 
the non-asymptotic approximations presented in 
the corollaries for the non-stationary memoryless  
and the time-homogeneous Markov cases, 
but also to demonstrate the distinction between 
the implications of the Central Limit Theorem and 
the Berry--Esseen Theorem for the simple hypothesis testing
problem.

Bounded Kolmogorov distance hypothesis for the log-likelihood 
ratio distributions naturally complements the characterization 
given in \eqref{eq:thm:SNPL:CI:DF:L}. Furthermore, the 
approximating distribution need not be Gaussian, 
as pointed out in \cite[\S III A]{elkayamF16}. 
One can obtain \(\smallo{1}\) approximations for  
\(\ln\NPD{\cdot}{\mQ}{\mW}\), such as those in
\cite[Theorem 1.1]{strassen62},
\cite[Theorem 18]{moulin17},
\cite{nagaevA02}, 
by using more accurate approximations for 
\(\gcdf{\llr}{\cdot}{\m{w}}{\m{q}}\) in \eqref{eq:thm:SNPL:CI:DF:L}.  
Applying these more accurate approximation with tilting, 
the corresponding improvements for the large deviations regime
in \cite{csiszarL71,vazquezFKL18} can also be recovered.

Han's Information Spectrum Method \cite{han} is a powerful, robust, 
and unifying approach for studying information transmission problems. 
Its primary drawback is that it is an asymptotic method 
by design (e.g., compare the present manuscript with \cite{han00}). 
Non-asymptotic applications of information spectrum ideas have 
proliferated following the surge of non-asymptotic formulations 
sparked by \cite{hayashi09B,polyanskiythesis,polyanskiyPV10}. 
By interpreting one-shot quantities as functions of 
their real parameters, we are able to demonstrate previously 
unknown relations and significantly streamline known ones. 
We believe these results are not isolated. 
A non-asymptotic variant of the Information Spectrum Method 
may prove more analytically tractable than previously assumed.

The broader implications of one-shot spectral representations 
remain largely unexplored. 
Following the initial arXiv submission of this work \cite{nakiboglu26A} 
and  its subsequent conference appearances \cite{nakiboglu26B,nakiboglu26C},
the authors of \cite{elkayamF16} proposed 
a pairwise error probability framework for one-shot 
information theory in three arXiv submissions 
\cite{elkayamF26A,elkayamF26B,elkayamF26C}.

We conclude by outlining
several specific research problems raised by this work.
Although we confined our analysis to discrete Markov chains 
in \S\ref{sec:DiscreteMarkov}, our results can be readily extended 
to Markov chains with abstract state-spaces. 
The results from \cite{vere-Jones67,seneta} that we employed 
have already been established for general transition measures 
in \cite{Nummelin}, and the Dobrushin--Doeblin condition was 
originally proposed for Markov chains on measurable spaces 
without the discreteness assumption 
\cite[(1.1)]{nagaev57}, \cite[(0.1)]{nagaev61}. 
Such a generalization would remove some of the superficial
assumptions employed in \cite{Koopmans60}.

An arguably more interesting generalization of the results 
in \S\ref{sec:DiscreteMarkov} is the removal of 
Doeblin's minorization condition. 
While a straightforward proof relying on 
Lemma \ref{lem:NPD:Elementary}
and \eqref{eq:cor:DiscreteMarkov:2}
would not be possible in that case, 
similar results could likely be obtained using 
Bolthausen's functional Berry--Esseen Theorem 
\cite{Bolthausen80}. 
Extending this to a time-inhomogeneous Markov framework 
is also of interest, though likely more challenging.

\section*{Acknowledgment}
{\it LLM use disclosure:}
The author primarily used Google's Gemini 3.1-Pro 
(and, to a lesser extent, free versions of DeepSeek, 
OpenAI's ChatGPT, and Anthropic's Claude) 
to explore new concepts, paraphrase text, 
conduct literature searches, construct counterexamples, 
and test proof ideas regarding Markov chains. 
The only direct use of an LLM for a proof was 
Lemma \ref{lem:KolmogorovDistanceBound}. 
Gemini generated this proof from a single prompt
containing the statement of the lemma, 
which the author then verified and translated 
into the paper's notation. 
The author independently verified every 
mathematical statement, proof, and reference 
in the final manuscript and assumes full 
responsibility for its contents.

\appendix%%\appendices
\subsection[Proofs Of \(1^{\text{st}}\!\)-Order Stein Lemmas]{Proofs of First-Order Stein Lemmas}\label{sec:Proofs:SteinLemmas}
\begin{proof}[Proof of Lemma \ref{lem:NPD:ChebyshevCantelli}] 
First note that \(\EX[\m{w}]{\abs{\llr_{\m{w},\m{q}}}}\) is finite 
because \(\EX[\m{w}]{(\llr_{\m{w},\m{q}})^{2}}\) is finite 
and \(\EX{\abs{\inp}}^{2}\leq\EX{\inp^{2}}\)
for any extended real valued random variable \(\inp\).
Then \(\EX[\m{w}]{\llr_{\m{w},\m{q}}}\), and hence \(\KLD{\m{w}}{\m{q}}\) 
exists and it is a real number.

Chebyshev-Cantelli inequality implies
\begin{align}
\notag	
\gcdf{\llr}{\tau}{\m{w}}{\m{q}}
&\!\leq\!\tfrac{\sigma^{2}}{\sigma^{2}+(\KLD{\m{w}}{\m{q}}-\tau)^{2}}
&
&\forall\tau\!\leq\!\KLD{\m{w}}{\m{q}}.		
\end{align}
Then \(\gcdf{\llr}{\tau}{\m{w}}{\m{q}}\leq \varepsilon\)
for all \(\tau\leq \KLD{\m{w}}{\m{q}}-\sigma\sqrt{\tfrac{1-\varepsilon}{\varepsilon}}\).
Thus as a result of \eqref{eq:thm:SNPL:CI:DF:L}
\begin{align}	
%\notag
%\gcdf{\llr}[\wedge]{\varepsilon}{\m{w}}{\m{q}}
%&\geq \KLD{\m{w}}{\m{q}}-\sigma\sqrt{\tfrac{1-\varepsilon}{\varepsilon}},
%\\
\notag
\NPD{\varepsilon}{\m{q}}{\m{w}}
&\!=\!\int_{\KLD{\m{w}}{\m{q}}-\sigma\sqrt{\frac{1-\varepsilon}{\varepsilon}}}^{\infty}
e^{-\tau}\abp{\gcdf{\llr}{\tau}{\m{w}}{\m{q}}\!-\!\varepsilon}\dif{\tau}.
\end{align}
Then the upper bound in \eqref{eq:lem:NPD:ChebyshevCantelli:bound} 
follows from \(\gcdf{\llr}{\tau}{\m{w}}{\m{q}}\!\leq\!1\).
Note that Chebyshev-Cantelli inequality also implies
\begin{align}
\notag	
1-\gcdf{\llr}{\tau}{\m{w}}{\m{q}}
&\!\leq\!\tfrac{\sigma^{2}}{\sigma^{2}+(\tau-\KLD{\m{w}}{\m{q}})^{2}}
&
&\forall\tau\!\geq\!\KLD{\m{w}}{\m{q}}.	
\end{align}
Thus 
\(1\!-\!\gcdf{\llr}{\tau}{\m{w}}{\m{q}}\!\leq\!\tfrac{1-\varepsilon}{1+\Delta}\)
for all \(\tau\geq \KLD{\m{w}}{\m{q}}+\sigma\sqrt{\tfrac{\varepsilon+\Delta}{1-\varepsilon}}\).
Thus as a result of \eqref{eq:thm:SNPL:CI:DF:L}
\begin{align}
%\notag
%\gcdf{\llr}[\vee]{\varepsilon}{\m{w}}{\m{q}}
%&\leq \KLD{\m{w}}{\m{q}}+\sigma\sqrt{\tfrac{\varepsilon}{1-\varepsilon}},
%\\
%\notag
%\gcdf{\llr}[\vee]{\tfrac{\varepsilon+\Delta}{1+\Delta}}{\m{w}}{\m{q}}
%&\leq \KLD{\m{w}}{\m{q}}+\sigma\sqrt{\tfrac{\varepsilon+\Delta}{1-\varepsilon}},		
%\\
\notag
\NPD{\varepsilon}{\m{q}}{\m{w}}
&\!\geq \!
\int_{\KLD{\m{w}}{\m{q}}+\sigma\sqrt{\frac{\varepsilon+\Delta}{1-\varepsilon}}}^{\infty}
e^{-\tau}\abp{\gcdf{\llr}{\tau}{\m{w}}{\m{q}}\!-\!\varepsilon}
\!\dif{\tau}
\\
\notag
&\!\geq\!
\int_{\KLD{\m{w}}{\m{q}}+\sigma\sqrt{\frac{\varepsilon+\Delta}{1-\varepsilon}}}^{\infty}
e^{-\tau}\abp{1\!-\!\tfrac{1-\varepsilon}{1+\Delta}\!-\!\varepsilon}
\!\dif{\tau}
\\
\notag
&\!=\!e^{-\KLD{\m{w}}{\m{q}}-\sigma\sqrt{\frac{\varepsilon+\Delta}{1-\varepsilon}}}\tfrac{\Delta(1-\varepsilon)}{1+\Delta}.
\end{align}
\end{proof}					

\begin{proof}[Proof of Lemma \ref{lem:NPD:WeakLawOfLargeNumbers}] 
As a result of \eqref{eq:assumption:WeakLawOfLargeNumbers} 
for any \(\varsigma>0\) and \(\delta>0\) there exists a 
\(\blx_{0}(\varsigma,\delta)\)  such that
\begin{align}
\notag
%\label{eq:WeakLawOfLargeNumbers-1}
\PX[\m{w}]{\llr_{\m{w;1;\blx},\m{q;1;\blx}}\!\leq\! (\overline{D}\!-\!\varsigma)\blx}
&\!\leq\!\delta
&
&\forall\blx\!\geq\! \blx_{0}(\varsigma,\delta).	
\end{align}
Thus as a result of \eqref{eq:thm:SNPL:CI:DF:L}	 for any 
\(\blx\!\geq\! \blx_{0}(\varsigma,\varepsilon)\) have
\begin{align}
\notag
\NPD{\varepsilon}{\m{q;1;\blx}}{\m{w;1;\blx}}
%&\!=\!\int_{-\infty}^{\infty} e^{-\tin}
%\abp{\PX[\m{w}]{\llr_{\m{w;1;\blx},\m{q;1;\blx}}\leq\tin}
%	\!-\!\varepsilon}\!\dif{\tin},
%\\
%\notag
&\!=\!\int_{(\overline{D}-\varsigma)\blx}^{\infty} e^{-\tin}
\abp{\PX[\m{w}]{\llr_{\m{w;1;\blx},\m{q;1;\blx}}\leq\tin}
	\!-\!\varepsilon}\!\dif{\tin},
\\
\notag
&\!\leq\!(1\!-\!\varepsilon)
e^{-(\overline{D}-\varsigma)\blx}.
\end{align}
Thus 
\begin{align}
\label{eq:WeakLawOfLargeNumbers-2}
\limsup\nolimits_{\blx\to\infty}\tfrac{1}{\blx}\ln 
\NPD{\varepsilon}{\m{q;1;\blx}}{\m{w;1;\blx}}
&\!\leq\!-\!\overline{D}\!+\!\varsigma
&
&\forall\varsigma\!>\!0.
\end{align}
As a result of \eqref{eq:assumption:WeakLawOfLargeNumbers} 
for any \(\varsigma>0\) and \(\delta>0\) there exists a 
\(\blx_{1}(\varsigma,\delta)\)  such that
\begin{align}
%\label{eq:WeakLawOfLargeNumbers-3}
\notag
\PX[\m{w}]{\llr_{\m{w;1;\blx},\m{q;1;\blx}}\!>	\! (\overline{D}\!+\!\varsigma)\blx}
&\!\leq\!\delta
&
&\forall\blx\!\geq\!\blx_{1}(\varsigma,\delta).	
\end{align}
Thus as a result of \eqref{eq:thm:SNPL:CI:DF:L} for any 
\(\blx\!\geq\! \blx_{1}(\varsigma,\tfrac{1-\varepsilon}{2})\) have
\begin{align}
\notag
\NPD{\varepsilon}{\m{q;1;\blx}}{\m{w;1;\blx}}
&\!=\!\int_{-\infty}^{\infty} e^{-\tin}
\abp{1\!-\!\varepsilon\!-\!
	\PX[\m{w}]{\llr_{\m{w;1;\blx},\m{q;1;\blx}}>\tin}}\!\dif{\tin},
\\
\notag
&\!\geq\!\int_{-(\overline{D}+\varsigma)\blx}^{\infty} e^{-\tin}
\abp{1\!-\!\varepsilon
	\!-\!\PX[\m{w}]{\llr_{\m{w;1;\blx},\m{q;1;\blx}}>\tin}}\!\dif{\tin},
\\
\notag
&\!\geq\!\tfrac{1-\varepsilon}{2}e^{-(\overline{D}+\varsigma)\blx}.
\end{align}	
Thus 
\begin{align}
\label{eq:WeakLawOfLargeNumbers-4}
\liminf\nolimits_{\blx\to\infty}\tfrac{1}{\blx}\ln 
\NPD{\varepsilon}{\m{q;1;\blx}}{\m{w;1;\blx}}
&\!\geq\!-\!\overline{D}\!-\!\varsigma
&
&\forall\varsigma\!>\!0.
\end{align}	
\eqref{eq:lem:NPD:WeakLawOfLargeNumbers} follows from 
\eqref{eq:WeakLawOfLargeNumbers-2} and
\eqref{eq:WeakLawOfLargeNumbers-4}. 
\end{proof}

\subsection[Proof of Lemma \ref{lem:KolmogorovDistanceBound}]{Proof of Lemma \ref{lem:KolmogorovDistanceBound}}\label{sec:Proof:lem:KolmogorovDistanceBound}
\begin{proof}[Proof of Lemma \ref{lem:KolmogorovDistanceBound}]
Let us denote the random variable \(\f{f}[\inp]\) by \(\rv{V}\).
For any random variable \(\out\), the triangle inequality for Kolmogorov 
distance imply 
\begin{align}
	\notag
	\metric{d}[\cdf{\rv{V}+\sta}[\cdot];\!\GCD{\tfrac{\cdot}{\sigma}}]	
	&\!\leq\! 
	\metric{d}[\cdf{\rv{V}+\sta}[\cdot];\!\cdf{\rv{V}+\out}[\cdot]]
	\!+\!
	\metric{d}[\cdf{\rv{V}+\out}[\cdot];\!\GCD{\tfrac{\cdot}{\sigma}}].	
\end{align}	
Let \(\out\) be a zero-mean Gaussian random variable 
with variance \(\sigma^{2}\) independent of \(\inp\), 
and hence \(\rv{V}\).
Then
\begin{align}
	\notag
	\cdf{\rv{V}+\out}[\tau]
	&\!=\!\EX{\GCD{\tfrac{\tau-\rv{V}}{\sigma}}}.
\end{align}		
On the other hand, the law of iterated expectations asserts
\begin{align}
	\notag
	\cdf{\rv{V}+\sta}[\tau]
	&=\EX{\EX{\IND{\sta+\rv{V}\leq \tau}}[\inp]}.
\end{align}	
Thus using first the triangle inequality for expectations,
and then the hypothesis of the lemma we get
\begin{align}
	\notag
	\abs{\cdf{\rv{V}+\out}[\tau]\!-\!\cdf{\rv{V}+\sta}[\tau]}
	&\leq\EX{\abs{\GCD{\tfrac{\tau-\rv{V}}{\sigma}}
			\!-\!\EX{\IND{\sta+\rv{V}\leq \tau}}[\inp]
	}}
	\\
	\notag
	&\leq \overline{\delta}
	&
	&\forall \tau.
\end{align}
Thus \(\metric{d}[\cdf{\rv{V}+\sta}[\cdot];\cdf{\rv{V}+\out}[\cdot]]
\leq \overline{\delta}\).

On the other hand a result of Taylor's theorem, 
for all \(\dinp\in\numbers{R}\), there exists a \(\xi_{\dinp}\) between \(0\)
and \(\dinp\) satisfying
\begin{align}
	\notag	
	\GCD{\tfrac{\tau-\dinp}{\sigma}}
	&=\GCD{\tfrac{\tau}{\sigma}}-\tfrac{\dinp}{\sigma}\GD{\tfrac{\tau}{\sigma}}
	-\tfrac{\dinp^{2}}{2\sigma^{2}}
	\left.\left(\tin\GD{\tin}\right)\right\vert_{\tin=\tfrac{\tau-\xi_{\dinp}}{\sigma}}.
\end{align}
On the other hand \(\sup_{\tin}\abs{\tin\GD{\tin}}=\tfrac{1}{\sqrt{2\pi e}}\). Thus
using \(\EX{\rv{V}}=0\), we get
\begin{align}
	\notag	
	\EX{\GCD{\tfrac{\tau-\rv{V}}{\sigma}}}
	&=\GCD{\tfrac{\tau}{\sigma}}
	\pm\tfrac{1}{2\sigma^{2}\sqrt{2\pi e}}\EX{\rv{V}^{2}}
\end{align}
Thus \(\metric{d}[\cdf{\rv{V}+\out\!~}[\cdot];\GCD{\tfrac{\cdot}{\sigma}}]
\!\leq\!\tfrac{\EX{\rv{V}^{2}}}{2\sigma^{2}\sqrt{2\pi e}}\) and lemma follows.	
\end{proof}	
\iffreshbib
%\IEEEtriggeratref{97}
\bibliographystyle{IEEEtran}
\bibliography{main.bib}
\else  
%\IEEEtriggeratref{44}
\newcommand{\noopsort}[1]{} \newcommand{\printfirst}[2]{#1}
  \newcommand{\singleletter}[1]{#1} \newcommand{\switchargs}[2]{#2#1}

\fi
\ifnullhyperlink\end{NoHyper}\fi
\end{document}